\pdfoutput=1
\documentclass[12pt,a4paper]{article}
\usepackage{ifthen} % for conditional statements
\newboolean{pdflatex}
\setboolean{pdflatex}{true} % False for eps figures 

\newboolean{articletitles}
\setboolean{articletitles}{true} % False removes titles in references

\newboolean{uprightparticles}
\setboolean{uprightparticles}{false} %True for upright particle symbols

\def\paperauthors{LHCb collaboration} % Leave as is for PAPER, CONF and FIGURE

\def\paperasciititle{Measurement of hadronic form factors and New Physics Wilson coefficients in B0 to D* mu nu decays} % Set ASCII title here !! MAKE sure it's only ASCII characters !! 
\def\papertitle{Measurement of hadronic form factors and New Physics Wilson coefficients in $B^{0}\to D^{\ast-} \mu^{+} \nu_\mu$ decays} % Latex formatted title

\def\paperkeywords{{High Energy Physics}, {LHCb}} % Comma separated list
\def\papercopyright{\the\year\ CERN for the benefit of the LHCb collaboration} % new since 9/Apr/2018
\def\paperlicence{CC BY 4.0 licence}
\def\paperlicenceurl{https://creativecommons.org/licenses/by/4.0/}

\newif\ifEnableSectionTOCLinks
\EnableSectionTOCLinksfalse % deactivated

\usepackage[top=1in, bottom=1.25in, left=1in, right=1in]{geometry}

\usepackage{microtype}
\usepackage{lineno}  % for line numbering during review
\usepackage{xspace} % To avoid problems with missing or double spaces after
\usepackage{caption} %these three command get the figure and table captions automatically small

\usepackage{graphicx}  % to include figures (can also use other packages)
\usepackage{color}
\usepackage{colortbl}
\graphicspath{{./figs/}} % Make Latex search fig subdir for figures
\usepackage{amsmath} % Adds a large collection of math symbols
\usepackage{amssymb}
\usepackage{amsfonts}
\usepackage{upgreek} % Adds in support for greek letters in roman typeset

\newcommand*\patchAmsMathEnvironmentForLineno[1]{%
\expandafter\let\csname old#1\expandafter\endcsname\csname #1\endcsname
\expandafter\let\csname oldend#1\expandafter\endcsname\csname
end#1\endcsname
 \renewenvironment{#1}%
   {\linenomath\csname old#1\endcsname}%
   {\csname oldend#1\endcsname\endlinenomath}%
}
\newcommand*\patchBothAmsMathEnvironmentsForLineno[1]{%
  \patchAmsMathEnvironmentForLineno{#1}%
  \patchAmsMathEnvironmentForLineno{#1*}%
}
\AtBeginDocument{%
\patchBothAmsMathEnvironmentsForLineno{equation}%
\patchBothAmsMathEnvironmentsForLineno{align}%
\patchBothAmsMathEnvironmentsForLineno{flalign}%
\patchBothAmsMathEnvironmentsForLineno{alignat}%
\patchBothAmsMathEnvironmentsForLineno{gather}%
\patchBothAmsMathEnvironmentsForLineno{multline}%
\patchBothAmsMathEnvironmentsForLineno{eqnarray}%
}

\usepackage[pdftex,
            pdfauthor={\paperauthors},
            pdftitle={\paperasciititle},
            pdfkeywords={\paperkeywords}]{hyperref}
\usepackage{hyperxmp}
\hypersetup{
    pdfcopyright={Copyright (C) \papercopyright},
    pdflicenseurl={\paperlicenceurl}
}
\usepackage[colorinlistoftodos,textsize=scriptsize]{todonotes}

\usepackage[bottom,flushmargin,hang,multiple]{footmisc}

\usepackage[all]{hypcap} % Internal hyperlinks to floats.

\usepackage{xspace} 
\usepackage{upgreek}

\def\lhcb   {\mbox{LHCb}\xspace}

\def\babar  {\mbox{BaBar}\xspace}
\def\belle  {\mbox{Belle}\xspace}
\def\belletwo {\mbox{Belle~II}\xspace}

\def\MagUp {\mbox{\em Mag\kern -0.05em Up}\xspace}

\ifthenelse{\boolean{uprightparticles}}%
{

 \def\Pmu         {\ensuremath{\upmu}\xspace}                 
 \def\Pnu         {\ensuremath{\upnu}\xspace}                 
                  
 \def\Ppi         {\ensuremath{\uppi}\xspace}

 \def\Ptau        {\ensuremath{\uptau}\xspace}

 \def\PDelta      {\ensuremath{\Delta}\xspace}                 
 \def\PXi         {\ensuremath{\Xi}\xspace}                 
 \def\PLambda     {\ensuremath{\Lambda}\xspace}                 
 \def\PSigma      {\ensuremath{\Sigma}\xspace}                 
 \def\POmega      {\ensuremath{\Omega}\xspace}                 
 \def\PUpsilon    {\ensuremath{\Upsilon}\xspace}
 \let\oldPi\Pi
 \def\PPi         {\ensuremath{\oldPi}\xspace}

 \def\PB      {\ensuremath{\mathrm{B}}\xspace}                 
 \def\PD      {\ensuremath{\mathrm{D}}\xspace}                 

 \def\PK      {\ensuremath{\mathrm{K}}\xspace}                 
 \def\Pb      {\ensuremath{\mathrm{b}}\xspace}                 
 \def\Pc      {\ensuremath{\mathrm{c}}\xspace}                 
                  
 \def\Pe      {\ensuremath{\mathrm{e}}\xspace}                 
 \def\Ps      {\ensuremath{\mathrm{s}}\xspace}

 \def\thebaroffset{0.0em}
}
{

 \def\Pmu         {\ensuremath{\mu}\xspace}                 
 \def\Pnu         {\ensuremath{\nu}\xspace}                 
                  
 \def\Ppi         {\ensuremath{\pi}\xspace}

 \def\Ptau        {\ensuremath{\tau}\xspace}

 \mathchardef\PDelta="7101
 \mathchardef\PXi="7104
 \mathchardef\PLambda="7103
 \mathchardef\PSigma="7106
 \mathchardef\POmega="710A
 \mathchardef\PUpsilon="7107
 \mathchardef\PPi="7105
 \def\PB      {\ensuremath{B}\xspace}                 
 \def\PD      {\ensuremath{D}\xspace}                 

 \def\PK      {\ensuremath{K}\xspace}                 
 \def\Pb      {\ensuremath{b}\xspace}                 
 \def\Pc      {\ensuremath{c}\xspace}                 
                  
 \def\Pe      {\ensuremath{e}\xspace}                 
 \def\Ps      {\ensuremath{s}\xspace}

 \def\thebaroffset{0.18em}
}
\newcommand{\offsetoverline}[2][\thebaroffset]{\kern #1\overline{\kern -#1 #2}}%

\makeatletter
\ifcase \@ptsize \relax% 10pt
  \newcommand{\miniscule}{\@setfontsize\miniscule{4}{5}}% \tiny: 5/6
\or% 11pt
  \newcommand{\miniscule}{\@setfontsize\miniscule{5}{6}}% \tiny: 6/7
\or% 12pt
  \newcommand{\miniscule}{\@setfontsize\miniscule{5}{6}}% \tiny: 6/7
\fi
\makeatother

\DeclareRobustCommand{\optbar}[1]{\shortstack{{\miniscule (\rule[.5ex]{1.25em}{.18mm})}
  \\ [-.7ex] $#1$}}

\def\ep         {{\ensuremath{\Pe^+}}\xspace}

\def\mup        {{\ensuremath{\Pmu^+}}\xspace}
\def\mupm       {{\ensuremath{\Pmu^\pm}}\xspace}

\def\taup       {{\ensuremath{\Ptau^+}}\xspace}

\def\lepton     {{\ensuremath{\ell}}\xspace}

\def\ellp       {{\ensuremath{\ell^+}}\xspace}

\def\neu        {{\ensuremath{\Pnu}}\xspace}
\def\neub       {{\ensuremath{\overline{\Pnu}}}\xspace}
\def\neue       {{\ensuremath{\neu_e}}\xspace}

\def\neum       {{\ensuremath{\neu_\mu}}\xspace}

\def\neut       {{\ensuremath{\neu_\tau}}\xspace}
\def\neutb      {{\ensuremath{\neub_\tau}}\xspace}
\def\neul       {{\ensuremath{\neu_\ell}}\xspace}

\def\squark    {{\ensuremath{\Ps}}\xspace}

\def\cquark    {{\ensuremath{\Pc}}\xspace}
\def\cquarkbar {{\ensuremath{\overline \cquark}}\xspace}

\def\bquark    {{\ensuremath{\Pb}}\xspace}
\def\bquarkbar {{\ensuremath{\overline \bquark}}\xspace}

\def\pion   {{\ensuremath{\Ppi}}\xspace}

\def\pim    {{\ensuremath{\pion^-}}\xspace}

\def\kaon    {{\ensuremath{\PK}}\xspace}
\def\KorKbar {\kern \thebaroffset\optbar{\kern -\thebaroffset \PK}{}\xspace}

\def\Kp      {{\ensuremath{\kaon^+}}\xspace}

\def\Dbar    {{\ensuremath{\offsetoverline{\PD}}}\xspace}
\def\D       {{\ensuremath{\PD}}\xspace}

\def\DorDbar {\kern \thebaroffset\optbar{\kern -\thebaroffset \PD}\xspace}

\def\Dzb     {{\ensuremath{\Dbar{}^0}}\xspace}
\def\Dp      {{\ensuremath{\D^+}}\xspace}
\def\Dm      {{\ensuremath{\D^-}}\xspace}

\def\DpDm    {\ensuremath{\Dp {\kern -0.16em \Dm}}\xspace}
\def\Dstar   {{\ensuremath{\D^*}}\xspace}

\def\Dstarm  {{\ensuremath{\D^{*-}}}\xspace}

\def\B       {{\ensuremath{\PB}}\xspace}

\def\BorBbar {\kern \thebaroffset\optbar{\kern -\thebaroffset \PB}\xspace}
\def\Bz      {{\ensuremath{\B^0}}\xspace}

\def\Bd      {{\ensuremath{\B^0}}\xspace}

\def\BdorBdbar {\kern \thebaroffset\optbar{\kern -\thebaroffset \Bd}\xspace}

\def\Bs      {{\ensuremath{\B^0_\squark}}\xspace}

\def\BsorBsbar {\kern \thebaroffset\optbar{\kern -\thebaroffset \Bs}\xspace}

\def\Y#1S{\ensuremath{\PUpsilon{(#1S)}}\xspace}

\def\LorLbar     {\kern \thebaroffset\optbar{\kern -\thebaroffset \PLambda}\xspace}

\def\BF         {{\ensuremath{\mathcal{B}}}\xspace}

\newcommand{\decay}[2]{\ensuremath{\mathinner{#1\!\to #2}}\xspace}

\def\to                 {\ensuremath{\rightarrow}\xspace}

\def\qsq       {{\ensuremath{q^2}}\xspace}

\def\CP                {{\ensuremath{C\!P}}\xspace}

\def\Vcb  {{\ensuremath{V_{\cquark\bquark}^{\phantom{\ast}}}}\xspace}

\def\AT#1     {\ensuremath{A_{\mathrm{T}}^{#1}}\xspace}           % 2

\def\C#1      {\ensuremath{\mathcal{C}_{#1}}\xspace}                       % 9
\def\Cp#1     {\ensuremath{\mathcal{C}_{#1}^{'}}\xspace}                    % 7
\def\Ceff#1   {\ensuremath{\mathcal{C}_{#1}^{\mathrm{(eff)}}}\xspace}        % 9  
\def\Cpeff#1  {\ensuremath{\mathcal{C}_{#1}^{'\mathrm{(eff)}}}\xspace}       % 7
\def\Ope#1    {\ensuremath{\mathcal{O}_{#1}}\xspace}                       % 2
\def\Opep#1   {\ensuremath{\mathcal{O}_{#1}^{'}}\xspace}                    % 7

\newcommand{\aunit}[1]{\ensuremath{\text{\,#1}}}       
\newcommand{\tev}{\aunit{Te\kern -0.1em V}\xspace}
\newcommand{\gev}{\aunit{Ge\kern -0.1em V}\xspace}
\newcommand{\mev}{\aunit{Me\kern -0.1em V}\xspace}
\newcommand{\kev}{\aunit{ke\kern -0.1em V}\xspace}
\newcommand{\ev}{\aunit{e\kern -0.1em V}\xspace}
 
\newcommand{\mevc}{\ensuremath{\aunit{Me\kern -0.1em V\!/}c}\xspace}
\newcommand{\gevc}{\ensuremath{\aunit{Ge\kern -0.1em V\!/}c}\xspace}
\newcommand{\mevcc}{\ensuremath{\aunit{Me\kern -0.1em V\!/}c^2}\xspace}
\newcommand{\gevcc}{\ensuremath{\aunit{Ge\kern -0.1em V\!/}c^2}\xspace}
\def\fb   {\ensuremath{\aunit{fb}}\xspace}
\def\invfb   {\ensuremath{\fb^{-1}}\xspace}

\def\deriv {\ensuremath{\mathrm{d}}}

\def\gsim{{~\raise.15em\hbox{$>$}\kern-.85em
          \lower.35em\hbox{$\sim$}~}\xspace}
\def\lsim{{~\raise.15em\hbox{$<$}\kern-.85em
          \lower.35em\hbox{$\sim$}~}\xspace}

\newcommand{\Real}{\ensuremath{\mathcal{R}e}\xspace}
\newcommand{\Imag}{\ensuremath{\mathcal{I}m}\xspace}

\def\pt         {\ensuremath{p_{\mathrm{T}}}\xspace}

\def\evtgen     {\mbox{\textsc{EvtGen}}\xspace}

\def\geant      {\mbox{\textsc{Geant4}}\xspace}

\def\photos     {\mbox{\textsc{Photos}}\xspace}

\def\pythia     {\mbox{\textsc{Pythia}}\xspace}

\def\tell1  {TELL1\xspace}
\def\ukl1   {UKL1\xspace}

\newcommand{\ie}{\mbox{\itshape i.e.}\xspace}

\newcommand{\lhcborcid}[1]{\href{https://orcid.org/#1}{\hspace*{0.1em}\raisebox{-0.45ex}{\includegraphics[width=1em]{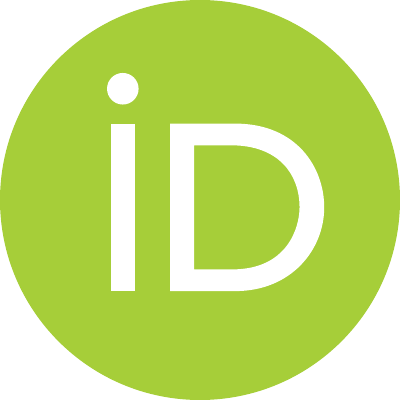}}}}

\hypersetup{
  colorlinks   = true, %Colours links instead of ugly boxes
  urlcolor     = blue, %Colour for external hyperlinks
  linkcolor    = blue, %Colour of internal links
  citecolor    = red   %Colour of citations
}

\ifEnableSectionTOCLinks
    \usepackage[explicit]{titlesec} % to change headings
    
    \let\oldcontentsline\contentsline
    \renewcommand

    \titleformat{\section}{\normalfont\Large\bf}{\hyperlink{tocsection.\thesection}{{\thesection} \parbox[t]{\dimexpr\textwidth-1pc}{#1}}}{1pc}{}

    \titleformat{\subsection}{\normalfont\bf}{\hyperlink{tocsubsection.\thesubsection}{{\thesubsection} \parbox[t]{\dimexpr\textwidth-1pc}{#1}}}{1pc}{}

    \titleformat{name=\section,numberless}[display]{}{}{0pt}{\normalfont\Huge\bfseries #1}
\fi

\usepackage{cite} % Allows for ranges in citations
\usepackage{LHCb/mciteplus}
\usepackage{longtable} % only for template; not usually to be used in PAPERs
\usepackage{comment}

\def\msqmiss {\ensuremath{m_{\rm miss}^2 \,}}
\def\BztoDstMuNu {{\ensuremath{\decay{\Bz}{\Dstarm \mup\neum}}}\xspace}

\def\BztoDstTauNu {{\ensuremath{\decay{\Bz}{\Dstarm \tau^+\nu_\tau}}}\xspace}
\def\BtoDststMuNu {{\ensuremath{\decay{B}{D^{\ast\ast}\mu\neum}}}\xspace}
\def\BtoDststTauNu {{\ensuremath{\decay{\B}{D^{\ast\ast}\tau\neut}}}\xspace}
\def\BstoDsstMuNu {{\ensuremath{\decay{\Bs}{D_s^{\ast\ast}\mu\neum}}}\xspace}
\def\BtoDstHcX {{\ensuremath{\decay{B}{\Dstarm H_{c}[X']}}}\xspace}

\newcommand{\phm}{\phantom{\ensuremath{-}}}

\begin{document}

%%%%%%%%%%%%%%%%%%%%%%%%%
%%%%% Title     %%%%%%%%%
%%%%%%%%%%%%%%%%%%%%%%%%%
\renewcommand{\thefootnote}{\fnsymbol{footnote}}
\setcounter{footnote}{1}

% %%%%%%% CHOOSE TITLE PAGE--------
%\onecolumn
%\input{title-LHCb-INT}
%\input{title-LHCb-ANA}
%\input{title-LHCb-CONF}
%\input{title-LHCb-FIGURE}
% ===============================================================================
% Purpose: LHCb-PAPER journal paper title page template
% Author: 
% Created on: 2010-09-25
% ===============================================================================

%%%%%%%%%%%%%%%%%%%%%%%%%
%%%%%  TITLE PAGE  %%%%%%
%%%%%%%%%%%%%%%%%%%%%%%%%
\begin{titlepage}
\pagenumbering{roman}

% Header ---------------------------------------------------
\vspace*{-1.5cm}
\centerline{\large EUROPEAN ORGANIZATION FOR NUCLEAR RESEARCH (CERN)}
\vspace*{1.5cm}
\noindent
\begin{tabular*}{\linewidth}{lc@{\extracolsep{\fill}}r@{\extracolsep{0pt}}}
\ifthenelse{\boolean{pdflatex}}% Logo format choice
{\vspace*{-1.5cm}\mbox{\!\!\!\includegraphics[width=.14\textwidth]{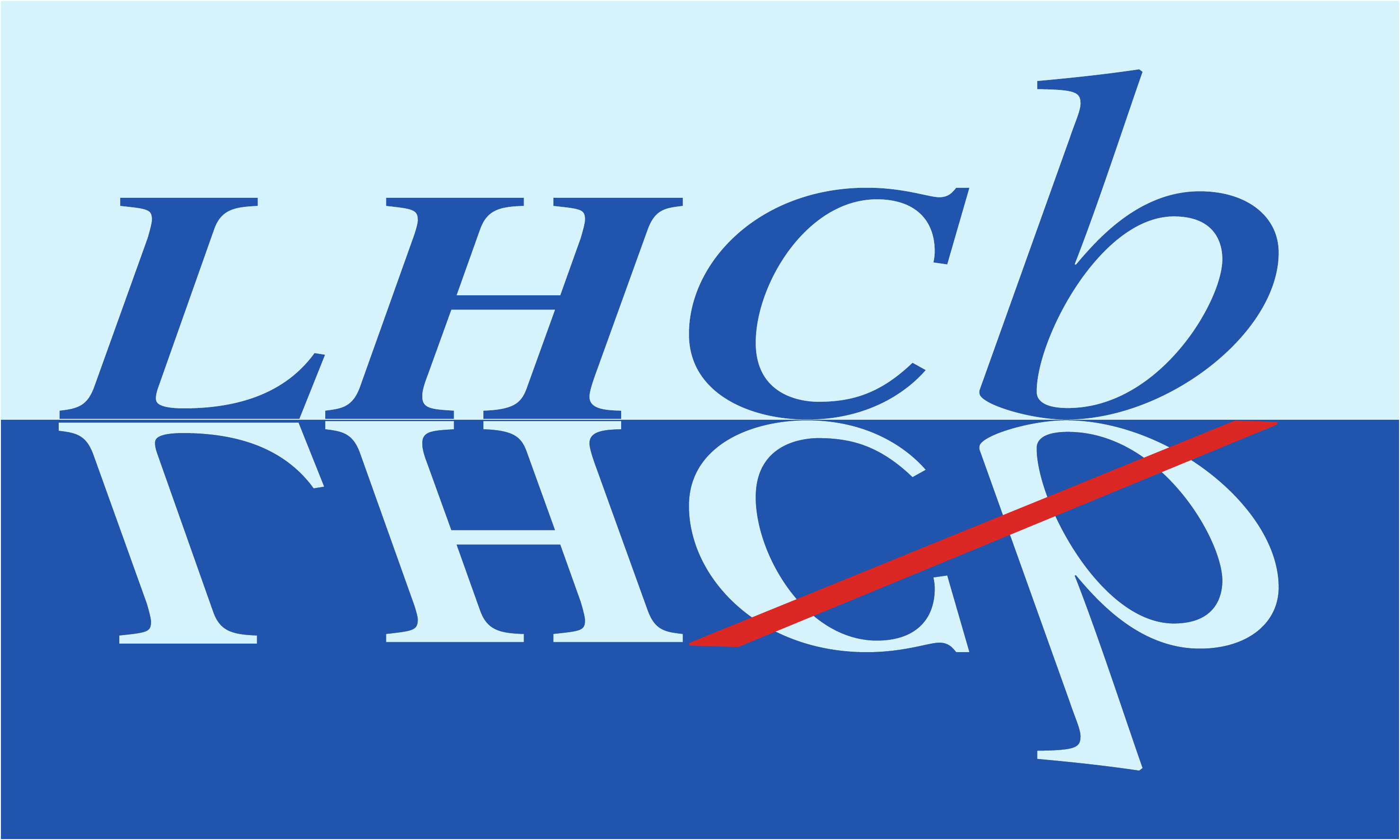}} & &}%
{\vspace*{-1.2cm}\mbox{\!\!\!\includegraphics[width=.12\textwidth]{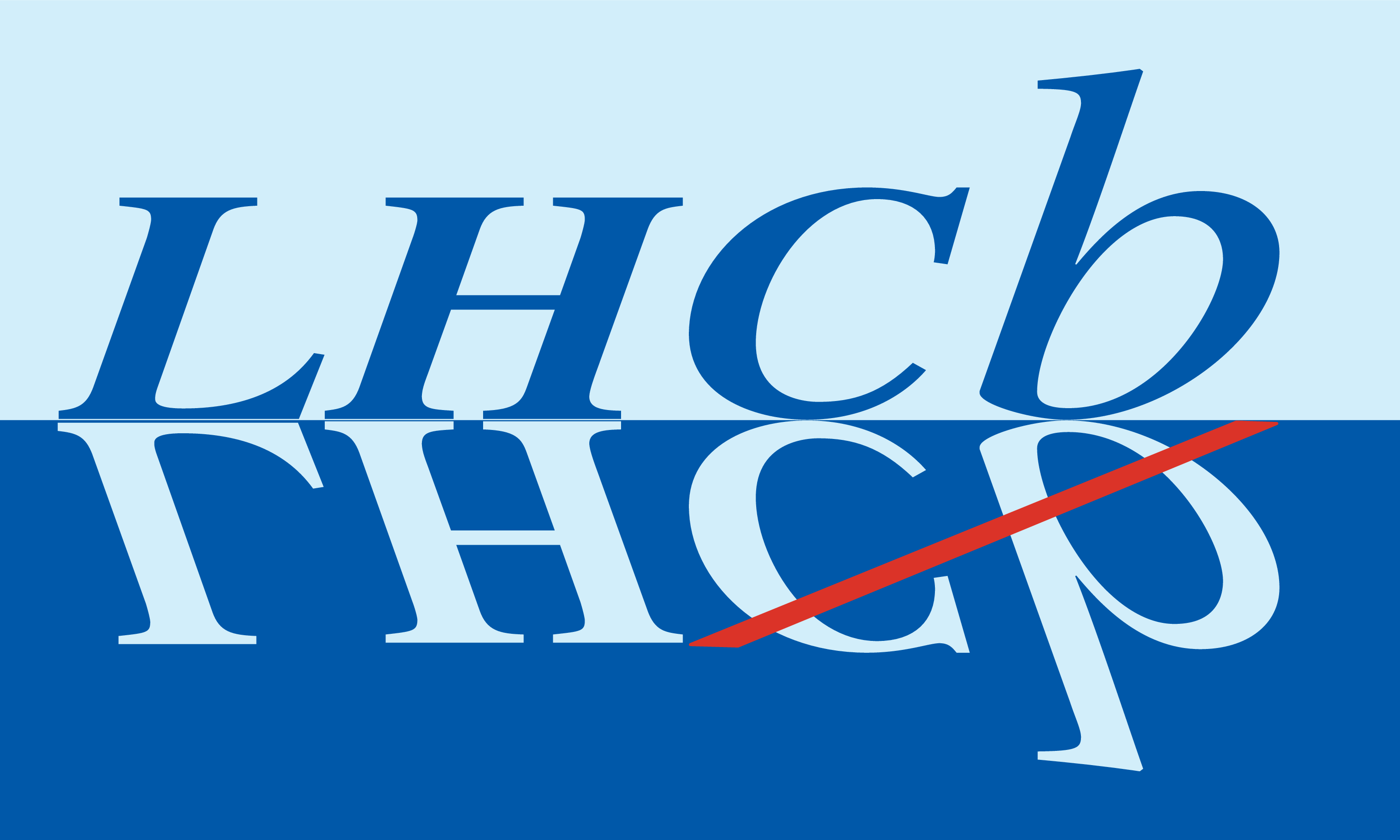}} & &}%
\\
 & & CERN-EP-2026-305 \\  % ID 
 & & LHCb-PAPER-2026-046 \\  % ID 
 & & \today \\ % Date - Can also hardwire e.g.: 23 March 2010
 & & \\
% not in paper \hline
\end{tabular*}

\vspace*{3.5cm}

% Title --------------------------------------------------
{\normalfont\bfseries\boldmath\huge
\begin{center}
% DO NOT EDIT HERE. Instead edit macro in main.tex to keep metadata correct
  \papertitle 
\end{center}
}

\vspace*{2.0cm}

% Authors -------------------------------------------------
\begin{center}
%In the footnote, replace 'paper' by 'Letter' in case of submission to PRL or PLB 
% Edit macro in main.tex to keep metadata correct
\paperauthors\footnote{Authors are listed at the end of this paper.}
\end{center}

\vspace{\fill}

% Abstract -----------------------------------------------
\begin{abstract}
  \noindent
Hadronic form-factor parameters and Wilson coefficients associated with New Physics operators  are measured using an angular analysis of $B^{0}\to D^{\ast-}\mu^{+}\nu_{\mu}$ decays. The data sample used corresponds to an integrated luminosity of 3 $\mathrm{fb}^{-1}$ collected by the LHCb experiment in proton-proton collisions at centre-of-mass energies of 7 and 8 $\mathrm{TeV}$.
The Wilson coefficients are incorporated directly into the signal model, allowing  experimental effects to be accounted for consistently in the fitting procedure. Three parameterisations of  hadronic form factors are considered assuming the Standard Model and found to be consistent with existing determinations. The search for New Physics contributions is performed assuming different scenarios for the structure of potential new interactions.  
The measured New Physics Wilson coefficients are consistent with zero, in agreement with Standard Model.
  
\end{abstract}

\vspace{\fill}

\begin{center}
  Submitted to
 % JHEP /
  Phys.~Rev.~D 
 % Phys.~Rev.~Lett. /
%  Phys.~Lett.~B /
%  Eur.~Phys.~J.~C /
  %  Nucl.~Phys.~B /
%  Chin.~Phys.~C /
%  Nature~Physics /
%  sciPost~Physics /
%  J. Instr. /
%  Instruments 
\end{center}

\vspace{\fill}

{\footnotesize 
% Edit macro in main.tex to keep metadata correct
\centerline{\copyright~\papercopyright. \href{\paperlicenceurl}{\paperlicence}.}}
\vspace*{2mm}

\end{titlepage}

%%%%%%%%%%%%%%%%%%%%%%%%%%%%%%%%
%%%%%  EOD OF TITLE PAGE  %%%%%%
%%%%%%%%%%%%%%%%%%%%%%%%%%%%%%%%

%  empty page follows the title page ----
\newpage
\setcounter{page}{2}
\mbox{~}
%\newpage
%
%% Author List ----------------------------
%%  You need to get a new author list!
%\input{LHCb_authorlist.tex}
%
%The author list for journal publications is provided by the Membership Committee shortly after 'approval to go to paper' has been given.
%%It will be made available on the page
%%\verb!http://www.physik.uzh.ch/~strauman/forMemCo/LHCb-PAPER-XXXX-XXX/! .
%It will be sent to you by email shortly after a paper number has beens assigned.
%The author list should be included already at first circulation, 
%to allow new members of the collaboration to verify whether they have been included correctly.
%Occasionally a misspelled name is corrected or associated institutions become full members.
%In that case, a new author list will be sent to you.
%In case line numbering doesn't work well after including the authorlist, try moving the \verb!\bigskip! after the last author to a separate line.
%
%
%The authorship for Conference Reports should be ``The LHCb
%  collaboration'', with a footnote giving the name(s) of the contact
%  author(s), but without the full list of collaboration names.

%\twocolumn
% %%%%%%%%%%%%% ---------

\renewcommand{\thefootnote}{\arabic{footnote}}
\setcounter{footnote}{0}

%%%%%%%%%%%%%%%%%%%%%%%%%%%%%%%%
%%%%%  Table of Content   %%%%%%
%%%%%%%%%%%%%%%%%%%%%%%%%%%%%%%%
%%%% Uncomment if desired
%\tableofcontents

\cleardoublepage

%%%%%%%%%%%%%%%%%%%%%%%%%
%%%%% Main text %%%%%%%%%
%%%%%%%%%%%%%%%%%%%%%%%%%

\pagestyle{plain} % restore page numbers for the main text
\setcounter{page}{1}
\pagenumbering{arabic}

%% Uncomment during review phase. 
%% Comment before a final submission.
%\linenumbers

%% This is the main body
%% It is useful to have a single file so comments are not missed in overleaf.
\section{Introduction}

In the Standard Model (SM), the \decay{\bquarkbar}{\cquarkbar\mup\neum} transition of a beauty quark into a charm quark, a muon and a muon neutrino, proceeds via a tree-level $W$ boson exchange.\footnote{The inclusion of charge conjugate processes is implied throughout.} These transitions are powerful probes for testing the SM and performing searches for New Physics~(NP). A fundamental feature of the SM is that the gauge bosons couple universally to all lepton flavours, a property known as lepton flavour universality (LFU). Recent LFU tests of the ratios of branching fractions, \mbox{$\mathcal{R}(D^{(\ast)}) \equiv \BF(\decay{\Bz}{D^{(\ast)-}\taup\neut})/\BF(\decay{\Bz}{D^{(\ast)-}\ellp \neul})$}, where \lepton represents either an electron or a muon, have led to a tension of 3.4~standard deviations between measurements and the predictions of the SM~\cite{HFLAV:2024ctg}. Measurements of complementary observables including the angular coefficients governing the \BztoDstMuNu angular structure, measured by the Belle collaboration~\cite{Belle:2023xgj}, are found to agree with SM predictions. In the effective field theory describing these decays, the SM and possible NP interactions are described by effective operators, whose strengths are parameterised by the corresponding Wilson coefficients (WCs). These measurements have been interpreted in terms of SM and NP effective field theory operators in Refs.~\cite{Bordone:2026gqs,Bobeth:2021lya,Jung:2018lfu}.
 
Hadronic form factors, which parameterise the matrix elements of quark currents between hadronic states, are essential inputs to NP searches and the extraction of Cabibbo–Kobayashi–Maskawa (CKM) parameters in \BztoDstMuNu decays. Previous measurements of these decays by the \belle~\cite{Belle:2010qug, Belle:2018ezy,Belle:2023bwv}, \belletwo~\cite{Belle-II:2023okj} and \babar~\cite{BaBar:2007cke,BaBar:2019vpl} collaborations provide experimental determinations of the hadronic form-factor parameters using the Caprini--Lellouch--Neubert (CLN)~\cite{Caprini_1998} or Boyd--Grinstein--Lebed (BGL)~\cite{Boyd:1997kz} formalism and the magnitude of the CKM matrix element \Vcb, governing the $b$ to $c$ quark transition. Comparisons of experimentally determined form-factor parameters and lattice QCD predictions show visible differences, as reported in Refs.~\cite{Belle:2023bwv,Belle-II:2023okj,Martinelli:2024vde}.

This paper presents the first direct measurement of NP WCs in the \BztoDstMuNu decay and the first LHCb  measurement of hadronic form-factor parameters in this decay mode, extending the set of results presented in Ref.~\cite{LHCb-PAPER-2026-038}. The analysis uses proton–proton ($pp$) collision data, collected at centre-of-mass energies of 7 and 8\tev, corresponding to integrated luminosities of 1.0 and 2.0\invfb, respectively.
The \Dstarm mesons are reconstructed via the \decay{\Dstarm}{\Dzb\pim} and \decay{\Dzb}{\Kp\pim} decays.

The dependence of the differential decay rate on the decay angles and the squared momentum transfer to the lepton pair (\qsq) provides sensitivity to both the Lorentz structure of potential NP interactions and the hadronic dynamics of the decay. A five-dimensional fit to the three helicity angles, 
\qsq $=(P_{B^{0}}-P_{\Dstarm})^2$ and the missing mass squared $\msqmiss = (P_{B^{0}}-P_{\Dstarm}-P_{\mup})^2$, where $P_X$ represents the four momentum of particle $X$, is performed to separate signal from background contributions.
This simultaneously provides a complete characterisation of the differential decay rate.  New Physics WCs and form-factor parameters are incorporated directly into the signal fit model using the HAMMER software package~\cite{Bernlochner:2020tfi,GarciaPardinas:2020yrd}. This enables consistent treatment of experimental effects, including detector resolution and efficiency, together with NP contributions and hadronic form-factor parameters. The fit is insensitive to the absolute normalisation and therefore \Vcb is not measured. 

Measurements of hadronic form-factor parameters using the CLN, BGL and  Bernlochner--Ligeti--Papucci--Robinson (BLPR)~\cite{Bernlochner:2017jka} formalisms are presented under the SM assumption. In this paper, the form-factor parameters are determined directly from data without constraints from lattice QCD calculations and QCD sum rules. The NP WCs are measured for a variety of NP scenarios, each corresponding to a different assumption about the underlying effective operators. In all of these scenarios, the NP WCs and BLPR hadronic form-factors parameters are varied simultaneously.

\section{Formalism}
In the SM, the amplitude for \BztoDstMuNu decays is described by the effective Hamiltonian  
\begin{equation}
     \mathcal{H}_{\rm{eff}}^{\rm{SM}} = \frac{G_F}{\sqrt{2}}V_{cb} \mathcal{O}_{{V_{LL}}} +h.c. 
     \label{eq:H_SM}
\end{equation}
where $G_F$ is the Fermi constant and $ \mathcal{O}_{{V_{LL}}} = \Bar{c}_L \gamma^\mu b_L \Bar{\ell_L} \gamma_\mu \nu_L$ is the $V-A$ Lorentz structure of the SM weak interaction.

Possible NP contributions can be incorporated within a model-independent effective field theory framework by using the low-energy effective Hamiltonian 
\begin{equation}
     \mathcal{H}_{\rm{eff}} = \mathcal{H}_{\rm{eff}}^{\rm{SM}} +  \frac{G_F}{\sqrt{2}}V_{cb} \sum_{i} C_i^{\rm{NP}} \mathcal{O}_i^{\rm{NP}}
      \label{eq:H_NP}
\end{equation}
where $C_i^{\rm{NP}}$ are the NP WCs and $\mathcal{O}_i^{\rm{NP}}$ are the NP operators. Assuming only the existence of the three light left-handed neutrino flavours below the electroweak scale, the NP operators can be constructed using the SM fermion fields as 
\begin{align}
    & O_{{V_{LL}}} = \Bar{c}_L \gamma^\mu b_L \Bar{\ell_L} \gamma_\mu \nu_L,  &
    & O_{{S_{LL}}} = \Bar{c}_L b_L \Bar{\ell_L} \nu_L,  &
    & O_{{T_{LL}}} = \Bar{c}_L \sigma^{\mu \nu}b_L \Bar{\ell_L} \sigma_{\mu \nu} \nu_L,      \label{eff-ham-operators}\\
        & O_{{V_{RL}}} = \Bar{c}_R \gamma^\mu b_R \Bar{\ell_L} \gamma_\mu \nu_L, &
    & O_{{S_{RL}}} = \Bar{c}_R b_R \Bar{\ell_L} \nu_L. & \notag 
\end{align}
Their corresponding  vector, scalar and tensor WCs are labelled as $V_{LL}$, $V_{RL}$, $S_{L L}$, $S_{RL}$ and $T_{LL}$, where the indices denote the $b$-quark and neutrino chirality. 

\begin{figure}[tb] 
  \begin{center}
    \includegraphics[width=0.65\textwidth]{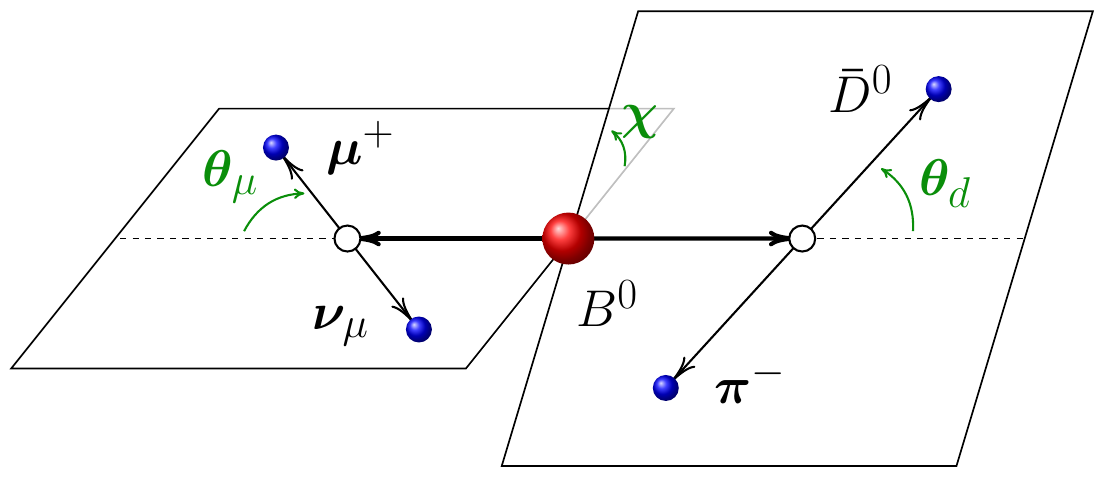}
  \end{center} 
  \caption{Graphical representation of the helicity angles in \BztoDstMuNu decays.}
  \label{fig:Angles}
\end{figure}

The four-fold differential decay rate of \BztoDstMuNu with \decay{\Dstarm}{\Dzb\pim} can be  characterised completely using the three helicity angles, $\theta_\mu$, $\theta_d$ and $\chi$, as illustrated in Fig.~\ref{fig:Angles},  and the kinematic variable \qsq. 
The angle between the direction of the \mup momentum and the negative \Bz momentum (in the virtual $W$-boson rest frame) defines $\theta_\mu$. The angle between the direction of the \Dzb momentum and the negative $B$ momentum (in the \Dstarm rest frame) defines $\theta_d$.
The angle $\chi$ is defined as that between the planes formed by the \Dstarm decay products and the $W$ decay products (in the $B$ meson rest frame). 
Adopting the conventions from Ref.~\cite{Belle:2023xgj}, the decay rate is expressed as 
\begin{align}
    \frac{\deriv^4\Gamma (\BztoDstMuNu)}{\deriv \qsq\, \deriv\!\cos\theta_d \,\deriv\! \cos\theta_\mu\, d\chi} & = \frac{ G_{F}^2 |\Vcb|^2 \eta_{\rm EW}^2 m_B^4 m_{D^{\ast}} }{\pi^4 } \times \Big( J_{1s}  \sin^2\theta_d + J_{1c}  \cos^2\theta_d \notag \\
    & +(J_{2s}  \sin^2\theta_d + J_{2c}  \cos^2\theta_d)\cos2\theta_{\mu} + J_3 \sin^2\theta_d \sin^2\theta_\mu{\rm cos}2\chi \notag \\ 
    & + J_4\sin2\theta_d\sin2\theta_\mu\cos\chi + J_5\sin2\theta_d\sin\theta_\mu\cos\chi \notag \\
    & + (J_{6s}  \sin^2\theta_d+ J_{6c}  \cos^2\theta_d) \cos\theta_\mu 
    + J_7\sin2\theta_d\sin\theta_\mu\sin\chi  \notag \\
    & + J_8\sin2\theta_d\sin2\theta_\mu\sin\chi + J_9 \sin^2\theta_d \sin^2\theta_\mu\sin2\chi \Big), 
    \label{eq:decay_rate}
\end{align}
where $\eta_{\rm EW} =  1.0066$~\cite{Sirlin:1981ie} accounts for the leading-order electroweak correction. 
The angular coefficients $J_i$ depend on \qsq, or equivalently on the hadronic recoil parameter 
\begin{equation}
w=\frac{m_B^2+m_{\Dstar}^2-q^2}{2 m_B m_{\Dstar}}, 
\label{eq:w}
\end{equation}
where $m_X$ represents the mass of particle  $X$. 
The calculation of the angular coefficients involves the hadronic form factors, as well as the short-distance coefficients of the low-energy effective theory~\cite{Korner1990}. The latter accounts for contributions from both the SM and potential NP sources, as given in Eq.~\ref{eq:H_NP}. The angular coefficients can be written in terms of the helicity amplitudes $H_0$, $H_{\pm}$ and $H_{t}$, where $H_{t}$ denotes the time-like amplitude which is helicity suppressed by a factor $m_\ell^2/q^2$. The full derivation of the helicity amplitudes is available in Ref.~\cite{Becirevic:2016hea}. The helicity amplitudes governing the decay can be expressed in terms of form factors, which encapsulate the nonperturbative hadronic dynamics and are parameterised as functions of $w$. A brief overview of the three form-factor parameterisations used in this measurement is given below.

In the BGL parameterisation~\cite{Boyd:1997kz}, the helicity amplitudes $H_0$, $H_{\pm}$, $H_{t}$ are parameterised as
\begin{align}
 H_{0} &= \frac{\mathcal{F}_1(w)}{m_B \sqrt{1+r^2-2wr}}, \label{eq:BGL_amplitudes_H0} \notag\\
  H_{\pm} &= f(w)\mp m_B m_{D^\ast}\sqrt{w^2 - 1} \, g(w), \notag\\
   H_{t} &= m_B\frac{\sqrt{r}(1+r)\sqrt{w^2 - 1}}{\sqrt{1+r^2-2wr}} \, \mathcal{F}_2(w),
\end{align}
where $r = m_{D^{\ast}}/{m_B}$. The hadronic form factors $f, \ g, \ \mathcal{F}_1$ and $\mathcal{F}_2$ are defined using the conformal parameter  $z = \frac{\sqrt{w+1}-\sqrt{2}}{\sqrt{w+1}+\sqrt{2}}$ as
\begin{align}
 f(z) & = \frac{1}{P_{1^{+}}(z)\phi_{f}(z)} \sum_{n = 0}^{\infty} b_{n}z^{n}, & \mathcal{F}_1(z) =  \frac{1}{P_{1^{+}}(z)\phi_{\mathcal{F}_1}(z)} \sum_{n = 0}^{\infty} c_{n}z^{n}, \notag\\
g(z) & = \frac{1}{P_{1^{-}}(z)\phi_{g}(z)} \sum_{n = 0}^{\infty} a_{n}z^{n}, & \mathcal{F}_2(z) =  \frac{1}{P_{0^{-}}(z)\phi_{\mathcal{F}_2}(z)} \sum_{n = 0}^{\infty} d_{n}z^{n}, 
\label{eq:BGL_FF}
\end{align}
where the functions $\phi_i$ are the so-called outer functions, and $P_{1^{+/-},\,0}$ are the Blaschke factors. The
coefficients $a_n$, $b_n$, $c_n$ and $d_n$ are parameters that can be determined from data and are bound by the unitarity relations 
\begin{equation}
\sum_{n = 0}^{\infty}b_n^2 \leq 1, \hspace{0.5cm} \sum_{n = 0}^{\infty}(a_n^2 + c_n^2)  \leq 1, \hspace{0.5cm} \sum_{n = 0}^{\infty}d_n^2\leq 1.
\label{unitarity_BGL}
\end{equation}
In \BztoDstMuNu decays, the sensitivity to the helicity-suppressed form factor $\mathcal{F}_2(z)$ is limited. 
Consequently, the analysis presented in this paper measures the $a_i,b_i$ and $c_i$ coefficients (see Eq.~\ref{eq:BGL_FF}) that enter the $g(z)$, $f(z)$ and $\mathcal{F}_1(z)$ form factors. The value of $b_0$ is fixed because this analysis is not sensitive to the overall normalisation. The $b_0$ and $c_0$ coefficients are related via $c_0 =
\frac{(m_B - m_{D^\ast})\,\phi_{\mathcal{F}_1}(0)}
{\phi_f(0)}
\, b_0 \,$, which also fixes the value of  $c_0$.

In the CLN formalism~\cite{Caprini_1998},  dispersion relations and reinforced unitarity bounds based on Heavy Quark Effective Theory (HQET) are used to derive the helicity amplitudes as
\begin{align}
  H_{0} &= \frac{m_B m_{\Dstar} (w-r)(1+r)^2 A_1(w) -2 p^2 A_2(w)}{m_{\Dstar}(1+r)\sqrt{1+r^2-2wr}}, \notag\\
   H_{\pm} &= m_B (1+r)A_1(w)\mp \frac{2}{1+r}p V(w), \notag\\
   H_{t} &= \frac{2p}{\sqrt{1+r^2-2wr}} A_0(w),
   \label{eq:CLN_amplitudes}
\end{align}
where $p$ is the \Dstarm meson three-momentum in the \Bz meson rest frame. The form factors $A_0(w)$, $A_1(w)$, $A_2(w)$ and $V(w)$ can be written in terms of a leading form factor $h_{A_1}(w) = A_1(w)\frac{1}{r_{\Dstar}}\frac{2}{w+1}$, and three form-factor ratios
\begin{equation}
R_0(w) = \frac{A_0(w)}{h_{A_1}(w)}r_{\Dstar}, \hspace{1cm} R_1(w) = \frac{V(w)}{h_{A_1}(w)}r_{\Dstar},  \hspace{1cm} R_2(w) = \frac{A_2(w)}{h_{A_1}(w)}r_{\Dstar},
\label{eq:CLN_FFratios}
\end{equation}
where $r_{\Dstar} = \frac{2 \sqrt{m_B m_{\Dstar}}}{m_B + m_{\Dstar}}$. The final expressions for the leading form factor and for the form-factor ratios are given as
\begin{align}
     h_{A_1}(w) &= h_{A_1}(1)[1 - 8\rho^2 z(w) + (53 \rho^2 - 15)z^2(w) - (231\rho^2 - 91)z^3(w)], \notag\\
     R_1(w) &= R_1(1) - 0.12(w - 1) + 0.05(w - 1)^2, \notag \\
     R_2(w) &= R_2(1) + 0.11(w - 1) - 0.06(w - 1)^2, \notag \\
     R_0(w) &= R_0(1) - 0.11(w - 1) + 0.01(w - 1)^2. 
\end{align}
The slope parameter $\rho^2$ and the parameters $R_1(1)$ and $R_2(1)$ are measured in this analysis. As the parameter $R_0(w)$ includes the helicity-suppressed terms in the decay rate, the parameter $R_0(1)$ is fixed.

The BLPR parameterisation~\cite{Bernlochner:2017jka} also uses HQET, including additional $\Lambda_{\rm QCD}/m_{c,b}$ and $\alpha_s$ corrections. All \BztoDstMuNu form factors are described by a single leading Isgur--Wise function $\xi(w)$~\cite{Kenway:1993yp}, in the limit $m_{c,b} \gg \Lambda_{\rm QCD}$. 
Including corrections at the order $\mathcal{O}(\Lambda_{\rm QCD}/m_{c,b})$, the expressions for the helicity amplitudes given in Eq.~\ref{eq:CLN_amplitudes} are functions of $w$, $m_c/m_b$ and $\alpha_s$ as calculated in Ref.~\cite{NEUBERT1992149}. These corrections introduce three subleading Isgur--Wise functions $\hat{\chi}_2(w)$, $\hat{\chi}_3(w)$ and $\eta(w)$, which at the order $\mathcal{O} (\Lambda_{\rm QCD}/m_{c,b}, (w-1))$ can be approximated as 
\begin{align}
    & \hat{\chi}_2(w) \approx \hat{\chi}_2(1) + \hat{\chi}_2'(1)(w - 1), \notag\\
    & \hat{\chi}_3(w) \approx \hat{\chi}_3'(1)(w - 1), \notag\\
    & \eta(w) \approx \eta(1) + \eta'(1)(w - 1).
\end{align}
The form factors for \BztoDstMuNu decays are expressed using six parameters: $\hat{\chi}_2(1)$, $\hat{\chi}'_2(1)$,  $\hat{\chi}'_3(1)$, $\eta(1)$, $\eta'(1)$, and $\bar{\rho}_\ast^2$, a parameter related to the slope of the leading-order Isgur--Wise function.
In BLPR all the aforementioned parameters contribute to the timelike amplitude, in contrast to BGL and CLN parameterisations. 
All of these parameters are measured in this analysis, with the exception of $\hat{\chi}'_3(1)$, which is fixed. 

\section{Detector, dataset and selection}
\label{sec:Detector}

The \lhcb detector, described in detail in Refs.~\cite{LHCb-DP-2008-001,LHCb-DP-2014-002}, is a single-arm forward
spectrometer covering the \mbox{pseudorapidity} range $2<\eta <5$,
designed for the study of particles containing \bquark or \cquark
quarks. The detector used to collect the data analysed in this paper includes a high-precision tracking system
consisting of a silicon-strip vertex detector surrounding the $pp$
interaction region~\cite{LHCb-DP-2014-001}, a large-area silicon-strip detector located
upstream of a dipole magnet with a bending power of about
$4{\mathrm{\,T\,m}}$, and three stations of silicon-strip detectors and straw
drift tubes~\cite{LHCb-DP-2013-003}. Different types of charged hadrons are distinguished using information
from two ring-imaging Cherenkov detectors~\cite{LHCb-DP-2012-003}. Photons, electrons and hadrons are identified by a calorimeter system consisting of
scintillating-pad and preshower detectors, an electromagnetic and a hadronic calorimeter. Muons are identified by a system composed of alternating layers of iron and multiwire proportional chambers~\cite{LHCb-DP-2012-002}. 

Simulated events are used to optimise the signal selection and model the signal and background. In the simulation, $pp$ collisions are generated using \pythia~\cite{Sjostrand:2006za,*Sjostrand:2007gs} with a specific \lhcb configuration~\cite{LHCb-PROC-2010-056}. Decays of hadronic particles are described by \evtgen~\cite{Lange:2001uf}, in which final-state radiation is generated using \photos~\cite{Golonka:2005pn}. The interaction of the generated particles with the detector, and its response, is implemented using the \geant toolkit~\cite{Allison:2006ve, *Agostinelli:2002hh} as described in Ref.~\cite{LHCb-PROC-2011-006}. 
It is ensured that the simulated events describe the data well by applying a set of corrections first introduced in Ref.~\cite{LHCb-PAPER-2022-039}, which uses the same data sample and trigger selection as this analysis.

The online event selection is performed by a trigger~\cite{LHCb-DP-2012-004}, 
which consists of a hardware stage, based on information from the calorimeter and muon
systems, followed by a software stage, which applies full event
reconstruction. 
At the hardware stage, events are selected based on high transverse energy signals in the hadronic calorimeter arising from the \Dzb decay products or triggered by activity unrelated to the signal candidate.
At the software trigger stage, events must contain a \Dzb candidate with transverse momentum $\pt > 2\gevc$. The \Dzb mesons are reconstructed from the $\Kp\pim$ final state. The final-state particles must have $p>5\gevc$, and at least one particle must satisfy $\pt > 1.5\gevc$. The momentum vector of the \Dzb candidates is required to be consistent with originating from one of the primary vertices (PVs) in the event, and the reconstructed invariant mass must be  consistent with the known \Dzb mass~\cite{PDG2024}.

A set of offline selection criteria is applied to \Dzb candidates satisfying the trigger requirements: \Kp and \pim particles produced in the \Dzb decay must be  consistent with their assigned particle identification hypotheses; the \Dzb decay vertex is required to be significantly separated from any PV; and the invariant mass of the \Dzb candidate is required to be within 24\mevcc of the world average value~\cite{PDG2024}, corresponding to three times the mass resolution. The \Dstarm candidate is formed by combining a \Dzb candidate with a pion, satisfying requirements on the kinematic and vertex-fit quality of the decay chain. The mass difference between the \Dstar and \Dzb candidates, $\Delta m = m(\Kp\pim\pim) - m(\Kp\pim)$, is required to be between 144\mevcc and 147\mevcc. The muon candidates are  required to be consistent with a muon signature in the detector, to be significantly separated from any of the PVs and to form a good-quality vertex with the \Dzb candidate. In addition, it must have momentum in the range $6 <p< 100\gevc$ and $\pt> 1.2\gevc$. The latter requirement limits 
the contamination from background decays that include low-momentum muons, such as those originating from \BztoDstTauNu with \decay{\taup}{\mup\neum \neutb}  decays. The $\Dstarm\mup$ combinations are required to have an invariant mass between 2500\mevcc and 5200\mevcc and their momentum vector must point back to the PV. The PV that is most consistent with the flight direction of the \Bz candidate is taken as the associated PV. 
A boosted decision tree (BDT)~\cite{Breiman,AdaBoost}, developed in Ref.~\cite{LHCb-PAPER-2015-025}, classifying additional tracks in an event according to their consistency with originating from a signal $B$-decay vertex, is used to suppress partially reconstructed backgrounds.

An additional sample of candidates is selected in which a track paired with a \Dstarm meson fails the muon particle-identification requirement. This sample is used to model the background of hadrons or electrons misidentified as muons.
In addition, an independent sample of same-sign $\Dstarm \mu^{-}$ candidates is selected to model the background arising from random combinations of particles.

\section{Neutrino momentum reconstruction}
\begin{figure}[tb]  
  \begin{center} 
    \includegraphics[width=0.48\textwidth]{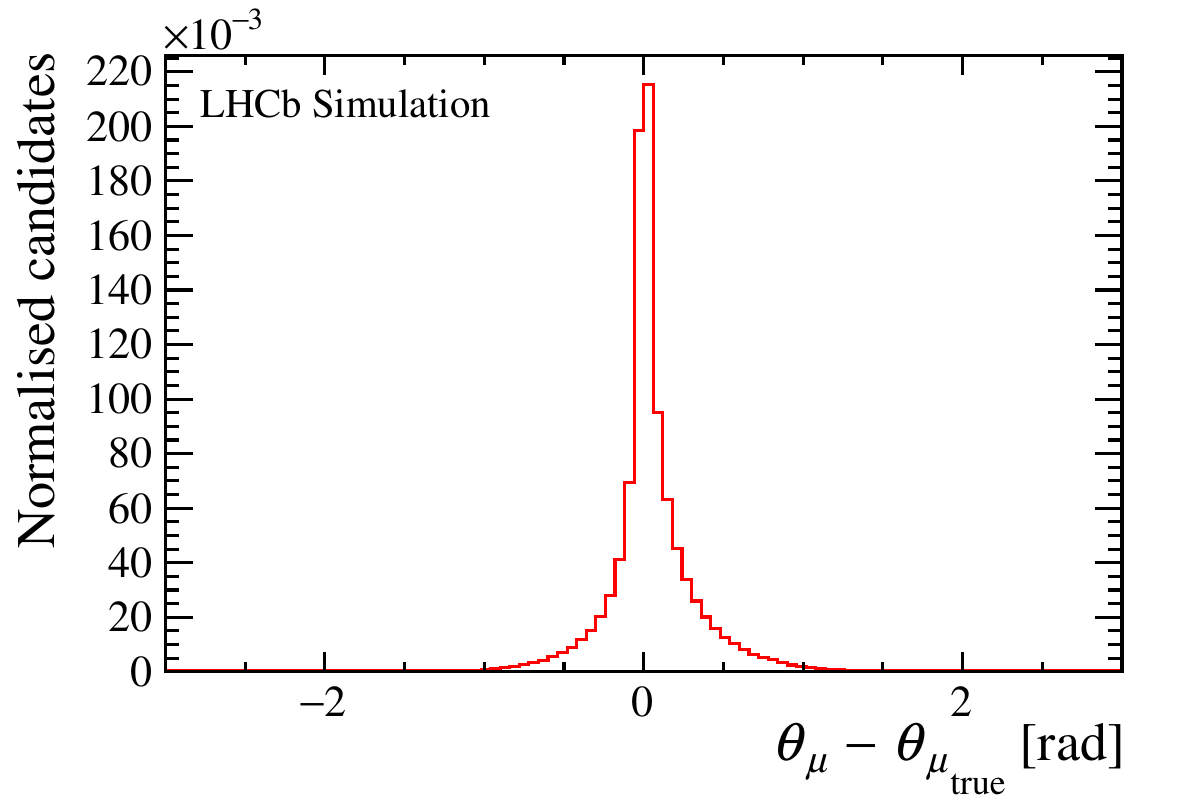}
    \includegraphics[width=0.48\textwidth]{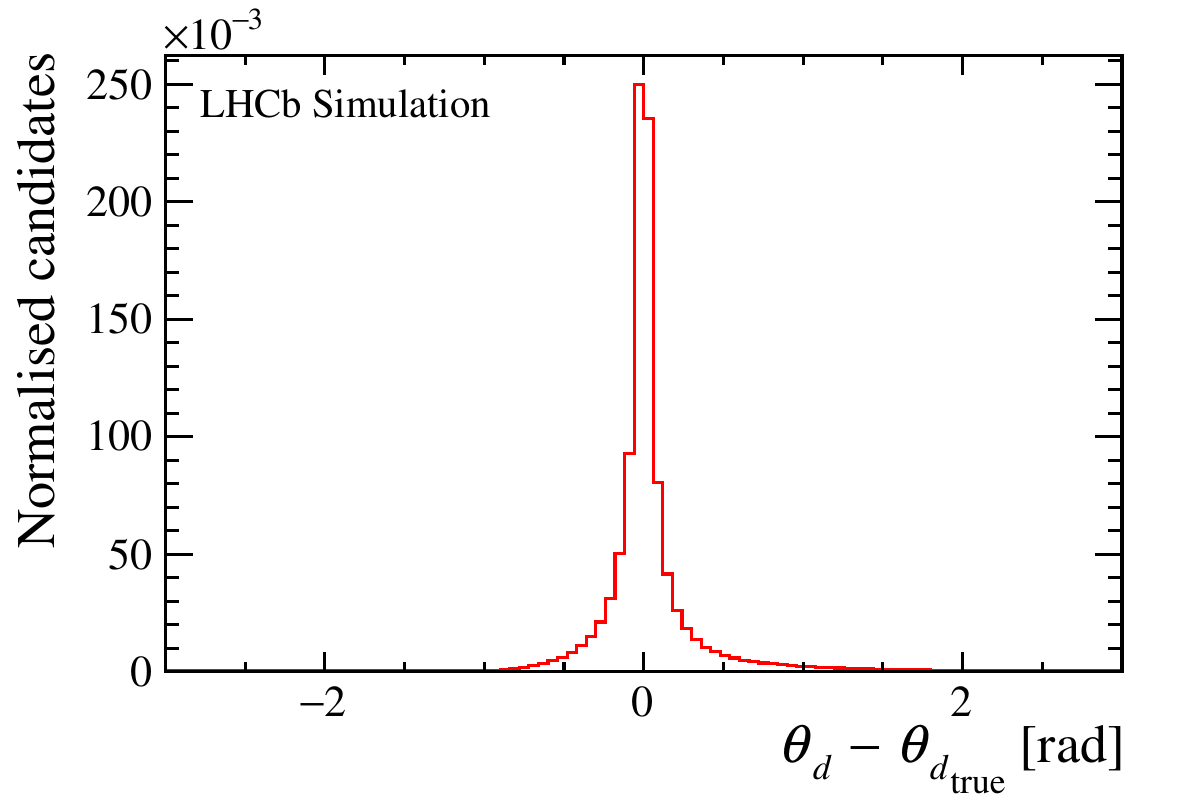}\\
    \includegraphics[width=0.48\textwidth]{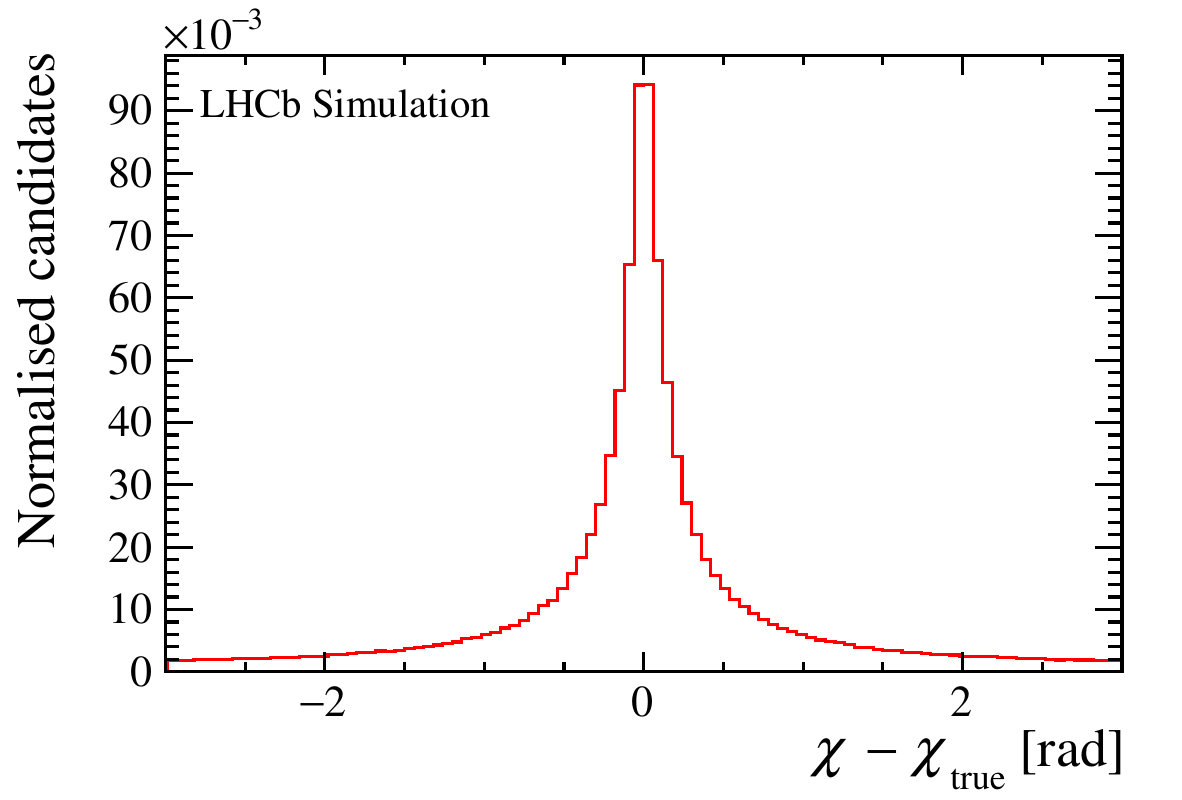} 
    \includegraphics[width=0.48\textwidth]{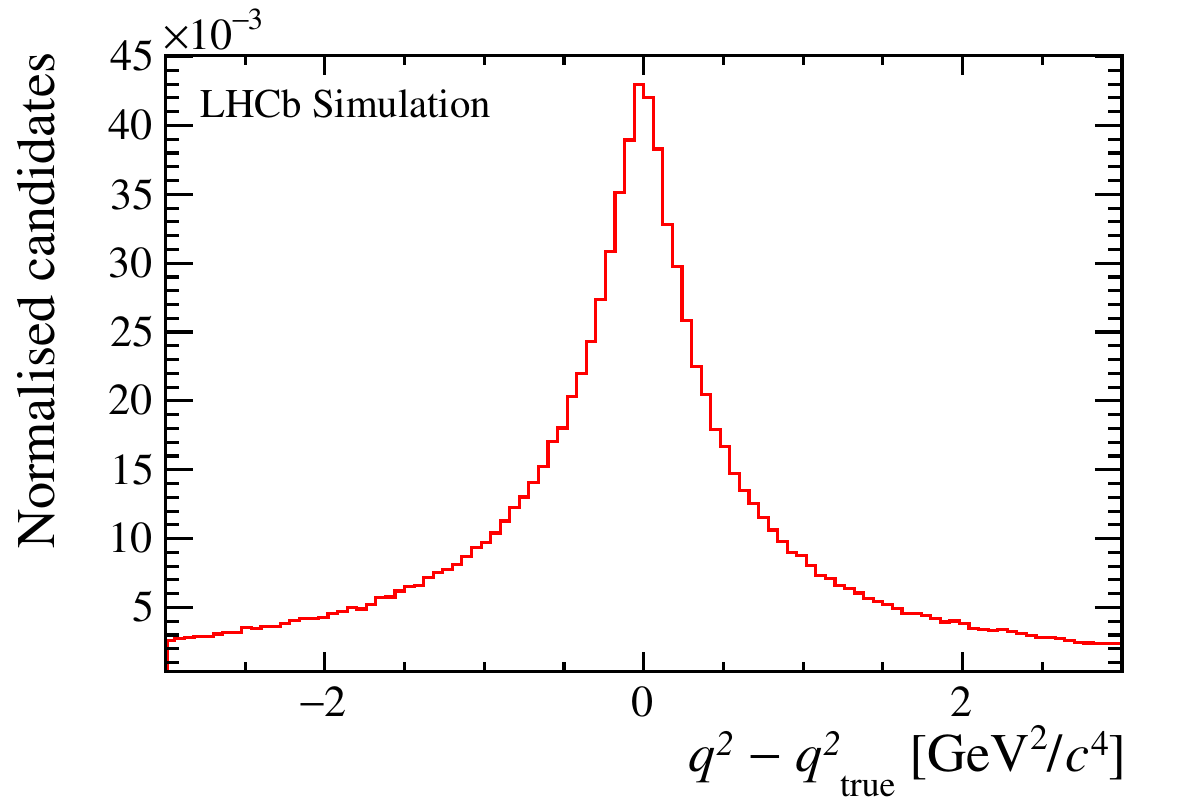}\\ 
  \end{center} 
  \caption{Distributions of resolutions for the three \BztoDstMuNu decay angles and \qsq, determined using simulated events and defined as the difference between the reconstructed and true value for each variable.} 
  \label{fig:resolution}
\end{figure}

Despite the presence of an undetected neutrino in the final state, the \Bz momentum can be estimated by imposing momentum conservation of the visible system with respect to the vector defined between the associated PV and the \Bz decay vertex, and using the known \Bz mass~\cite{PDG2024}. This results in a quadratic equation with a two-fold ambiguity in the \Bz momentum. To resolve the ambiguity, a solution for the \Bz momentum is selected randomly. This estimate of the \Bz meson momentum is used to calculate \qsq and the decay angles $\theta_\mu$, $\theta_d$ and $\chi$ which are used as fit variables. Figure~\ref{fig:resolution} shows the resolutions of the variables that describe the decay, determined using simulated events and defined as the difference between the reconstructed and true value for each variable. Resolutions are observed of 8\% for the angles and 12\% for \qsq full
width at half maximum, calculated normalised with respect to the true value.  
   
The $\msqmiss$  variable is used to separate signal from background components and is calculated with the rest-frame approximation of Ref.~\cite{LHCb-PAPER-2015-025}. In this  approximation, the component of the \Bz momentum along the beam axis ($z$ axis in the LHCb coordinate system) is approximated by $(p_B)_z = (m_B/m_{ \Dstarm \mup} )(p_{\Dstarm \mup})_z $, where $m_B$ is the known $B^{0}$ mass and $m_{\Dstarm \mup}$ and $p_{\Dstarm \mup}$ refer to the visible $\Dstarm \mup$ system.

\section{Fit}
\label{fit-section}
A five-dimensional binned maximum-likelihood fit to the three decay angles, \qsq and \msqmiss is used to characterise the differential decay rate of the signal while exploiting  kinematic differences to separate the signal from background. Each contribution to the fit is modelled using a template histogram derived either from simulation or from specifically selected control samples in data.  Five-dimensional histogram templates are constructed using five intervals for each of the three angles, four intervals in \qsq and three intervals in \msqmiss. The  hadronic form-factor parameters and NP WCs in the signal model are varied using the HAMMER tool~\cite{Bernlochner:2020tfi}, with an extension of the fitting interface implemented in Ref.~\cite{GarciaPardinas:2020yrd}. The fitting interface is designed to  generate weights for the fit templates dynamically during the fit minimisation process. These weights associated with variations of the WCs and form-factor parameters are recalculated for each parameter variation. They are assigned on an event-by-event basis and computed using the truth-level phase-space coordinates ($c_{\rm truth,i}$) of each event $i$ from the simulated samples,
\begin{equation}
 w(\alpha)_i = \frac{d\Gamma}{d\Omega}(\alpha, c_{\textrm{truth},i})
  \bigg{/}
 \frac{d\Gamma}{d\Omega}(\alpha_0, c_{\textrm{truth},i}),
 \label{Hammer_weight}
\end{equation}
where $\alpha_0$ are the nominal parameters of the generated simulated sample and $\Omega$ is the set of variables used to describe the decay rate. Variations in the parameters of interest, $\alpha$ in Eq.~\ref{Hammer_weight}, change the decay dynamics, and these changes subsequently account for the detector response and event reconstruction, leading to consistent modifications in the fitting templates.

 \subsection{Background modelling}
 The most abundant background originates from \BtoDststMuNu decays, including the lowest-lying excited $D^{\ast\ast}$ states: $D_{1}(2420)$, $D^{\ast}_{2}(2460)$ and $D'_{1}(2430)$. These decays are less well-understood than those involving the lower-mass states, despite recent measurements by \belle~\cite{Belle:2022yzd} and \lhcb~\cite{LHCb-PAPER-2024-037}. The Bernlochner--Ligeti--Robinson (BLR) form-factor model~\cite{Bernlochner:2016bci} is used to vary the form-factor parameters for these background decays using the same HAMMER fitting interface as the signal, with Gaussian priors obtained from a fit to an independent control sample measured in Ref.~\cite{LHCb-PAPER-2022-039}. A single component with overall yield determined from the fit accounts for \BtoDststTauNu decays, where $D^{\ast\ast}$ represents the $D_1(2420), D_2^{\ast}(2460)$ and  $D_1'(2430)$ excited states. The background component from \BstoDsstMuNu decays, with $D_s^{\ast\ast}$ indicating the overall contribution from the $D_{s1}(2536)$ and $D_{s2}^{\ast}(2573)$ excited states, is also modelled using BLR model whose parameters are shared with the \BtoDststMuNu modes. 

The background from \BztoDstTauNu decays is modelled with the same form-factor parameterisation as the signal \BztoDstMuNu decay, explained later in the text, having its overall yield as a fit parameter. The form-factor parameters are shared with the signal decay and varied using the HAMMER fitting interface.

An additional background component arises from semileptonic decays to heavier charmed hadrons decaying as $D^{\ast\ast} \to D^{\ast-} \pi \pi$. Given that decays into these heavier charm states are  poorly known, the simulation templates for this component are weighted to include a shape variation that depends linearly on the true \qsq. 
This shape variation is determined using data control regions enriched in these decays, as described in Ref.~\cite{LHCb-PAPER-2022-039}. 
The background from \BtoDstHcX with \decay{H_{c}}{\mup X}, where $H_{c}$ is a $c$ hadron, and $X$ and $X'$ represent any number of particles originating from the $H_{c}$ or $b$ hadrons, is modelled using simulation with shape corrections. The correction is implemented by assigning event weights that account for the unknown branching fractions and kinematic distributions of these decays, thereby modifying the template shape as a function of the true invariant mass of the two- or three-body system. The composition and parameters of the shape corrections are taken from the control sample enriched with \BtoDstHcX decays designed in Ref.~\cite{LHCb-PAPER-2022-039}. The uncertainties of all of the above shape variations are propagated as systematic uncertainties. 

The background arising when a hadron or electron track is misidentified as the muon candidate (misID) is described using the method developed in Ref.~\cite{LHCb-PAPER-2022-039}. A control sample is selected from data by applying the same requirements as for the signal, while failing the muon-identification criteria. This sample consists of different types of particles, each with a different probability to be misidentified as a muon. 
To understand its composition, the control sample is split into regions based on the particle identification response, with the criteria defining each region designed such that every region is dominated by a particular particle type. For example, the region of particles reconstructed as electrons requires that the particle track is identified as an electron based on the calorimeter and ring imaging Cherenkov detector systems. This region is therefore expected to be dominated by real electrons. The cross-feed between regions is determined by fitting the fraction of candidates in each region. Templates for each particle type are determined from dedicated data calibration samples, with the exception of tracks obtained as a combination of hits not produced by a unique particle, which are obtained from simulation. After the relative abundance of each particle type is determined as a function of the track kinematics, the control sample is weighted by the efficiency, separately for each particle type, to be misidentified as muon. These misidentification efficiencies are also obtained from dedicated data calibration samples. The weighted sample, which accounts for the potential for any type of particle track to be misidentified as the muon candidate, is then used to determine the shape and size of the background expected in the selected sample.

Combinatorial background arises from combinations of unrelated \Dstarm and \mup candidates, or from combinations of unrelated \Dzb and \pim mesons. It is estimated from a sample where the \Dstarm meson is combined with a muon candidate of the same charge (same-sign sample), and from a sample of \Dzb candidates paired with a low-momentum pion with the wrong charge. This same-sign sample ($\Dstarm\mu^{-}$) does not contain backgrounds originating from a single decay, apart from those decays where the muon is a misidentified track, which are accounted for using the misidentification procedure described above. Differences between the same-sign sample and the combinatorial background contaminating the signal sample are quantified by comparing the $\Dstarm \mupm$ invariant mass in the signal and same-sign sample in the region $m(\Dstarm \mupm) >$ 5280\mevcc. This region, dominated by random combinations, provides a pure sample of combinatorial background. A same-sign sample is selected with the same requirement, the corresponding distributions are compared, and a correction to the same-sign sample is derived.
\subsection{Fit configurations}
\subsubsection{SM fits}
\begin{figure}[tb] 
  \begin{center}
    \includegraphics[width=0.48\textwidth]{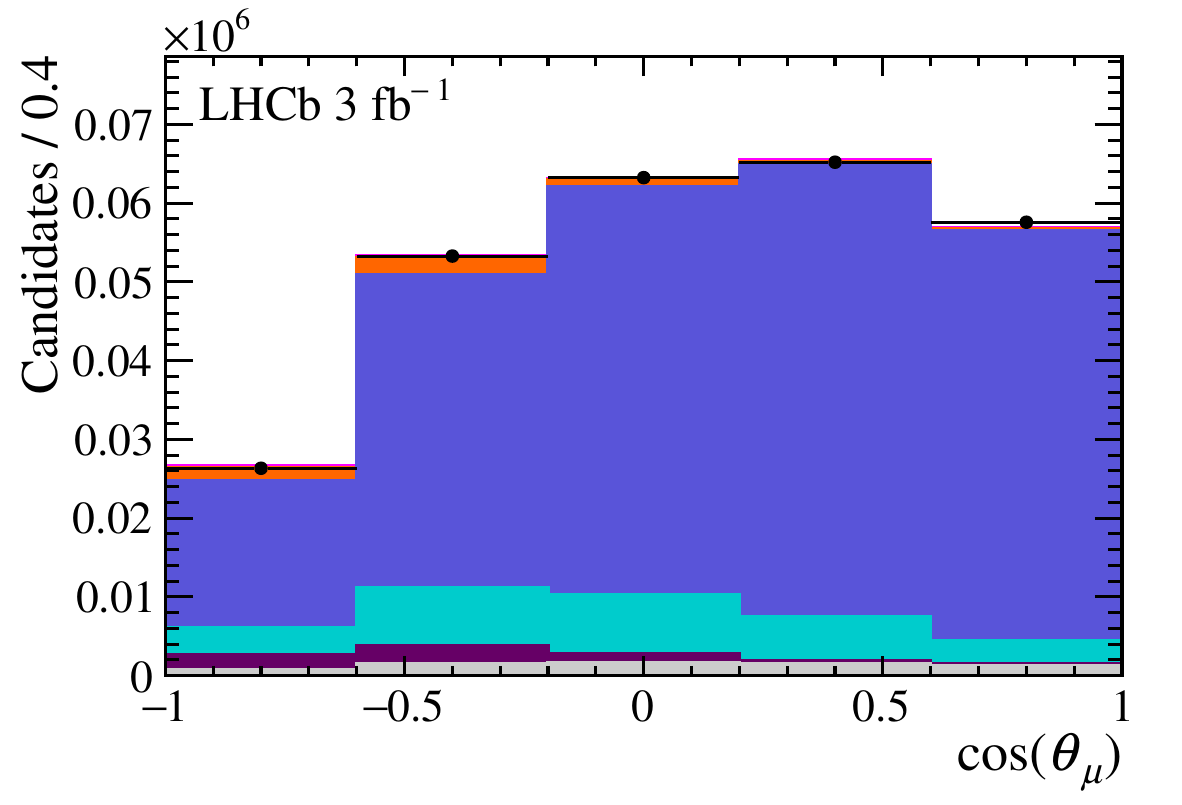}
    \includegraphics[width=0.48\textwidth]{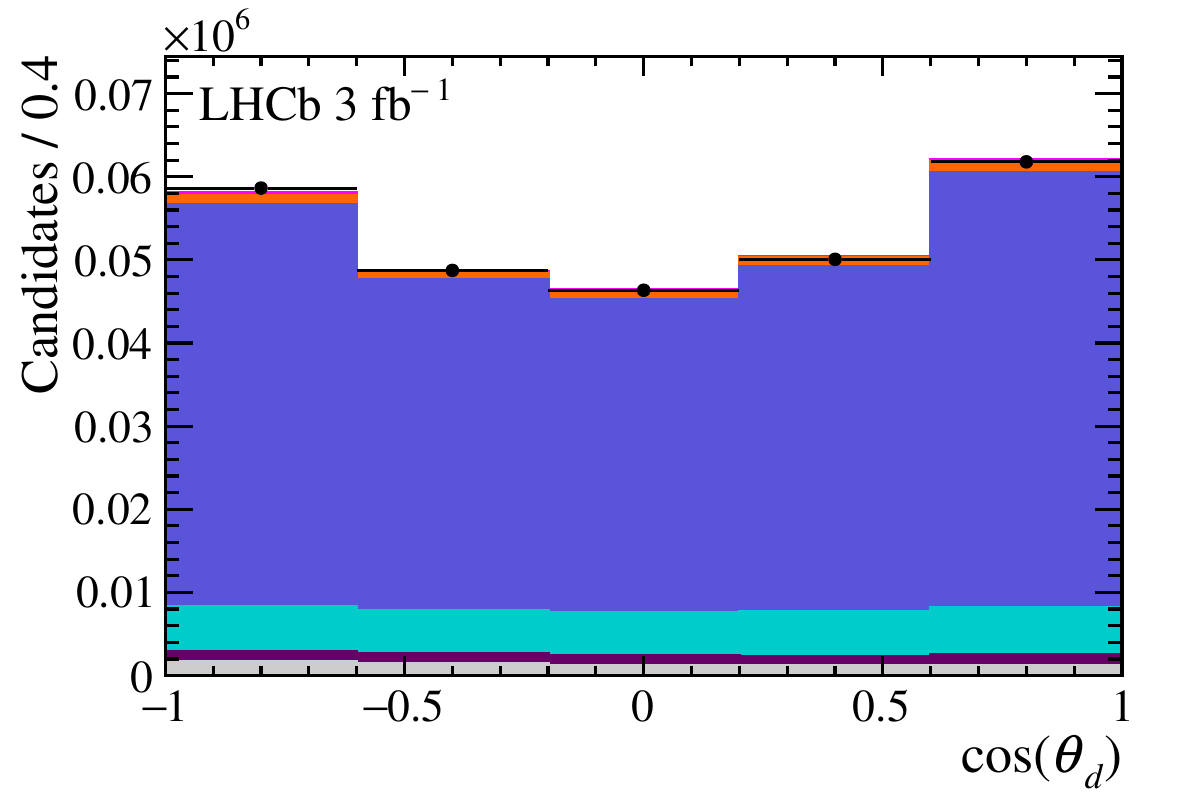}\\
    \includegraphics[width=0.48\textwidth]{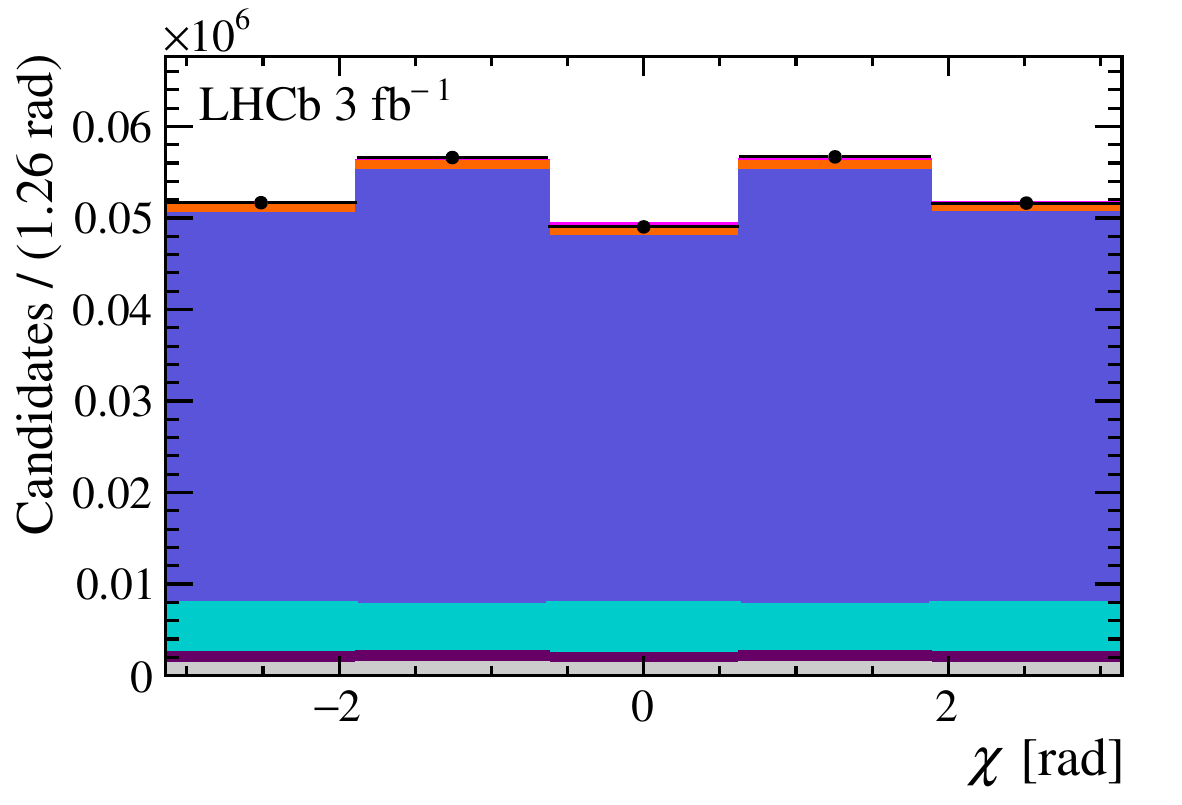} 
    \includegraphics[width=0.48\textwidth]{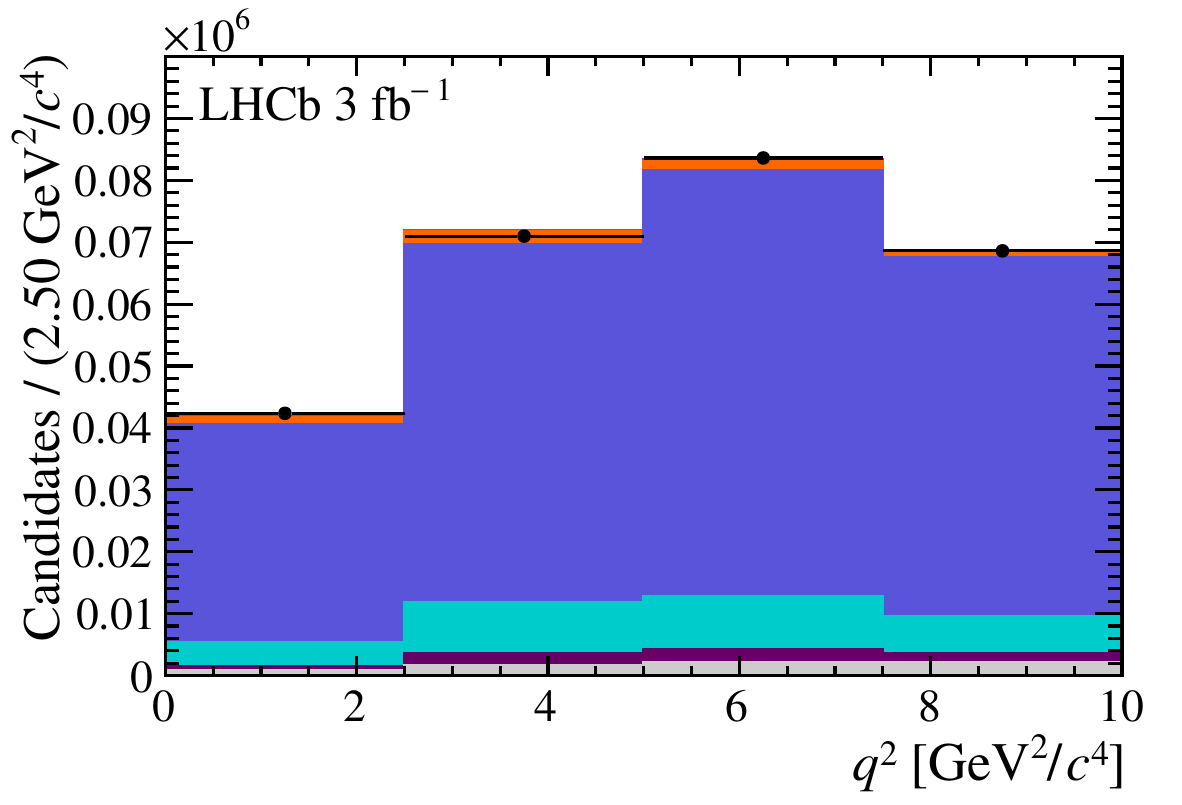}\\
    \includegraphics[width=0.48\textwidth]{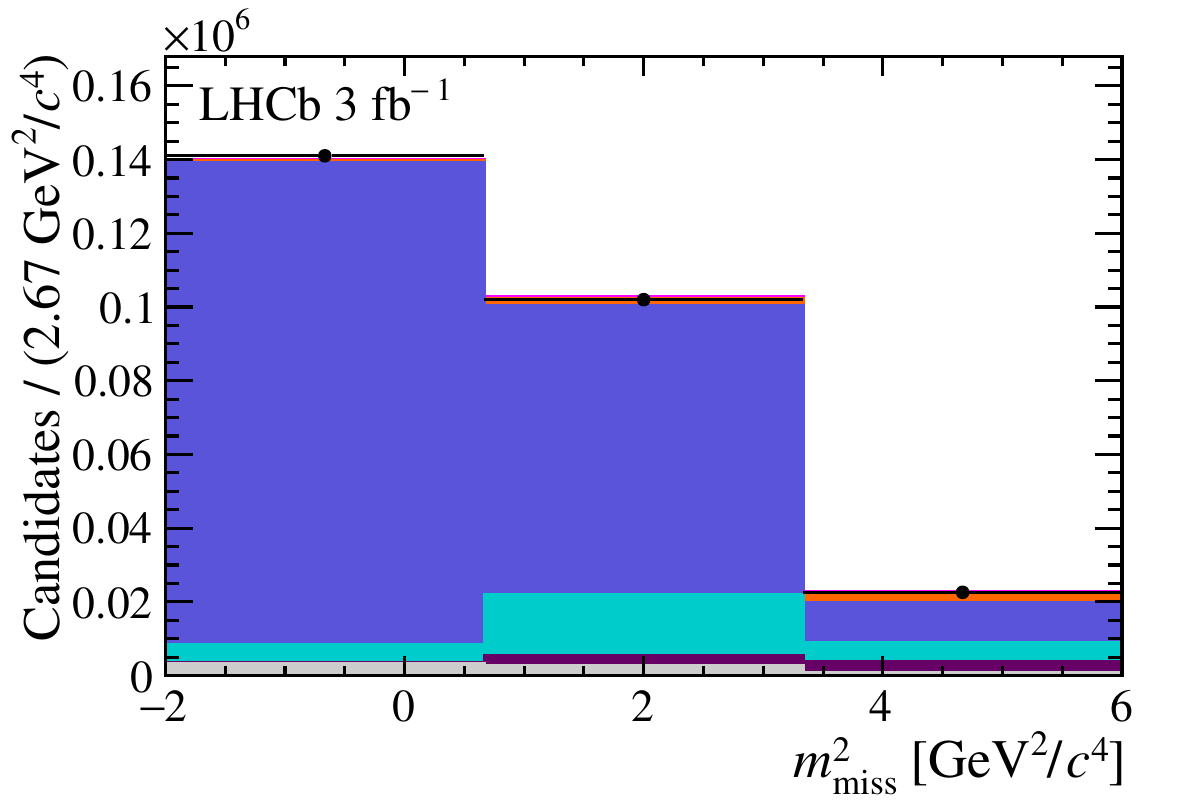} 
    \includegraphics[width=0.48\textwidth]{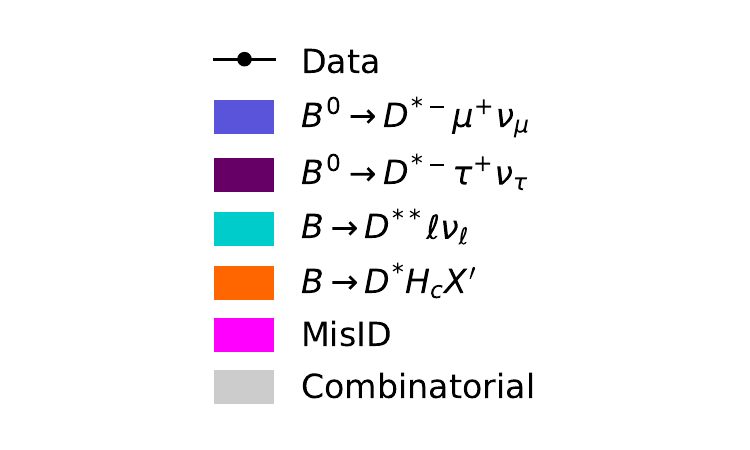}
  \end{center} 
      \caption{Distributions of the decay angles, \qsq and \msqmiss. The projection of the BGL fit model is also shown.}
  \label{fig:Fit}
\end{figure}

Fits to the data are performed making different assumptions for the signal \BztoDstMuNu decays. When the SM is assumed, the hadronic form factors are determined using the BGL,  BLPR~ and CLN formalisms. The projections for the fit using the BGL parameterisation are shown in Fig.~\ref{fig:Fit}. The fit exhibits a $\chi^2$ per degree of freedom of 1.2 indicating a good description of data.  A total of
 $(220.4 \pm 1.1)\times 10^3$ 
signal decays are observed with an estimated signal fraction of 80\%. 

The Bayesian Information Criterion (BIC)~\cite{10.1214/aos/1176344136} method is used to choose the order of the BGL coefficient series  and hence the set of parameters best determined with this dataset. The BIC score $\chi^2 +k \ln (n)$, where $k$ and $n$ are the numbers of model parameters and  bins, is calculated for every possible combination of parameters. The configuration having the lowest BIC score is chosen as the  baseline where the corresponding $a_i, b_i$ and $c_i$ series in Eqs.~\ref{eq:BGL_FF} are truncated at $n = 1, 1$ and $2$, respectively. This leads to having $a_0$, $a_1$, $b_1$, $c_1$, and $c_2$ as free parameters in the fitting procedure. 
The value of $b_0$ is fixed and set to 0.01317, the result of the BGL$_{222}$ fit in Ref.~\cite{Bernlochner:2019ldg}, because this analysis is not sensitive to the overall normalisation.
The helicity-suppressed parameters $d_0$ and $d_1$ are fixed to the central values of the predictions from Ref.~\cite{Bigi:2017jbd}, \ie $d_0 = 0.060 \pm 0.009$ and $d_1 = -0.317 \pm 0.170$.  These values are obtained from a simultaneous fit that contains lattice and input from experimental data. Their corresponding uncertainties are propagated as systematic uncertainties. All BGL parameters are shared between \BztoDstMuNu and \decay{\Bz}{ \Dstarm \taup \neut} decays.

When using the BLPR formalism, the $\chi_{3}'(1)$ parameter is not varied in the fit because it does not affect the shape of the \BztoDstMuNu decay rate. The central value of the $\chi_{3}'(1)$ prediction, $0.05 \pm 0.02$, provided in Ref.~\cite{Bernlochner:2017jka}, is used to fix this parameter in the fit, with a  systematic uncertainty assigned to account for the uncertainty of the prediction.

For comparison with previous measurements, a fit using the CLN parameterisation is also presented. The $R_{0}(1)$ parameter is fixed to a value of 1.15 given the limited sensitivity of this measurement to the helicity-suppressed amplitude. To assess a potential systematic uncertainty due to this choice, this value is varied within 10$\%$ uncertainty according to predictions of  Ref.~\cite{Fajfer:2012vx}.
A summary of the free and fixed parameters across the three fit configurations for BGL, BLPR and CLN is given in Table~\ref{tab:fitconfigSM}.

\begin{table}[tbp]
\setlength{\tabcolsep}{3pt}
\centering
\caption{Fit parameters for the BGL, BLPR and CLN parameterisations considered in this measurement. The second column lists the parameters measured in this work, while the third column contains the parameters fixed in the fit together with their values.}
\label{tab:fitconfigSM}
\begin{tabular}{lccc}
    & Parameters & Free & Fixed  \\ \hline 
    & BGL & $ a_0$, $a_1$, $b_1$, $c_1$, $c_2$ & $b_0 = 0.013$, $d_0 = 0.060$, $d_1 = -0.317$ \\
    & BLPR & $ \bar{\rho}_*^2$, $\chi_2(1)$, $ \chi_2'(1)$, $ \eta(1)$, $\eta'(1)$ & $\chi_3'(1) = 0.05$\\
    & CLN & $R_1(1)$, $ R_2(1)$, $ \rho^2$ & $R_0(1) = 1.15$\\
\hline
\end{tabular}
\end{table}
\subsubsection{New Physics fits}
Five NP scenarios are considered and their corresponding Wilson coefficient parameters determined through fits to data. The BLPR formalism is  used to describe the hadronic form factors for the signal which are determined simultaneously with the WCs. At present, BLPR is the only parameterisation in the HAMMER tool that permits the WCs to be treated as free parameters. In this work the $V_{LL}$ Wilson coefficient is fixed to the SM value. Each of the NP scenarios probes a specific class of proposed NP interactions: the scalar ($S_{LL}$) is motivated by charged-Higgs models, the vector ($V_{RL}$) by vector-like doublet models~\cite{Jung:2018lfu}. The other scenarios are sensitive to a broader class of NP models, including leptoquarks, and are probed by allowing multiple WCs to vary simultaneously, adding the tensor ($T_{LL}$) to the two above \cite{Jung:2018lfu}. A summary of the Wilson coefficient parameters across the five NP scenarios is given in Table~\ref{tab:fitconf_NP}.

The first three NP scenarios assume a NP structure that modifies one Wilson coefficient at a time: $S_{LL}$, $V_{RL}$ or $T_{LL}$, where its real and imaginary parts are measured. The remaining two NP scenarios considered have less stringent assumptions on the NP structure. Given that only marginal sensitivity to the imaginary parts of the WCs is expected in this \CP-averaged analysis, a fit configuration assuming only real $S_{LL}$, $V_{RL}$ and $T_{LL}$ coefficients is presented. The other Wilson coefficient configuration has the parameters defined as combinations of the WCs, following Ref.~\cite{Bobeth:2021lya}, as 
\begin{align}
    & C_{V} = V_{RL} + V_{LL} \, , \hspace{0.5cm} C_{A} = V_{RL} - V_{LL}\, ,
    \hspace{0.5cm} C_{P} = S_{RL} - S_{LL}\, , \hspace{0.5cm} T_{LL}\, .
    \label{wcs-reparameterisation}
\end{align}

As $V_{LL}$ is fixed in this measurement, the only free parameter from the vector WCs is  $V_{RL}$. The pseudoscalar Wilson coefficient is defined as $\Real(C_P) = \Real(S_{RL}) - \Real(S_{LL})$, $\Imag(C_P) = \Imag(S_{RL}) - \Imag(S_{LL})$. Only this combination of $S_{RL}$ and $S_{LL}$ is relevant  to \BztoDstMuNu decays because the scalar quark current does not contribute. Since the overall phase is unobservable, one coefficient can be fixed to be real and positive, with the tensor Wilson coefficient chosen arbitrarily. Therefore, the set of parameters determined in this fit configuration is: $\Real(C_P)$, $\Imag(C_P)$, $\Real(V_{RL})$, $\Imag(V_{RL})$ and $\Real(T_{LL})$.
In all NP scenarios the BLPR form-factor parameters are determined simultaneously with the WCs where, in addition to the fixed value of $\chi_{3}'(1)$ noted previously, the $\chi_{2}(1)$ coefficient is fixed to the value measured in the SM BLPR scenario from this analysis. A systematic uncertainty is associated with this choice.

\begin{table}[tbp]
\centering
\caption{Fit parameters for the five NP scenarios considered in this measurement. The $V_{LL}$ parameter in the table represents the NP $V_{LL}$ Wilson coefficient (following Eq.~\ref{eq:H_NP}), which is fixed to zero since its SM value is assumed, see text for details. The BLPR form-factor parameters are determined simultaneously with the WCs in each NP scenario with the configuration given in the last row.}
\label{tab:fitconf_NP}
\resizebox{\textwidth}{!}{ 
\begin{tabular}{lccc}
    & Parameters & Free & Fixed \\ \hline
    & Single Wilson coefficient & $\Real(S_{LL})$, $\Imag(S_{LL})$ & $V_{LL}$ = 0 \\[1ex]
    
    & Single Wilson coefficient & $\Real(V_{RL})$, $\Imag(V_{RL})$ & $V_{LL}$ = 0 \\[1ex]
    
    & Single Wilson coefficient & $\Real(T_{LL})$, $\Imag(T_{LL})$ & $V_{LL}$ = 0 \\[1ex]
    
    & Multiple Wilson coefficient & $\Real(S_{LL})$, $\Real(V_{RL})$, $\Real(T_{LL})$ & $V_{LL}$ = 0\\[1ex]
    
    & Multiple Wilson coefficient & $\Real(C_P)$, $\Imag(C_P)$, $\Real(V_{RL})$,    & $V_{LL}$, $\Imag(T_{LL})$ = 0\\
     &   &  $\Imag(V_{RL})$, $\Real(T_{LL})$ $>$ 0  & \\[0.5ex] \hline 
     \\  [-2ex]
    & BLPR & $\bar{\rho}_*^2$, $ \chi_2'(1)$, $ \eta(1)$, $\eta'(1)$ & $\chi_2(1)= -0.11$, $\chi_3'(1) = 0.05$ \\ [0.7ex] 
\hline
\end{tabular}
}
\end{table}

\subsection{Fit validation and uncertainty coverage}
The stability, potential biases and uncertainty coverage of the fit results are validated using pseudoexperiments for each fit configuration. Pseudoexperiments are generated from the total fit model, with Poisson fluctuations applied to the number of events of each component and best fit values for the rest of the fit parameters.

For the SM form-factor fits, all the parameters show well-estimated uncertainties and unbiased behaviour, except for the BLPR parameters $\bar{\rho}_{\ast}^2$ and $\eta'(1)$, where corrections are applied to account for biases of the order 10\% of the statistical uncertainty.
In the fits where a single Wilson coefficient is measured at a time, the pseudoexperiments for $V_{RL}$ show unbiased results with a correct uncertainty coverage. However, this is not the case for $S_{LL}$ and $T_{LL}$ where a non-Gaussian behaviour is observed in the imaginary components of the parameters. Hence, a two-dimensional Feldman--Cousins scan is performed to obtain the correct uncertainty coverage for the real and imaginary parts of $S_{LL}$ and $T_{LL}$. For the scenarios where multiple WCs are extracted simultaneously, the pseudoexperiment study shows Gaussian behaviour of the likelihood, despite a small underestimation of the asymmetric uncertainty for the scalar and tensor WCs, as calculated by MINOS~\cite{James:1975dr}, and bias in the central values. Given the Gaussian behaviour, the uncertainties are scaled to include  68\% of the generated values of the pseudoexperiments. A scaling factor of 1.1 is applied to the uncertainties of the real $S_{LL}$ and $T_{LL}$ WCs, while a factor of 0.93 is applied to uncertainty of the imaginary $C_P$. The remaining WCs show good coverage and are unscaled. The residual distributions, defined as the difference between the fitted and true values in the pseudoexperiments, are used to estimate the biases. 
The biases are corrected by estimating the mode of the multidimensional residual distribution of the WCs obtained by kernel density estimation (KDE). A systematic uncertainty is assigned to this estimate as the difference between the mean of the one-dimensional projections of the residual distributions and the mode. 

\section{Systematic uncertainties}
\label{sec:syst}

Table~\ref{tab:FF_systematics} summarises the systematic uncertainties assigned to each parameter in the three SM form-factor fits, while Table~\ref{tab:NPWC_systematics} shows the uncertainties for each parameter in the five NP scenarios.

The systematic uncertainties that affect this measurement include the limited size of the simulated samples used for the fit templates, residual differences between corrected simulation and data, choice of fixed form-factor parameters, modelling of background components, and Coulomb corrections. In the BGL form-factor fit a systematic uncertainty is associated with the truncation of the BGL form-factor series expansion. The  NP Wilson coefficient measurement is  affected by the NP contributions assumed in \decay{\Bz}{\Dstarm\taup\neut} decays. In addition, the multiple Wilson coefficient scenario is affected by the bias correction, discussed in Sect.~\ref{fit-section}.

\begin{table}[tbp]
\setlength{\tabcolsep}{3pt}

\centering
\caption{Systematic uncertainties affecting the SM measurement of hadronic form-factor parameters. The total systematic uncertainties are obtained assuming no correlations among the contributions.}
\label{tab:FF_systematics}

\begin{tabular}{crrr|rrrrr|rrrrr}
& \multicolumn{8}{c|}{\bfseries Uncertainties ($\times 10^{-3}$)} & \multicolumn{5}{c}{\bfseries Uncertainties ($\times 10^{-2}$)} \\
\hline
  & \multicolumn{3}{c|}{CLN} & \multicolumn{5}{c|}{BGL} & \multicolumn{5}{c}{BLPR} \\
  \hline
 Systematic source & $R_1(1)$ & $ R_2(1)$ & $\rho^2$ & $a_0$ & $a_1$ & $b_1$ & $c_1$ &  $c_2$ & $\bar{\rho}_*^2$ & $\chi_2(1)$ & $ \chi_2'(1)$ & $ \eta(1)$ &  $\eta'(1)$\\ 
 \hline 
Sim.  size & 13 & 12 & 16 & $<$1 & 19 & 4 & 1 & 22 &  2.4 & 8.7 & 15\phantom{1.} & 10\phantom{1.} & 42\phantom{1.} \\ 
Sim. corr. &  47 & 29 & 18 & 2 & 10 & 30 & 4 & 5 &  2.5 & 27\phantom{1.} & 15\phantom{1.} & 34\phantom{1.} & 18\phantom{1.} \\
BGL truncation & -- & -- & -- & $<$1 & 6 & $<$1 & $<$1 & 5 & -- & -- & -- & -- & -- \\
Fixed $d_i$ parameters & -- & -- & -- & $<$1 & 5 & $<$1 & $<$1 & 9 & -- & -- & -- & -- & -- \\
Fixed $b_0$ parameter & -- & -- & -- & $<$1 & 3 & $<$1 & $<$1 & 4 & -- & -- & -- & -- & -- \\
Fixed $R_0$ parameter & 1 & 1 & 3 & -- & -- & -- & -- & -- & -- & -- & -- & -- & -- \\
Fixed $\chi_3'$ parameter & -- & -- & -- & -- & -- & -- & -- & -- & $<$0.1 & 3.4 & 1.6 & 1.8 & 9\phantom{1.}\\
MisID model & 4 & 1 & 1 & $<$1 & 16 & $<$1 & $<$1 & 10 & 0.1 &  1.8 & 0.3 & 3.2 & 0.5 \\
Bkg. model & $<$1 & $<$1 & $<$1 & $<$1 & $<$1 & $<$1 & $<$1 & $<$1 & $<$0.1 & 0.2 & 0.2 & 0.2 & 0.6 \\
Coulomb corr. & $<$1 & $<$1 & $<$1 & $<$1 & $<$1 & $<$1 & $<$1 & $<$1 & $<$0.1 & 0.3 & 0.2 & 0.5 & 0.6 \\
\hline
Total systematic  & 49 & 31 & 24 & 2 & 28 & 31 & 5 & 27 & 4 & 29 & 21 & 36 & 47 \\
\hline
\end{tabular}

\end{table}

\begin{table}[tbph]
\setlength{\tabcolsep}{3pt}
\centering
\caption{Systematic uncertainties affecting the measurement of the NP WCs. The total systematic uncertainties are obtained assuming no correlations among the contributions.}
\label{tab:NPWC_systematics}
\resizebox{\textwidth}{!}{
\begin{tabular}{crrrrrrrrr|r}
\multicolumn{11}{c}{\bfseries Uncertainties ($10^{-3}$)}\\ \hline Systematic & Sim. & NP in & Sim. & Fixed & Fixed  & MisID & Bkg. & Coulomb & Bias & Total \\ source & size & $B\to D^{\ast}\tau\nu$ & corr. & $\chi_{3}'$  & $\chi_{2}(1)$ & model & model & corr. & corr. & syst.\\ \hline \multicolumn{11}{@{}c}{Single Wilson coefficient fits}\\
\hline $\Real(S_{LL})$ & 81 & 71 & 16 & 27 & 40 & 29 & 2 & 4 & -- & 123 \\
$\Imag(S_{LL})$ & 27 & 18 & 32 & 60 & 50 & $<1$ & 1 & 3 & -- & 91 \\[1.0ex]
$\Real(V_{RL})$ & 6 & 4 & 5 & $<1$ & $<1$ & 4 & $<1$ & $<1$ & -- & 10 \\
$\Imag(V_{RL})$ & 10 & 1 & 7 & 1 & 2 & 1 & $<1$ & $<1$ & -- & 12 \\[1.0ex]
$\Real(T_{LL})$ & 4 & 4 & 2 & $<1$ & 2 & 3 & $<1$ & $<1$ & -- & 7 \\
$\Imag(T_{LL})$ & 1 & $<1$ & $<1$ & $<1$ & $<1$ & $<1$ & $<1$ & $<1$ & -- & 1\\ \hline
\multicolumn{11}{@{}c}{Multiple Wilson coefficient fits}\\ \hline
$\Real(C_P)$ & 81 & 22 & 37 & 13 & 15 & 12 & 1 & $<1$ & 109 & 144 \\
$\Imag(C_P)$ & 74 & 23 & 7 & 47 & 57 & 1 & 1 & $<1$ & 69 & 127 \\
$\Real(V_{RL})$ & 6 & 5 & 5 & 2 & 3 & $<1$ & $<1$ & $<1$ & 1 & 10\\
$\Imag(V_{RL})$ & 10 & 1 & 7 & $<1$ & 3 & 1 & $<1$ & $<1$ & 2 & 13 \\
$\Real(T_{LL})$ & 4 & 4 & 2 & 6 & 6 & 1 & $<1$ & $<1$ & 2 & 11 \\ \hline
\multicolumn{11}{@{}c}{Multiple $\Real$ Wilson coefficient  fit}\\ \hline
$\Real(S_{LL})$ & 89 & 13 & 38 & 32 & 8 & 13 & 1 & $<1$ & 142 & 176 \\
$\Real(V_{RL})$ & 6 & 4 & 5 & $<1$ & $<1$ & 1 & $<1$ & $<1$ & $<1$ & 9 \\
$\Real(T_{LL})$ & 4 & 4 & 2 & 3 & 2 & 1 & $<1$ & $<1$ & 2 & 7 \\ \hline
\end{tabular}
}
\end{table}

The systematic uncertainty due to the limited size of the simulation samples is estimated using templates obtained with alternative samples repeatedly drawn, with replacement, from the original samples~\cite{efron:1979}. The data fit is repeated using the alternative templates, and the systematic uncertainty evaluated as the standard deviation of the resulting distribution of fit results.

Potential residual differences between data and corrected simulation are investigated by using alternative binning and choices of variables. This is implemented via a multistage procedure, with additional weights derived sequentially for each fit configuration. At each stage, these are obtained from three-dimensional histograms constructed from combinations of variables, such as the \Bz-meson flight distance, the \pt of the final-state particles and the consistency that a track was produced at the PV. The additional weights are used to define an alternative fit model. The systematic uncertainty is assessed by comparing the fit results from the alternative and nominal fit results.

To estimate the impact of assuming no NP in  \decay{\Bz}{\Dstar\taup\neut} decays, each of the NP fits to data is repeated 1000 times, in each case assigning a fixed value to the NP WCs in the \decay{\Bz}{\Dstar\taup\neut}  model. The values are selected randomly  from a range that is compatible with the published $R(D)$ and $R(\Dstar)$ measurements\cite{LHCb-PAPER-2022-039,HFLAV23}. The standard deviation of the distribution of the results obtained with the alternative fits is assigned as the corresponding systematic uncertainty.

The systematic uncertainty associated with the truncation of the BGL form-factor parameterisation is estimated by comparing the results obtained with the baseline fit configuration with those from an alternative fit that includes one additional higher-order term in the $a$, $b$ and $c$ series expansion. A set of pseudoexperiments is generated with the alternative fit model model and fitted with the baseline model. For each parameter, the systematic uncertainty is evaluated as the difference between the mean of the fitted-value distribution in the alternative pseudoexperiments and that in the baseline values.

The impact of fixing form-factor parameters, namely $b_{0}$ and $d_{i}$ in the BGL formalism and $\chi_{3}'$ and $\chi_{2}(1)$ in the BLPR one, is assessed with alternative fits sampling different values for these parameters, within the uncertainties reported in Refs.~\cite{Bernlochner:2019ldg},~\cite{Bigi:2017jbd}, and~\cite{Bernlochner:2017jka}, respectively.

The systematic uncertainty due to imperfect modelling of the backgrounds
from hadrons that are misidentified as muons is evaluated by comparing the results obtained using an alternative fit model for this component. This alternative model includes a smearing of the track momentum to account for the decay in flight of pions and kaons into muons. 

The uncertainty in modelling the physics background is estimated by propagating the uncertainty from the shape variation applied to the templates describing  the higher excited \decay{\B}{D^{\ast\ast}\mup\neum} and \decay{\B}{\Dstarm (\decay{H_{c}}{\mup X}) (X')} decays. To achieve this, 1000 fits are performed using alternative shapes that are compatible with those measured in Ref.~\cite{LHCb-PAPER-2022-039}. The standard deviation of the fitted values is taken as the systematic uncertainty.

Corrections for Coulomb interactions are neglected in simulation. The  impact of this is assessed by weighting the simulated candidates included in the \BztoDstMuNu signal template using Eq.~16 of Ref.~\cite{deBoer:2018ipi}. For each parameter, the difference between the results obtained using the alternative and the baseline templates is taken as the systematic uncertainty.

The two largest contributions to the systematic uncertainties in the SM form factor-fits are due to the limited simulated sample sizes and the residual data-simulation differences. For each source of systematic uncertainty, the correlations between the parameters in the form-factor fits are evaluated. The systematic correlations are included in the total correlation shown in Table~\ref{tab:SMresults}.

For the NP Wilson coefficient measurement, the leading contributions to the systematic uncertainties vary with the NP scenario. Typically, they are dominated by the limited simulated samples sizes and the bias correction,  where applicable, followed by the NP contribution in \decay{\Bz}{\Dstarm \taup\neut} decays and residual data-simulation differences.

\begin{table}[btp]
\setlength{\tabcolsep}{3pt}
\centering
\caption{Measured values of the CLN, BGL and BLPR form-factor parameters, where uncertainties are statistical and systematic, respectively. The total correlation matrices are also shown.}
\label{tab:SMresults}
\begin{tabular}{lccccccc}
    & CLN form-factor parameters & \multicolumn{4}{c}{Total correlations} \\ \hline 
    \\ [-2.2ex]
    &  & &  $ R_1(1)$ & $ R_2(1)$ & $ \rho^2$ & & \\  
    $R_1(1)$ & 1.303 $\pm$ 0.032  $\pm$ 0.049  & $  R_1(1)$ & 1.00  & $-0.35$ & \phm0.34 & & \\ 
    $R_2(1)$ & 0.859 $\pm$ 0.014  $\pm$ 0.031  & $ R_2(1)$ &  & \phm1.00 & $-0.70$& & \\ 
    $\rho^2$ & 1.211 $\pm$ 0.020  $\pm$ 0.024  & $ \rho^2$ &  &  & \phantom{$-$}1.00 & & \\[2ex]
&  BGL form-factor parameters & \multicolumn{4}{c}{Total correlations} \\ \hline
    &  & &  $ a_0$ & $  a_1$ & $ b_1$ & $ c_1$ &  $ c_2$\\ 
    $a_0$ & \phm0.026 $\pm$ 0.001 $\pm$ 0.002  & $ a_0$ &  1.00 & $-0.41$ & \phm0.14 & \phm0.45 & $-0.32$\\ 
    $a_1$ & $-0.039$ $\pm$ 0.022  $\pm$ 0.028  & $ a_1$ &  & \phm1.00 & \phm$0.34$ & $-0.14$ & \phantom{$-$}0.05 \\ 
    $b_1$ & $-0.008$ $\pm$ 0.004  $\pm$ 0.031  & $ b_1$ &  &  & \phm1.00 & \phm0.21 & \phm0.18\\  
    $c_1$ & $-0.001$ $\pm$ 0.001  $\pm$ 0.005  & $ c_1$ & &  & & \phm1.00& $-0.77$\\  
    $c_2$ & \phm0.019 $\pm$ 0.026  $\pm$ 0.027  & $ c_2$ &  &  &  &  & \phm1.00\\[2ex]
& BLPR form-factor parameters &  \multicolumn{4}{c}{Total correlations}\\ \hline 
    \\ [-2.2ex]
    &  & &  $ \bar{\rho}_*^2$ & $ \chi_2(1)$ & $ \chi_2'(1)$ & $ \eta(1)$ &  $\eta'(1)$\\ 
   $\bar{\rho}_*^2$ & \phm1.28 $\pm$ 0.03  $\pm$ 0.04    & $\bar{\rho}_*^2$ & 1.00 & \phm0.03 & $-0.28$ & $-0.23$ & \phm0.43 \\ 
    $\chi_2(1)$ & $-0.11$ $\pm$ 0.12  $\pm$ 0.29  &  $\chi_2(1)$ & & \phm1.00 & \phm0.25 & $-0.59$ & $-0.43$\\ 
    $\chi_2'(1)$ & \phm0.38 $\pm$ 0.18  $\pm$ 0.21  &  $\chi_2'(1)$ & & & \phm1.00 & \phm0.29 & $-0.85$\\ 
    $\eta(1)$ & \phm0.43 $\pm$ 0.14  $\pm$ 0.36   &  $\eta(1)$  &  &  & & \phm1.00 & $-0.30$ \\  
    $\eta'(1)$ & $-0.52$ $\pm$ 0.52  $\pm$ 0.47  &  $\eta'(1)$ &  &  &  & & \phm1.00 \\ 
\hline
\end{tabular}
\end{table}

\section{Results}
\subsection{Form-factor parameters}
\label{form-factor-results}
The measured values for the hadronic form-factor parameters using BGL, BLPR and CLN parameterisations are reported in Table~\ref{tab:SMresults}. The measured values of the BGL parameters are subject to  the unitarity constraint defined in Eq.~\ref{unitarity_BGL}. The total correlation in Table~\ref{tab:SMresults} includes both the statistical and systematic correlations between the parameters. For completeness, the statistical correlations are given in Table~\ref{tab:SMresults-correlations} in the Appendix. 

 \begin{figure}[t] 
  \begin{center}
    \includegraphics[width=0.48\textwidth]{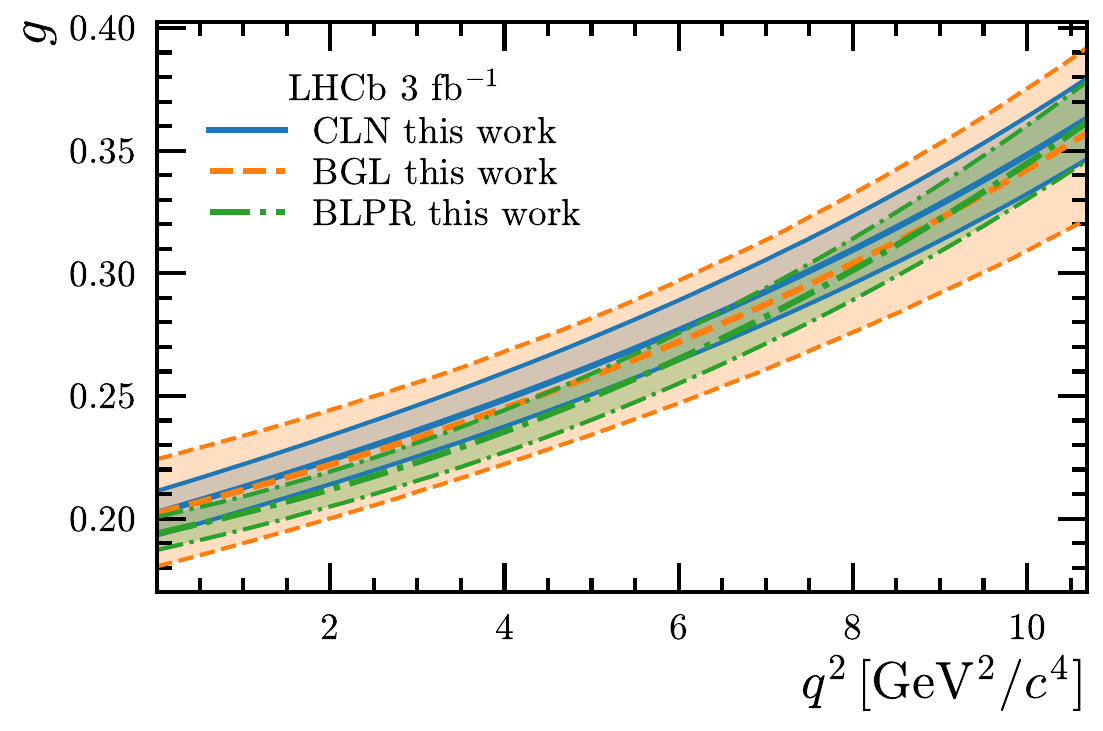}
    \includegraphics[width=0.48\textwidth]{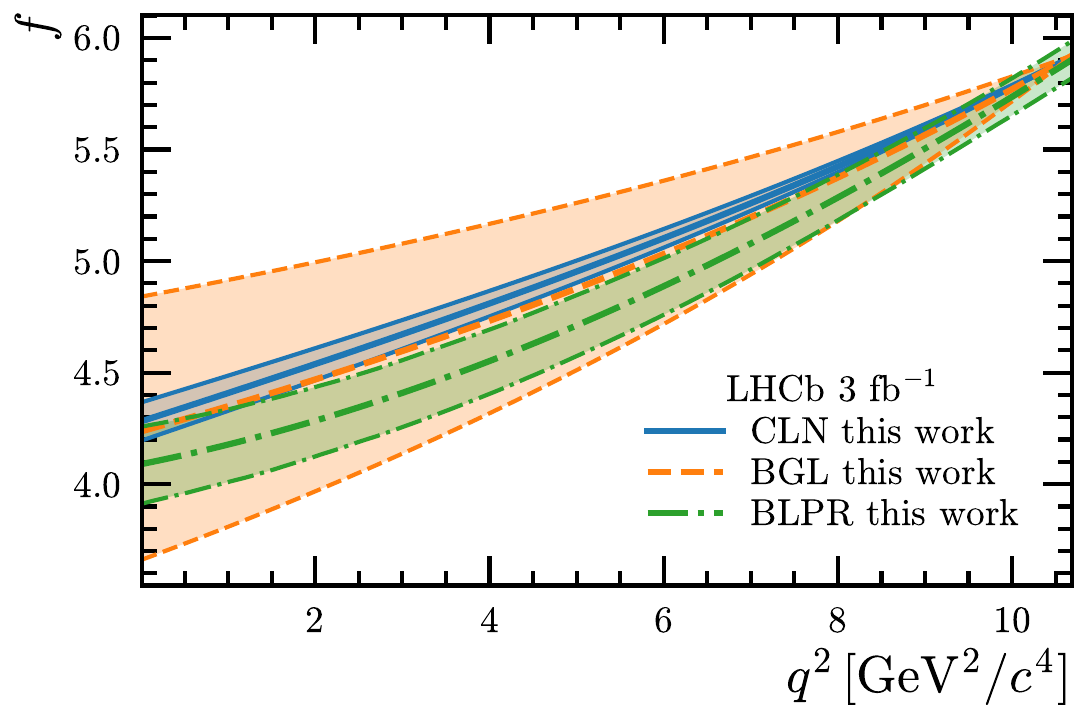}\\
    \includegraphics[width=0.48\textwidth]{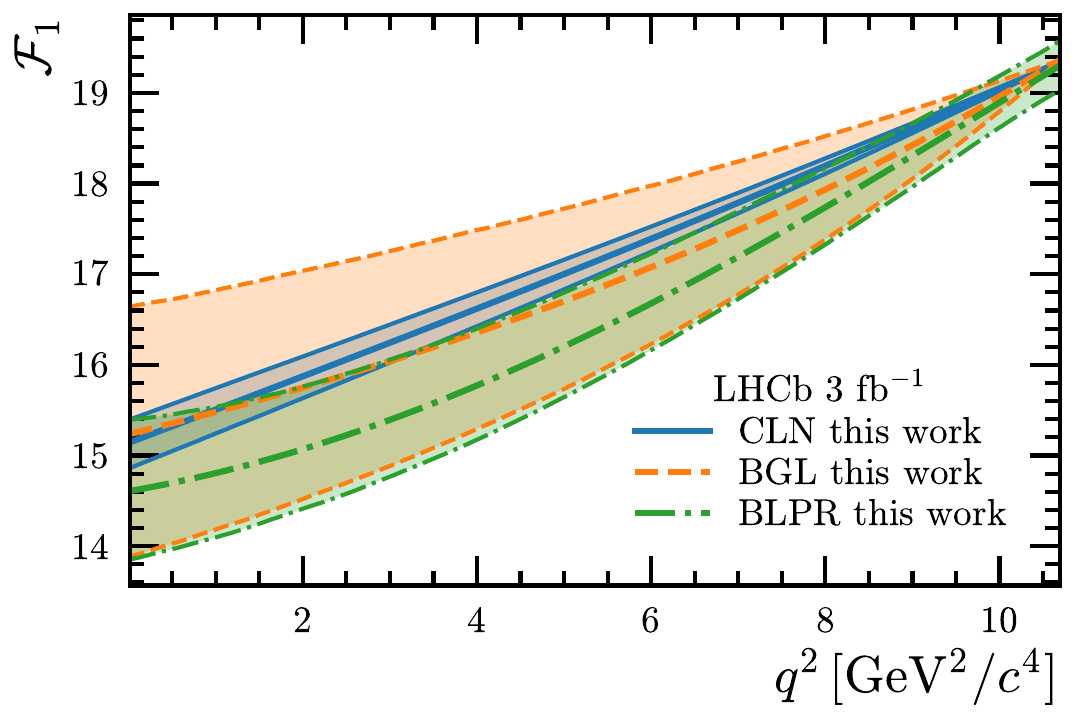} 
    \includegraphics[width=0.48\textwidth]{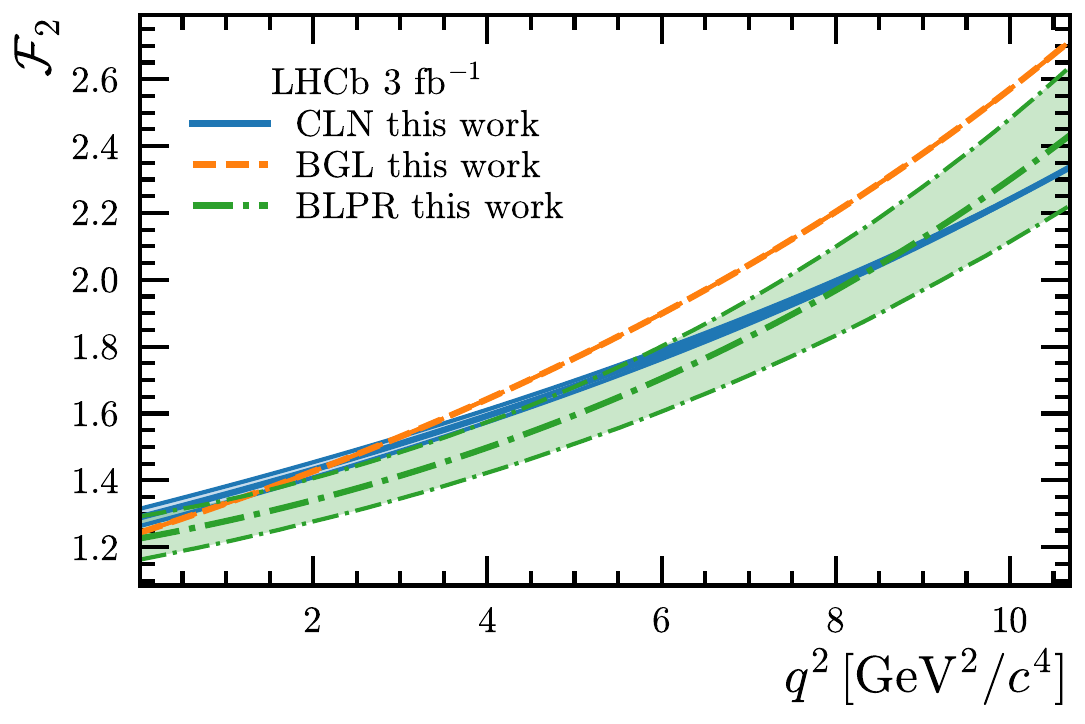}\\
  \end{center} 
  \caption{Comparison in the BGL form-factor basis for the results of CLN, BGL and BLPR  parameterisations. The uncertainty bands are derived using the uncertainties and total correlations from Table~\ref{tab:SMresults}. The BGL form-factor parameters associated to $\mathcal{F}_{2}$ are fixed in this measurement and therefore the uncertainty band is not available. For CLN, 
$R_0(1)$ is fixed and the band reflects only the uncertainty propagated from $\rho^2$.}
  \label{fig:formfactor_parameterisations}  
\end{figure}
\begin{figure}[tbp] 
  \begin{center}
    \includegraphics[width=0.48\textwidth]{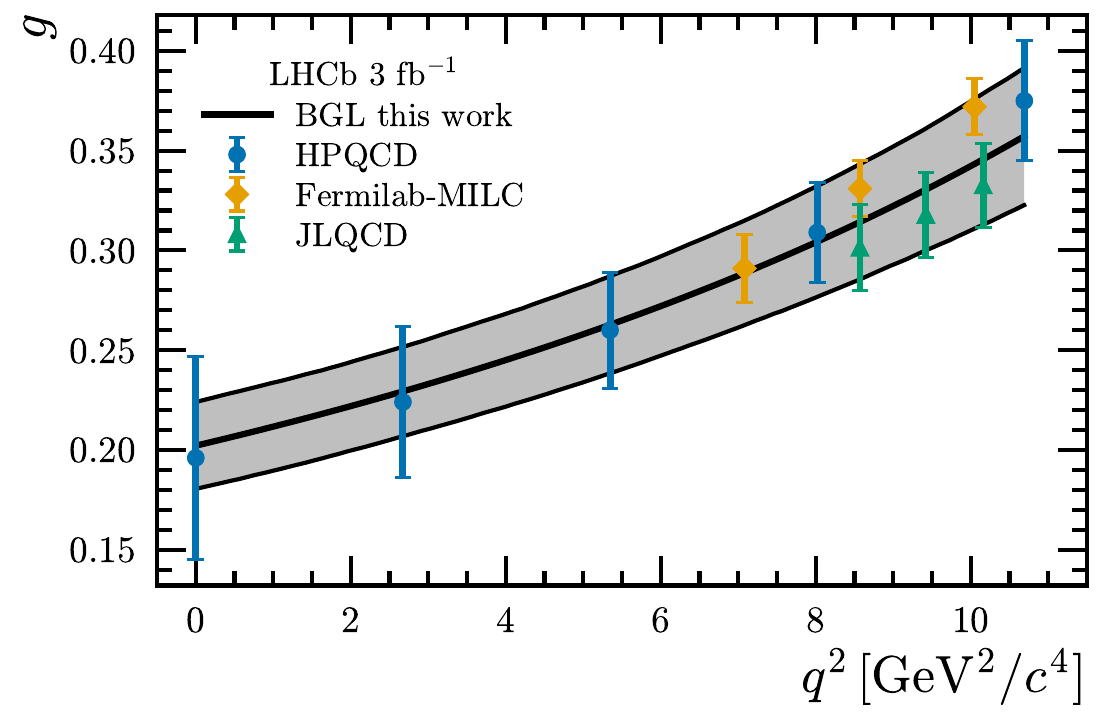} 
    \includegraphics[width=0.48\textwidth]{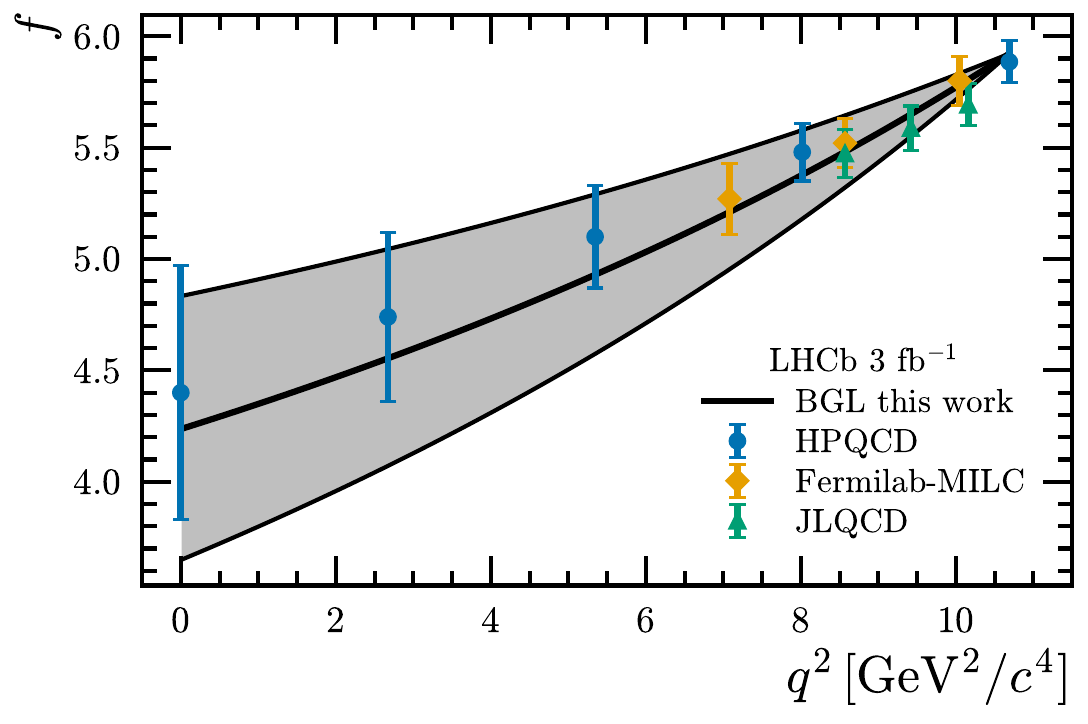}\\
    \includegraphics[width=0.48\textwidth]{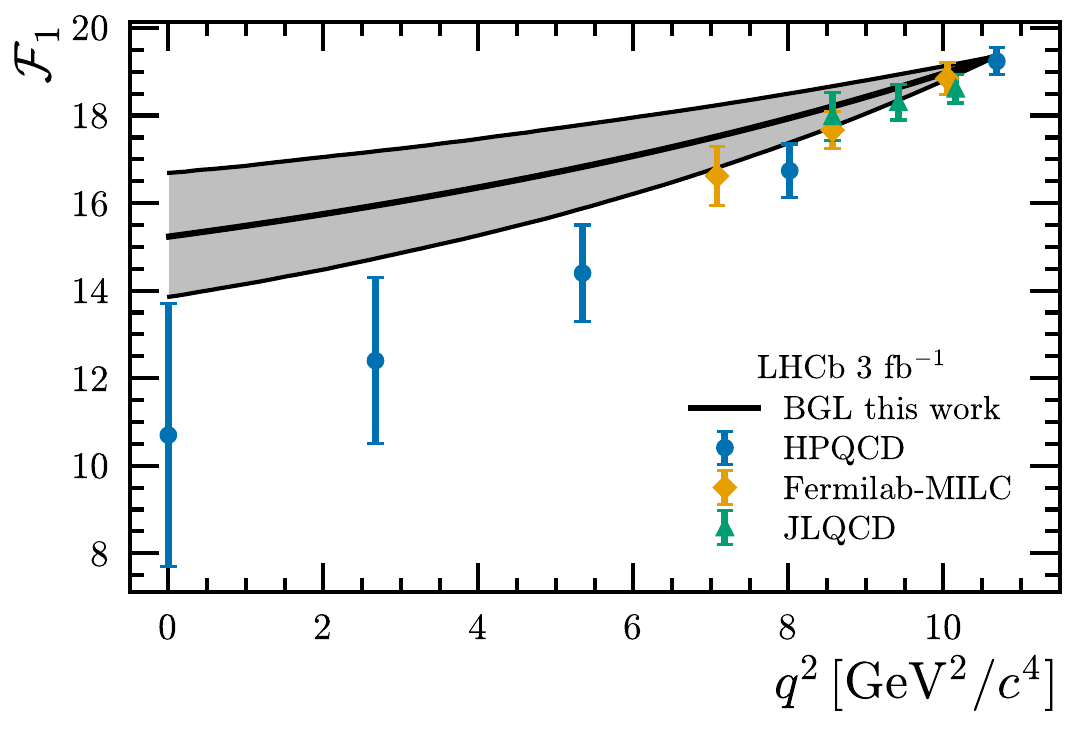} 
    \includegraphics[width=0.48\textwidth]{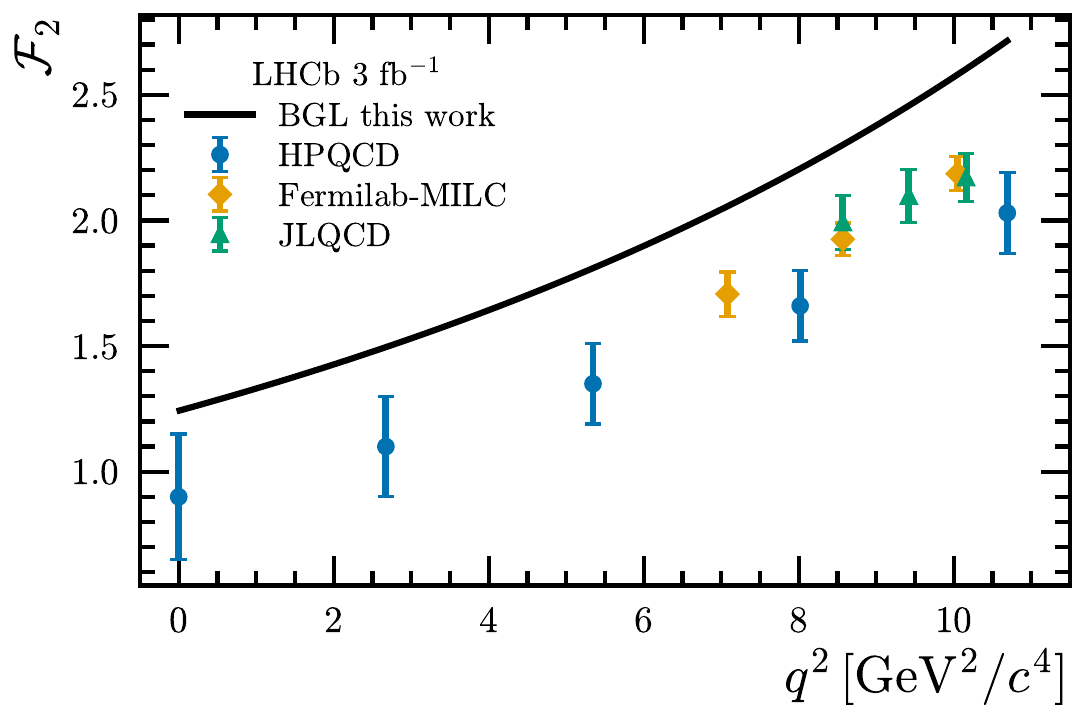}\\ 
  \end{center} 
  \caption{Comparison in the BGL form-factor basis of the results obtained in this form-factor measurement using the BGL parameterisation  to lattice QCD calculations from HPQCD~\cite{Harrison:2023dzh}, Fermilab-MILC\cite{FermilabLattice:2021cdg} and JLQCD~\cite{Aoki:2023qpa}. The uncertainty bands are derived using the uncertainties and total correlations from Table~\ref{tab:SMresults}. As the form-factor parameters associated with $\mathcal{F}_{2}$ in the BGL parameterisation are fixed in this measurement, there is no uncertainty band.}
  \label{fig:formfactor_lattice}
\end{figure}

Figure~\ref{fig:formfactor_parameterisations} shows a comparison of the results obtained for the three different parameterisations. The extracted parameters are converted into the BGL form-factor basis (Eqs.~\ref{eq:BGL_amplitudes_H0}–\ref{eq:BGL_FF}) and the comparisons are obtained using the SLOP package~\cite{vico_benet_2026_18601506}. Following Ref.~\cite{Bernlochner:2017jka}, the form factors obtained with the BLPR parameterisation are rescaled by $\mathcal{F}(1)_{\rm LQCD}/\mathcal{F}(1)$, such that the decay rate at $w = 1$ agrees with lattice predictions. For the value of $\mathcal{F}(1)_{\rm LQCD}$, the most precise lattice QCD prediction at zero recoil has been used~\cite{FermilabLattice:2014ysv}. The BGL and CLN fits presented in this paper are not sensitive to $\mathcal{F}_2 (q^2)$, and the $d_n$ parameters and $R_{0}(1)$ are not included in the corresponding fits. In contrast, the BLPR fit is sensitive to $\mathcal{F}_2(q^2)$, through the parameters $\hat{\chi}_2(1)$, $\hat{\chi}_2(1)'$, $\eta(1)$, $\eta'(1)$, which appear in the helicity-suppressed amplitude.

\begin{figure}[tbp] 
  \begin{center}
    \includegraphics[width=0.48\textwidth]{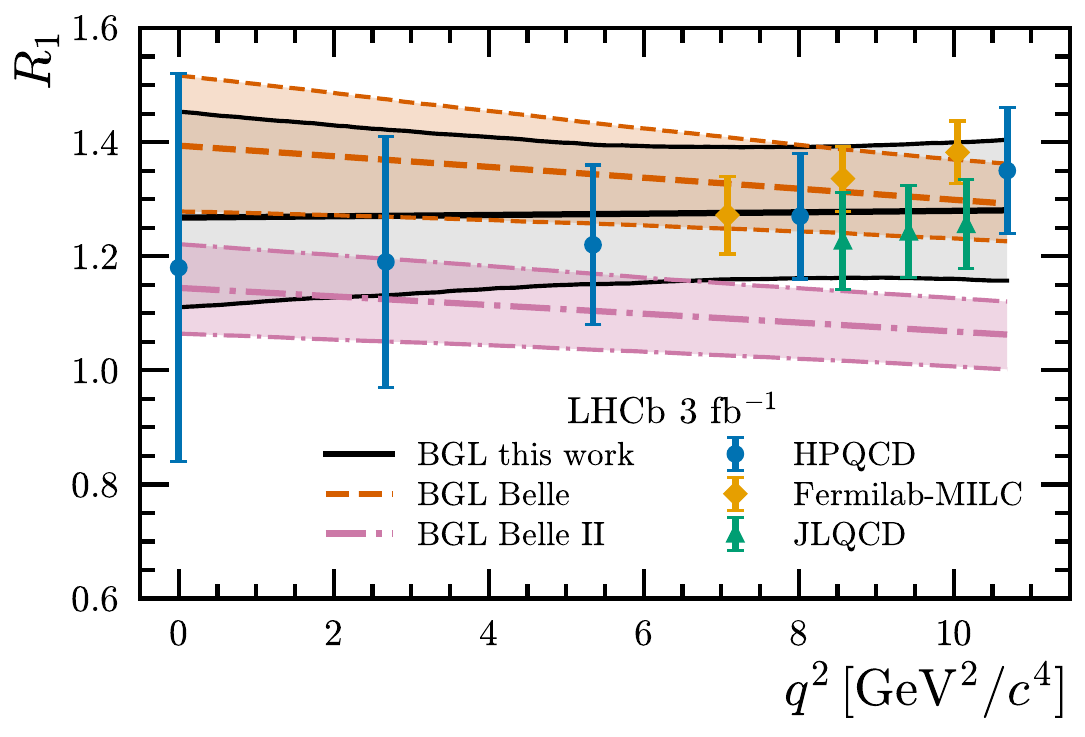}
    \includegraphics[width=0.48\textwidth]{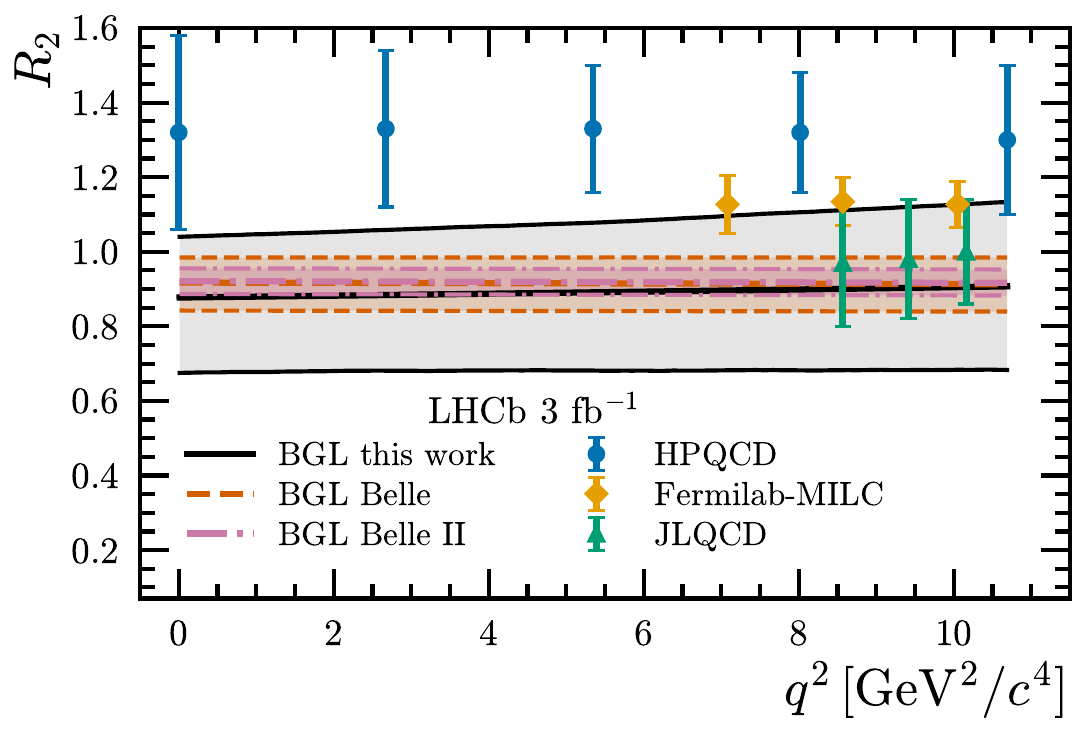}
  \end{center} 
  \caption{Ratio of hadronic form-factors $R_1$ and $R_2$ (see Eq.~\ref{eq:CLN_FFratios} in the text for details) obtained using the BGL fit results. The uncertainty bands are derived using the uncertainties and total correlations from Table~\ref{tab:SMresults}. Determinations from Belle~\cite{Belle:2023bwv}, Belle~II~\cite{Belle-II:2023okj} and for lattice QCD from HPQCD~\cite{Harrison:2023dzh}, Fermilab-MILC~\cite{FermilabLattice:2021cdg} and JLQCD~\cite{Aoki:2023qpa} are also shown.}
  \label{fig:results-formfactors-comparison-R2} 
\end{figure}

Figure~\ref{fig:formfactor_lattice} compares the results obtained using the BGL parameterisation with the recent lattice QCD calculation by the HPQCD collaboration, in the full \qsq range~\cite{Harrison:2023dzh}, the form-factor calculation at nonzero recoil by the Fermilab-MILC collaboration~\cite{FermilabLattice:2021cdg}, as well as the result from the JLQCD collaboration~\cite{Aoki:2023qpa}. The form factors $f(\qsq)$ and $g(\qsq)$ are compatible with lattice QCD data. At high \qsq values, the \lhcb results for $\mathcal{F}_1(\qsq)$ are in agreement with all available lattice calculations. A difference is observed towards the low-\qsq region, where only the HPQCD collaboration provides calculations. Similar comparisons of the results for BLPR and CLN are shown in the Appendix ~\ref{sec:Supplemental-App}. The BGL form-factor parameters associated with $\mathcal{F}_{2}$ are fixed in this measurement and therefore the uncertainty band is not available. Figure~\ref{fig:results-formfactors-comparison-R2} provides an additional comparison of the BGL results with lattice QCD and BGL determinations from Belle~\cite{Belle:2023bwv} and Belle~II~\cite{Belle-II:2023okj} in the ratios of form factors $R_1$ and $R_2$ from Eq.~\ref{eq:CLN_FFratios}. An overall agreement is observed in $R_1$ while in $R_2$ differences between the experimental determinations and the HPQCD lattice points are visible.

\begin{figure}[tbp]  
  \begin{center} 
    \includegraphics[width=0.45\textwidth]{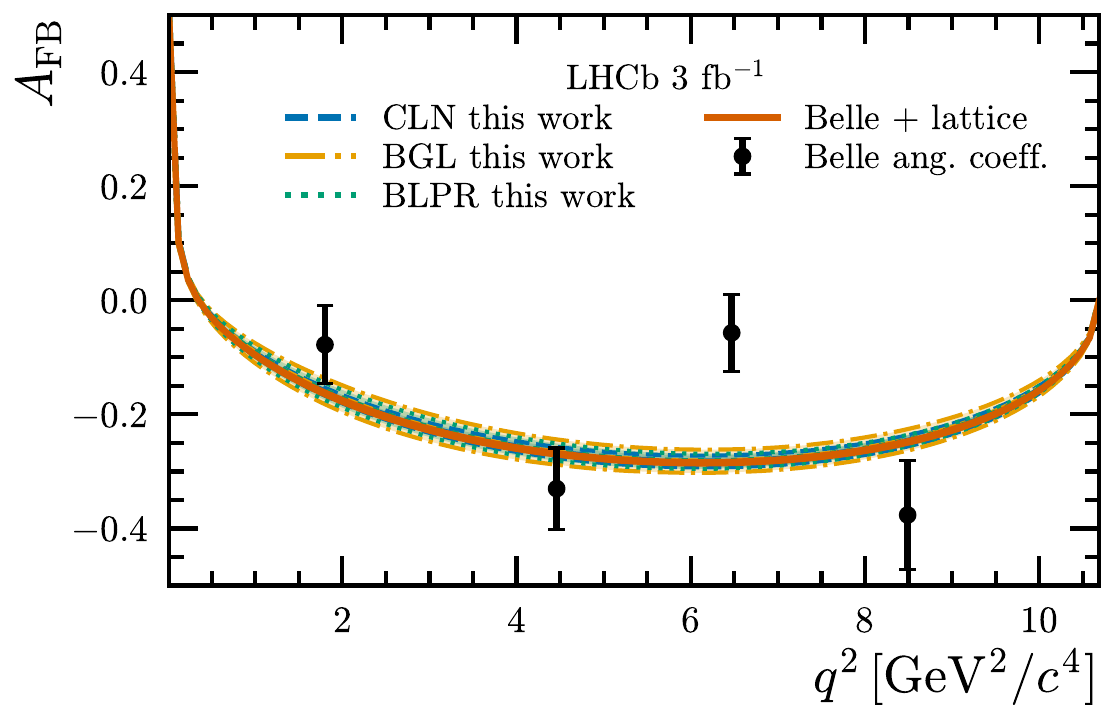}
    \includegraphics[width=0.45\textwidth]{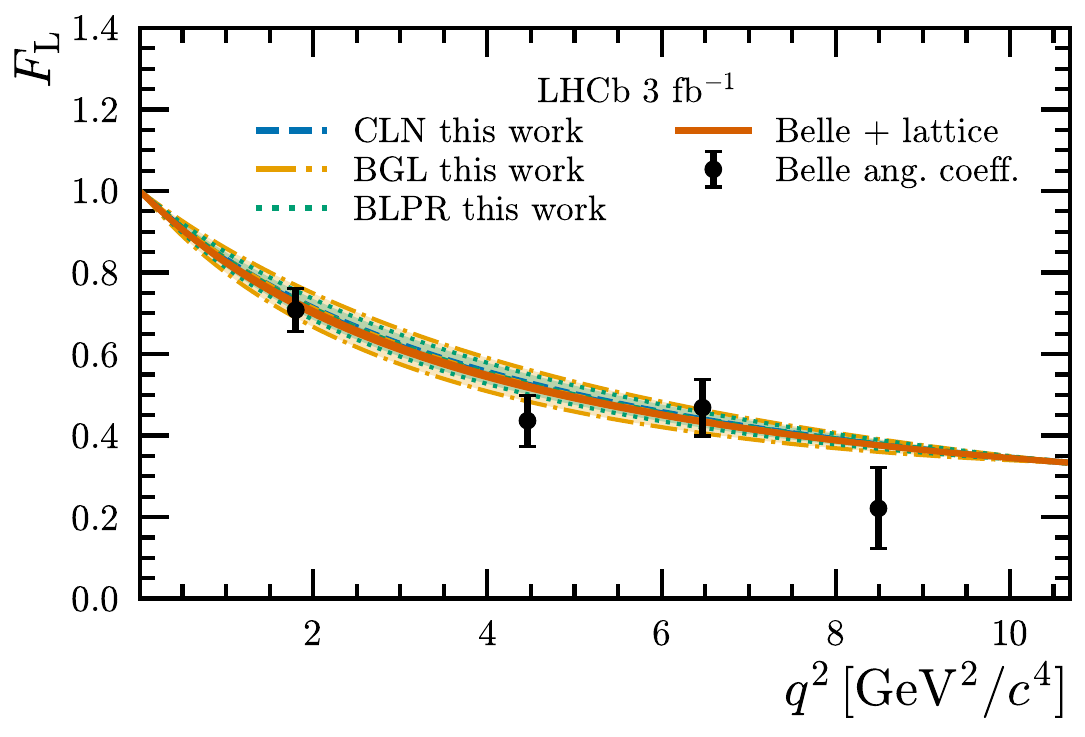}\\
    \includegraphics[width=0.45\textwidth]{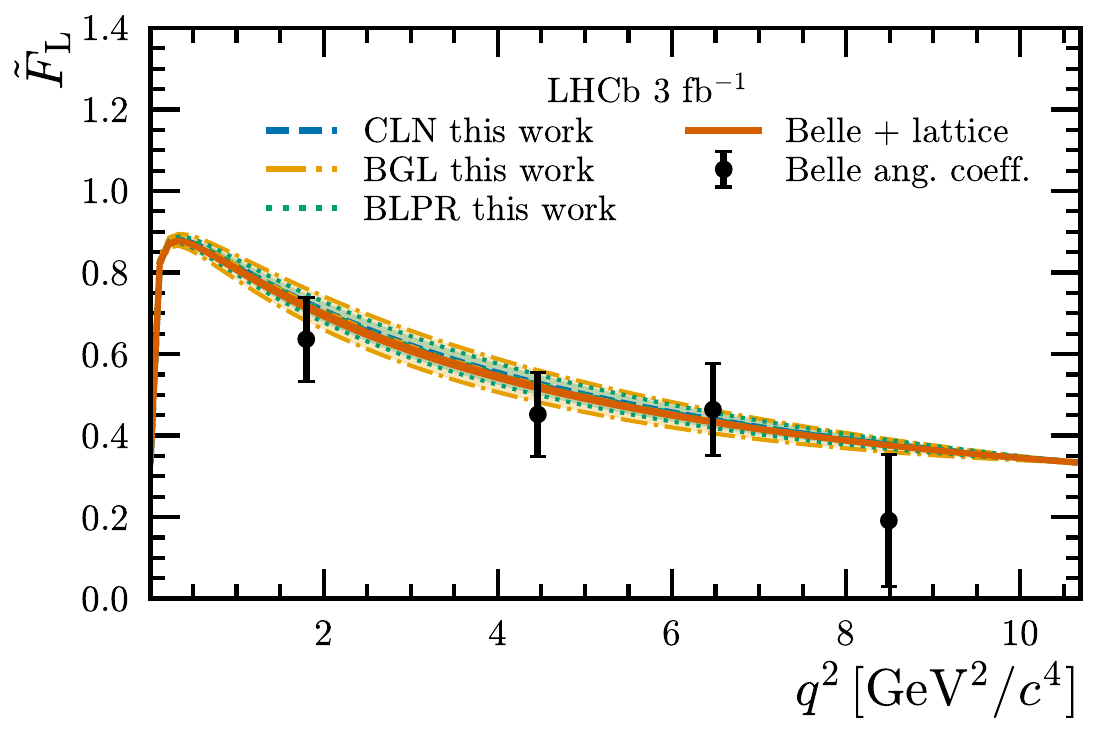}\\
  \end{center}   
  \caption{Distribution of the forward-backward asymmetry of the muon ($A_{\rm FB}$), longitudinal polarisation of $D^\ast$ ($F_{\rm L}$) and polarisation of the muon ($\Tilde{F}_{\rm L}$) estimated using the values of hadronic form-factors parameters measured in this paper. The results obtained using various form-factor parameterisations are compared with the BLPR fit of Ref.~\cite{Bernlochner:2017jka} and the Belle measurement of Ref.~\cite{Belle:2023xgj}. Conventions from the SLOP package~\cite{vico_benet_2026_18601506} are used for plotting.}
  \label{fig:OtherObservables}
\end{figure}

The muon forward-backward asymmetry, $A_{\rm FB}$, the longitudinal polarisation of the muon, $\Tilde{F}_{\rm L}$, and the longitudinal polarisation of the $D^\ast$ meson, $F_{\rm L}$, are calculated using the hadronic form-factor parameter results reported in Table~\ref{tab:SMresults}. The following definitions are used~\cite{Becirevic:2016hea}: 
\begin{align}
A_{\rm FB} & = \frac{3}{2} \frac{(J_{6c}+2J_{6s}) }{3J_{1c}-J_{2c} + 2(3J_{1s}-J_{2s})} \, , \\
\Tilde{F}_{\rm L} & =\frac{J_{1c} - 3J_{2c} + 2(J_{1s} - 3J_{2s})}{3J_{1c} -J_{2c} + 2(3J_{1s} - J_{2s})} \, , \\
F_{\rm L} & = \frac{3J_{1c} - J_{2c}}{3J_{1c} -J_{2c} + 2(3J_{1s} - J_{2s})}\, . 
\end{align}
Figure~\ref{fig:OtherObservables} shows excellent agreement between $A_{\rm FB}$, $\Tilde{F}_{\rm L}$ and $F_{\rm L}$ calculated from the results measured here, and those calculated from the BLPR fit in Ref.~\cite{Bernlochner:2017jka} and from the Belle~\cite{Belle:2023xgj} measurement of the angular coefficients. This comparison uses predictions from the BLPR fit~\cite{Bernlochner:2017jka} that combines lattice data~\cite{FermilabLattice:2014ysv, FermilabLattice:2015ilb} with QCD sum rule calculation~\cite{Neubert:1992wq, Neubert:1992pn, Ligeti:1993hw} constraints and Belle data. Although Ref.~\cite{Belle:2023xgj} reports measurements for both \BztoDstMuNu and \decay{\Bz}{\Dstarm\ep\neue} decays,  only the results from \BztoDstMuNu decays are included in Fig.~\ref{fig:OtherObservables}.

\subsection{Wilson coefficients}

\begin{figure}[tbp] 
  \begin{center}
    \includegraphics[width=0.48\textwidth]{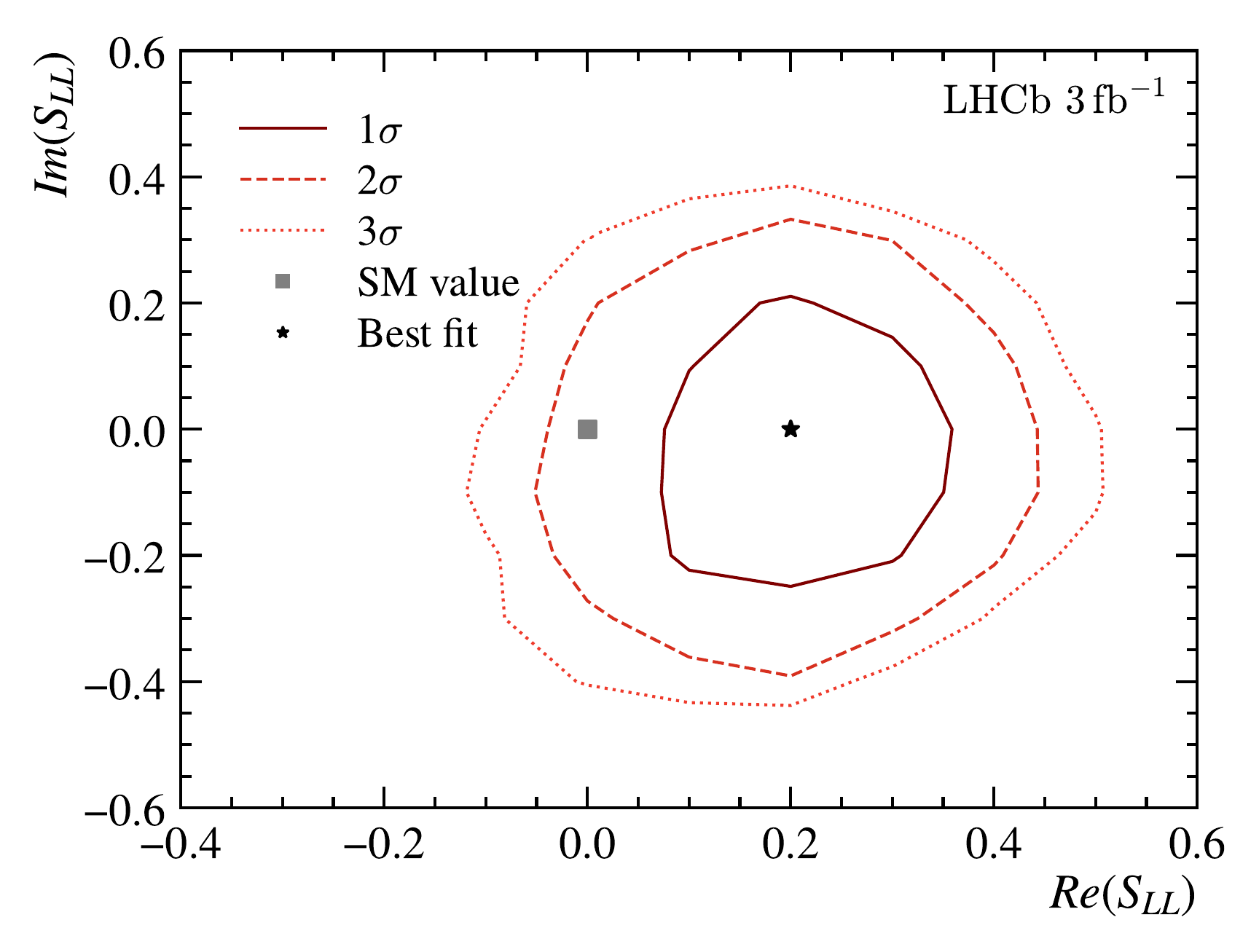}        
    \includegraphics[width=0.48\textwidth]{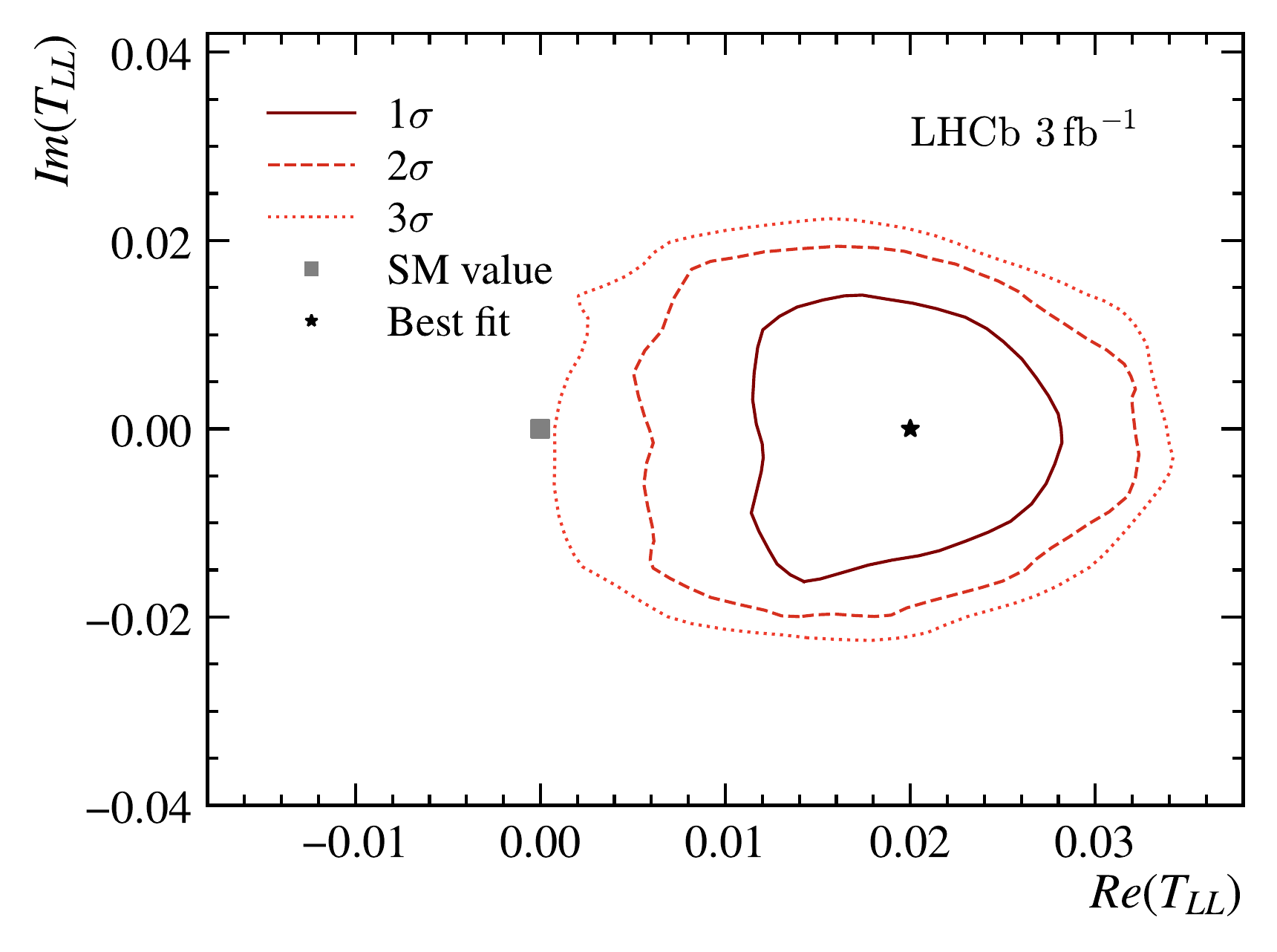}\\ 
  \end{center} 
  \caption{The 1, 2 and 3$\sigma$ confidence contours for $S_{LL}$ and $T_{LL}$ NP WCs, obtained with a two-dimensional Feldman--Cousins scan for the real and imaginary parts of each Wilson coefficient. The $S_{LL}$ and $T_{LL}$ WC correspond to the single Wilson coefficient scenarios of  Table~\ref{tab:NPresults}. Systematic uncertainties are not accounted for in these contours.}
  \label{fig:Feldman-Cousins-68}
\end{figure}

The measured values for the NP Wilson coefficient parameters are reported in Table~\ref{tab:NPresults}. The results are consistent with zero, in agreement with the SM. The statistical correlations among the WCs in the five scenarios considered are given in Table~\ref{tab:NPresults-correlations} in the Appendix~\ref{sec:Supplemental-App}.
\begin{table}[tbp]
\centering
\caption{Measured NP WCs for the five NP scenarios considered, where the uncertainties are statistical and systematic.}
\label{tab:NPresults}
\renewcommand{\arraystretch}{1.15}
\begin{tabular}{l c}
\hline			
\multicolumn{2}{@{} c}{Single Wilson coefficient fit}\\
\hline
$\mathcal{R}e(S_{LL})$ &  \phm 0.200 $\pm$ 0.100 $\pm$ 0.123 \\  
$\mathcal{I}m(S_{LL})$ &  \phm 0.000 $\pm$ 0.200 $\pm$ 0.091 \\ [1.0ex] 

$\mathcal{R}e(V_{RL})$ &  \phm 0.000 $\pm$ 0.008 $\pm$ 0.010 \\  
$\mathcal{I}m(V_{RL})$ &  \phm 0.005 $\pm$ 0.013 $\pm$ 0.012 \\ [1.0ex] 

$\mathcal{R}e(T_{LL})$ &  \phm 0.020 $\pm$ 0.008 $\pm$ 0.007 \\ 
$\mathcal{I}m(T_{LL})$ &  \phm 0.000 \hphantom{a$^+$}$^{+0.014}_{-0.016}$ $\pm$ 0.001 \\ [1.0ex] 
\hline
\multicolumn{2}{@{} c}{Multiple Wilson coefficient fits}\\
\hline
\\ [-2.8ex]
$\mathcal{R}e(C_P)$ &  \phm 0.048 \hphantom{a$^+$}$^{+0.123}_{-0.147}$  $\pm$ 0.144  \\  
$\mathcal{I}m(C_P)$ &  \phm 0.082 \hphantom{a$^+$}$^{+0.118}_{-0.128}$  $\pm$ 0.127   \\  [1.0ex]
$\mathcal{R}e(V_{RL})$ &   \phm 0.000 $\pm$ 0.008 $\pm$ 0.010  \\  
$\mathcal{I}m(V_{RL})$ &   \phm 0.009 $\pm$ 0.013 $\pm$ 0.013 \\  [1.0ex]
$\mathcal{R}e(T_{LL})$ &  \phm 0.019 \hphantom{a$^+$}$^{+0.006}_{-0.007}$ $\pm$ 0.011  \\ [1.0ex] 
\hline
\multicolumn{2}{@{} c}{Multiple $\mathcal{R}e$ Wilson coefficient fits}\\
\hline
\\ [-2.8ex]
$\mathcal{R}e(S_{LL})$ &  \phm 0.028  \hphantom{a$^+$}$^{+0.162}_{-0.126}$ $\pm$ 0.176  \\  
$\mathcal{R}e(V_{RL})$ &   $-0.001$ $\pm$ 0.008 $\pm$ 0.009  \\  
$\mathcal{R}e(T_{LL})$ &   \phm 0.020 \hphantom{a$^+$}$^{+0.006}_{-0.009}$ $\pm$ 0.007  \\  [1.0ex] 
\hline
\end{tabular}
\end{table}
A two-dimensional Feldman--Cousins~\cite{Feldman:1998vq} scan is performed to obtain the correct statistical uncertainty coverage for the real and imaginary parts of the $S_{LL}$ and $T_{LL}$ NP WCs, measured with separate fits. The 1, 2 and 3$\sigma$ confidence contours obtained in this way are presented in Fig.~\ref{fig:Feldman-Cousins-68}. This procedure is not necessary for $V_{RL}$ as pseudoexperiments show unbiased behaviour and correctly estimated uncertainties. Table~\ref{tab:NPresults} shows the 68$\%$ Feldman--Cousins confidence interval in the single Wilson coefficient result for $S_{LL}$ and $T_{LL}$. 

\begin{figure}[tbp] 
  \begin{center} 
    \includegraphics[width=0.48\textwidth] {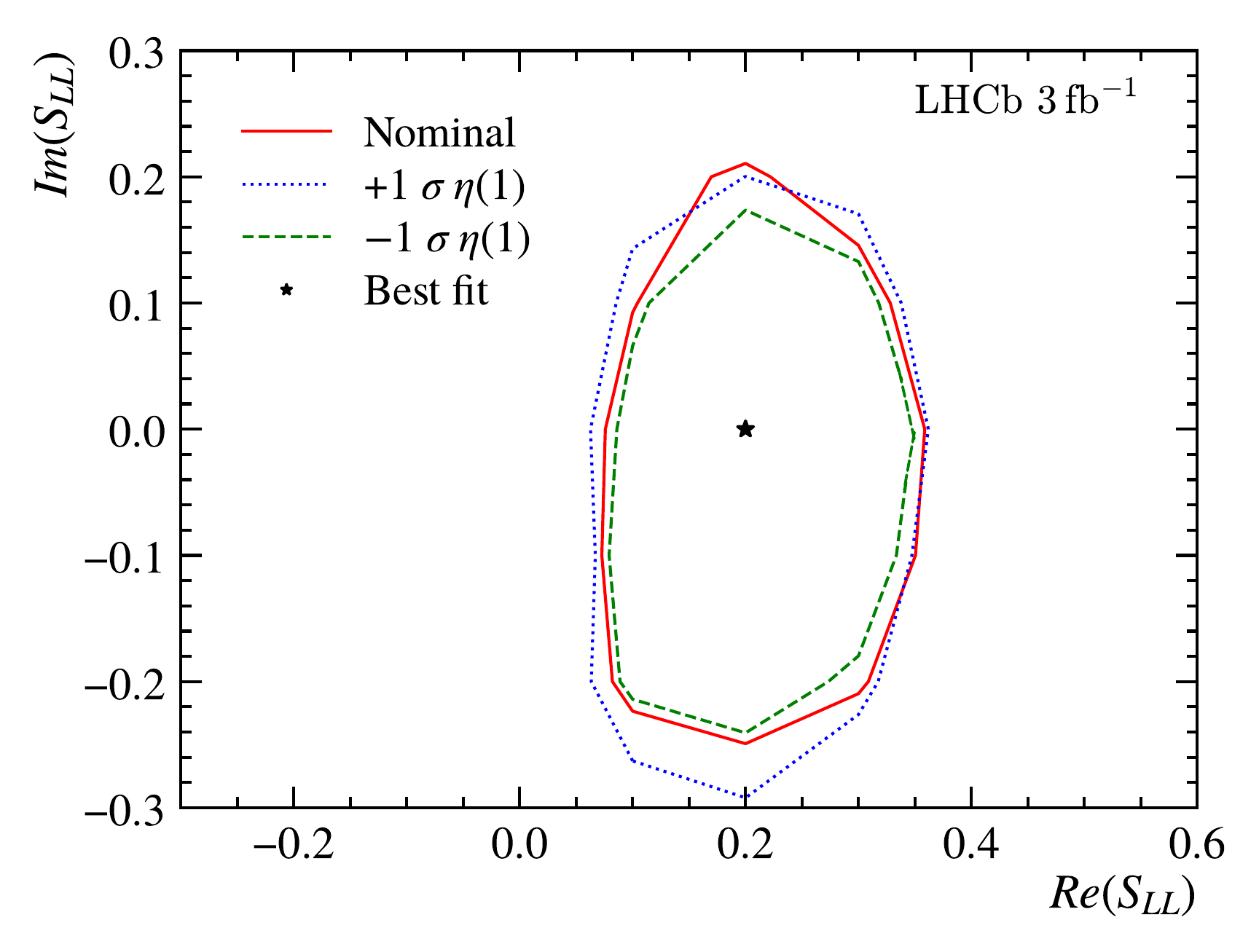}  
  \end{center} 
  \caption{Three 68\% confidence contours for $S_{LL}$, obtained assuming different values for the BLPR form-factor parameter $\eta(1)$. The contours are obtained from a two-dimensional Feldman--Cousins scan for the real and imaginary parts of the Wilson coefficient parameter. The $\eta(1)$ parameter is fixed to $\pm1 \sigma$ of the SM fit value for the two alternative contours shown. The similarity of the contours supports  that the uncertainty coverage is preserved when the form-factor parameters are fixed in the Feldman--Cousins scan.}
  \label{fig:Contour-FF}
\end{figure}
It is not computationally feasible to perform a Feldman--Cousins scan in many dimensions to vary the other fit parameters, such as the form factors in the $S_{LL}$ and $T_{LL}$ scenarios. To inspect the influence of the BLPR form-factor parameters on the uncertainty coverage,  additional Feldman--Cousins scans in the 2D space for $S_{LL}$ are performed, as shown in Fig.~\ref{fig:Contour-FF}. The parameter $\eta(1)$, which exhibited the largest correlation ($\sim$ 30$\%$) with the Wilson coefficient parameters, is chosen to illustrate the effect of the form factors on the confidence interval of the WCs. The $\eta(1)$ parameter is fixed to $\pm$1$\sigma$ of the SM fit value reported in Table~\ref{tab:SMresults} for each alternative contour given in Fig.~\ref{fig:Contour-FF}. The similarity of the contours illustrates that the confidence interval of the NP parameters is unaffected by the hadronic form factors.

\begin{figure}[tbp] 
  \begin{center}
    \includegraphics[width=0.48\textwidth]{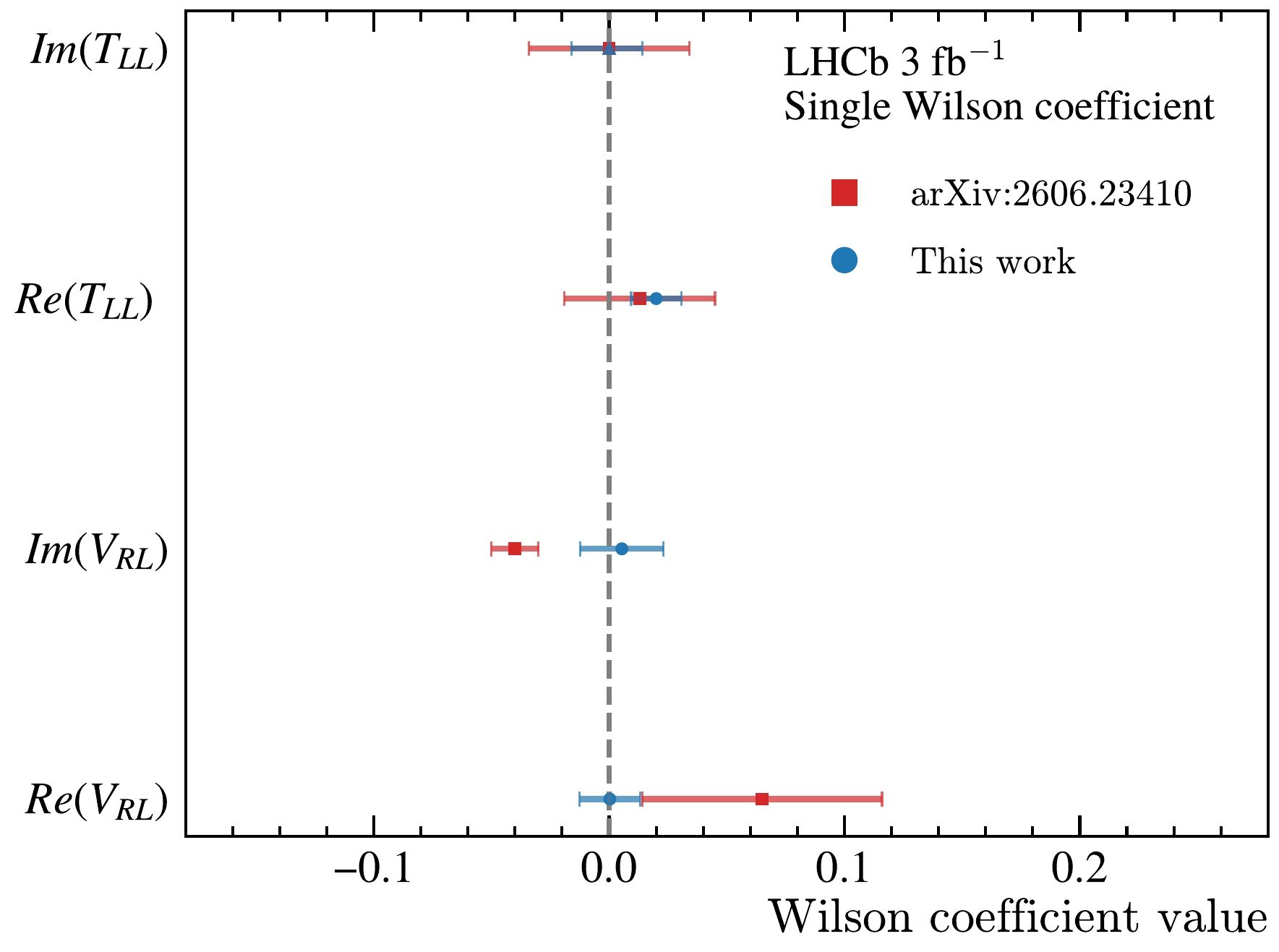} 
    \includegraphics[width=0.48\textwidth]{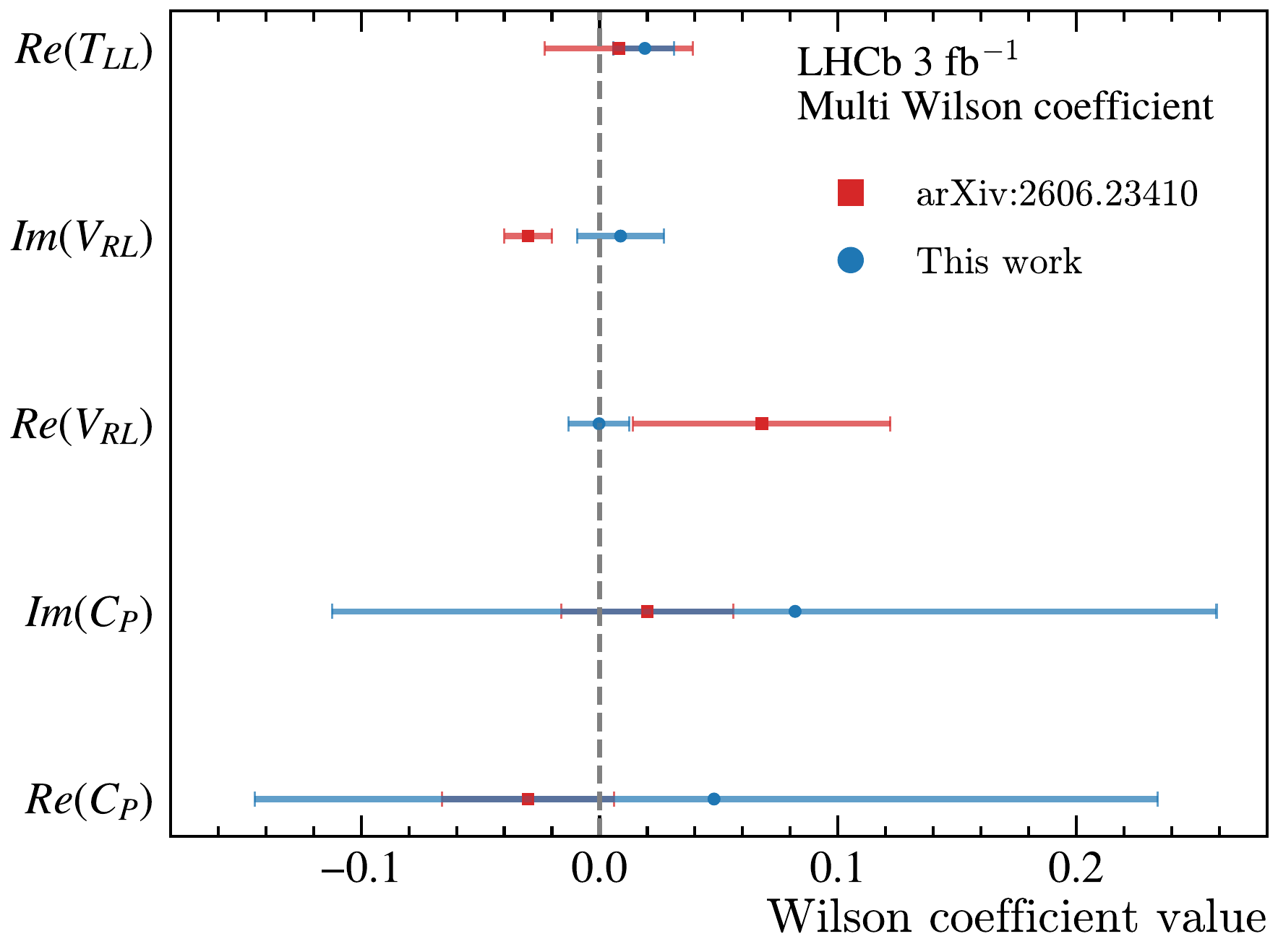}
  \end{center} 
  \caption{Comparison of NP WCs measured when fitting one Wilson coefficient at a time (left) and determining  multiple NP WCs (right) to the results of the recent analysis reported in Ref.~\cite{Bordone:2026gqs}.}
  \label{fig:results-comparison}
\end{figure}

Figure~\ref{fig:results-comparison} compares the results with the phenomenological analysis of Ref.~\cite{Bordone:2026gqs}, which performs an angular analysis of NP contributions by using Belle input from the measurement of angular coefficients~\cite{Belle:2023xgj} and lattice data from the HPQCD, JLQCD and FermiLab-MILC collaborations. The NP results are compatible with the findings in Ref.~\cite{Bordone:2026gqs}, but with better precision for the $\mathcal{R}e(V_{RL})$ and tensor WCs.  

\section{Conclusions}
This paper presents the first direct experimental measurement of NP WCs in \BztoDstMuNu decays based on a five-dimensional binned maximum-likelihood fit to \lhcb data, corresponding to an integrated luminosity of 3.0\invfb recorded in proton-proton collisions at centre-of-mass energies of 7 and 8\tev. The measurement uses a novel approach that allows the WCs to be disentangled from the associated hadronic form-factor parameters in the decay. The results are compatible with the SM predictions and complement previous fits performed in Ref.~\cite{Bordone:2026gqs}. In addition, the first measurement of  hadronic form-factor parameters in \BztoDstMuNu decays using LHCb data is presented. 
The form-factor parameters are extracted under SM assumptions with the BGL, BLPR and CLN parameterisations. They are consistent with each other  and also compatible with lattice calculations and theoretical predictions. The experimental precision is limited by systematic uncertainties, which are dominated by corrections to simulation and the simulation sample size. 
These new form-factor results are an important contribution to the existing landscape of experimental measurements and theoretical predictions. In many analyses, form-factor modelling introduces a significant systematic uncertainty; this work helps to mitigate that issue by providing inputs derived directly from data, without relying on lattice calculations. 
The numerical values and full correlation matrices of the measured parameters are available on \texttt{HEPData}~\cite{hepdata}.

% Do not include this in any draft (just for information in the template)
%\input{LHCbInternal/acknowledgements_template}
% Comment this in for paper drafts; do not include this in analysis note, conference and figure reports
%\input{acknowledgements}

%%NKW Added to clear backlog of tables/figures, see if this is required by end of all reviews.
%\clearpage

\section*{Acknowledgments}
%%%%%%%%%%%%%%%%%%%%%%%%%%%%%%%%%%%%%%%%%%%%%%%%%%%%%%%%%%%%%%%%%%%%%%
%                                                                    %
% !!!!!!!!!!!!!!!!!!! DO NOT EDIT THIS FILE !!!!!!!!!!!!!!!!!!!!!!!! %
%                                                                    %
% THE EB MAY OVERWRITE IT TO REFLECT LATEST CHANGES IN THE TEMPLATE  %
%                                                                    %
% To add personal acknowledgments, edit main.tex and discuss         %
% with EB chair                                                      %
%%%%%%%%%%%%%%%%%%%%%%%%%%%%%%%%%%%%%%%%%%%%%%%%%%%%%%%%%%%%%%%%%%%%%%
%\section*{Acknowledgements}
%
% These Acknowledgements valid from 16/06/2026
%
We express our gratitude to our colleagues in the CERN
accelerator departments for the excellent performance of the LHC. We
thank the technical and administrative staff at the LHCb
institutes.
We acknowledge support from CERN and from the national agencies:
ARC (Australia);
CAPES, CNPq, FAPERJ and FINEP (Brazil); 
MOST and NSFC (China); 
CNRS/IN2P3 and CEA (France);  
BMFTR, DFG and MPG (Germany);
NKFIH (Hungary);              
INFN (Italy); 
NWO (Netherlands); 
MNiSW and NCN (Poland); 
MEC/IFA (Romania); 
MICIU and AEI (Spain);
SNSF and SER (Switzerland); 
NASU (Ukraine); 
STFC (United Kingdom); 
DOE NP and NSF (USA).
%%%%%%%%%%%%%%%%%%%%%%%%%%%%%%%%%%%%%%%%%%%%%
We acknowledge the computing resources that are provided by ARDC (Australia), 
CBPF (Brazil),
CERN, 
IHEP and LZU (China),
IN2P3 (France), 
KIT and DESY (Germany), 
INFN (Italy), 
SURF (Netherlands),
Polish WLCG (Poland),
IFIN-HH (Romania), % http://dx.doi.org/10.13039/100019931,"Institutul National de Cercetare-Dezvoltare pentru Fizica si Inginerie Nucleara 'Horia Hulubei'"
PIC (Spain), CSCS (Switzerland), 
GridPP (United Kingdom),
and NSF (USA).  % added Feb2026
%%%%%%%%%%%%%%%%%%%%%%%%%%%%%%%%%%%%%%%%%% 
We are indebted to the communities behind the multiple open-source
software packages on which we depend.
%%%%%%%%%%%%%%%%%%%%%%%%%%%%%%%%%%%%%%%%%%
Individual groups or members have received support from
RTP (Australia), % added 06/03/2026
FWO Odysseus grant G0ASD25N (Belgium), % added 20/4/2026
Key Research Program of Frontier Sciences of CAS, CAS PIFI, CAS CCEPP (China); 
Minciencias (Colombia);
EPLANET, Marie Sk\l{}odowska-Curie Actions, ERC and NextGenerationEU (European Union);
A*MIDEX, ANR, IPhU and Labex P2IO, and R\'{e}gion Auvergne-Rh\^{o}ne-Alpes (France);
Alexander-von-Humboldt Foundation (Germany);
ICSC (Italy); 
Severo Ochoa and Mar\'ia de Maeztu Units of Excellence, GVA, XuntaGal, GENCAT, InTalent-Inditex and Prog.~Atracci\'on Talento CM (Spain);
the Leverhulme Trust, the Royal Society and UKRI (United Kingdom).
%%%%%%%%%%%%%%%%%%%%%%%%%%%%%%%%%%%%%%%%%%%%%%%%%%%%%%%%%%%%%%%%%%%%%%
%                                                                    %
% !!!!!!!!!!!!!!!!!!! DO NOT EDIT THIS FILE !!!!!!!!!!!!!!!!!!!!!!!! %
%                                                                    %
% THE EB MAY OVERWRITE IT TO REFLECT LATEST CHANGES IN THE TEMPLATE  %
%%%%%%%%%%%%%%%%%%%%%%%%%%%%%%%%%%%%%%%%%%%%%%%%%%%%%%%%%%%%%%%%%%%%%%

%\input{LHCbInternal/supplementary_template}

%\input{appendix}

% This should be taken out in the final paper
%\input{supplementary}

\addcontentsline{toc}{section}{References}
%\setboolean{inbibliography}{true}
\bibliographystyle{LHCb/LHCb}
\bibliography{main,LHCb/standard,LHCb/LHCb-PAPER,LHCb/LHCb-CONF,LHCb/LHCb-DP,LHCb/LHCb-TDR}

@article{LHCb-DP-2014-002,
      author         = "Aaij, R. and others",
      title          = "{LHCb detector performance}",
      collaboration  = "LHCb",
      journal        = "Int. J. Mod. Phys.",
      volume         = "A30",
      pages          = "1530022",
      doi            = "10.1142/S0217751X15300227",
      year           = "2015",
      eprint         = "1412.6352",
      archivePrefix  = "arXiv",
      primaryClass   = "hep-ex",
      report         = "LHCB-DP-2014-002, CERN-PH-EP-2014-290",
}

@article{LHCb-DP-2014-001,
      author         = "Aaij, R. and others",
      title          = "{Performance of the LHCb Vertex Locator}",
      journal        = "JINST",
      volume         = "9",
      pages          = "P09007",
      doi            = "10.1088/1748-0221/9/09/P09007",
      year           = "2014",
      eprint         = "1405.7808",
      archivePrefix  = "arXiv",
      primaryClass   = "physics.ins-det",
      report         = "LHCB-DP-2014-001",
}

@article{LHCb-DP-2013-003,
      author         = "Arink, R. and others",
      title          = "{Performance of the LHCb Outer Tracker}",
      journal        = "JINST",
      volume         = "9",
      pages          = "P01002",
      doi            = "10.1088/1748-0221/9/01/P01002",
      year           = "2014",
      eprint         = "1311.3893",
      archivePrefix  = "arXiv",
      primaryClass   = "physics.ins-det",
      report         = "LHCB-DP-2013-003",
}

@article{LHCb-DP-2012-004,
      author         = "Aaij, R. and others",
      title          = "{The \lhcb trigger and its performance in 2011}",
      journal        = "JINST",
      volume         = "8",
      pages          = "P04022",
      doi            = "10.1088/1748-0221/8/04/P04022",
      year           = "2013",
      eprint         = "1211.3055",
      archivePrefix  = "arXiv",
      primaryClass   = "hep-ex",
      report         = "LHCb-DP-2012-004",
}

@article{LHCb-DP-2012-003,
      author         = "Adinolfi, M. and others",
      title          = "{Performance of the \lhcb RICH detector at the LHC}",
      journal        = "Eur. Phys. J.",
      volume         = "C73",
      pages          = "2431",
      doi            = "10.1140/epjc/s10052-013-2431-9",
      year           = "2013",
      eprint         = "1211.6759",
      archivePrefix  = "arXiv",
      primaryClass   = "physics.ins-det",
      report         = "LHCb-DP-2012-003",
}

@article{LHCb-DP-2012-002,
      author       = "Alves Jr., A A and others",
      title        = "{Performance of the LHCb muon system}",
      journal      = "JINST",
      volume       = "8",
      pages        = "P02022",
      doi          = "10.1088/1748-0221/8/02/P02022",
      year         = "2013",
      eprint       = "1211.1346",
      archivePrefix= "arXiv",
      primaryClass = "physics.ins-det",
      report       = "LHCb-DP-2012-002",
}

@article{LHCb-DP-2008-001,
      author         = "Alves~Jr., A. A. and others",
      title          = "{The \lhcb detector at the LHC}",
      collaboration  = "LHCb",
      journal        = "JINST",
      volume         = "3",
      pages          = "S08005",
      doi            = "10.1088/1748-0221/3/08/S08005",
      year           = "2008",
}

@article{LHCb-PAPER-2026-038,
    author = "Aaij, Roel and others",
    collaboration = "LHCb",
    title = "{A novel search for New Physics with an angular analysis of semileptonic $B$ decays}",
    eprint = "2612.24771",
    archivePrefix = "arXiv",
    primaryClass = "hep-ex",
    reportNumber = "CERN-EP-2026-306, LHCb-PAPER-2026-038",
    note           = "{submitted to PRL}",
    month = "12",
    year = "2026"
}

@article{LHCb-PAPER-2024-037,
      author         = "Aaij, R. and others",
      title          = "{Evidence for $\Bm\to D^{**0}\taum\neutb$ decays}",
      collaboration  = "LHCb",
      report         = "{LHCb-PAPER-2024-037 CERN-EP-2024-341}",
      eprint         = "2501.14943",
      archivePrefix  = "arXiv",
      primaryClass   = "hep-ex",
      journal        = "{Phys.~Rev.~Lett.}",
      volume         = "135", 
      pages          = "021802",
      year           = "2025",
      doi            = "10.1103/rj9h-n4w1"
}

@article{LHCb-PAPER-2022-039,
      author         = "Aaij, R. and others",
      title          = "{Measurement of the ratio of branching fractions $\mathcal{R}(\Dstar)$ and $\mathcal{R}(\Dz)$}",
      collaboration  = "LHCb",
      report         = "{LHCb-PAPER-2022-039 CERN-EP-2022-284}",
      eprint         = "2302.02886",
      archivePrefix  = "arXiv",
      primaryClass   = "hep-ex",
      year           = "2023",
      journal        = "Phys.~Rev.~Lett.",
      volume         = "131",
      pages          = "111802",
      doi            = "10.1103/PhysRevLett.131.111802",
}

@article{LHCb-PAPER-2015-025,
      author         = "Aaij, R. and others",
      title          = "{Measurement of the ratio of branching fractions 
                         \mbox{$\BF(\decay{\Bzb}{\Dstarp\taum\neutb})/\BF(\decay{\Bzb}{\Dstarp\mun\neumb})$}}",
      collaboration  = "LHCb",
      year           = "2015",
      report         = "{LHCb-PAPER-2015-025 CERN-PH-EP-2015-150}",
      eprint         = "1506.08614",
      archivePrefix  = "arXiv",
      primaryClass   = "hep-ex",
      journal        = "Phys.~Rev.~Lett.",
      volume         = "115",
      pages          = "111803",
      doi            = "10.1103/PhysRevLett.115.111803",
      extraPrefix    = "Publisher's Note",
      extraVolume    = "115",
      extraPages     = "159901",
      extraYear      = "2015",
      extraDoi       = "10.1103/PhysRevLett.115.159901",
}

@article{PDG2024,
     author    = "Navas, S. and others",
    collaboration = "Particle Data Group",
     title     = "{\href{http://pdg.lbl.gov/}{Review of particle physics}}",
     journal   = "Phys. Rev.",
     year = {2024},
     number = {8},
     volume      = "D110",
     pages     = "030001",
     doi = "10.1103/PhysRevD.110.030001"
}

@article{LHCb-PROC-2011-006,
  author="Clemencic, M and others",
  title="{The \lhcb simulation application, Gauss: Design, evolution and experience}",
  journal="J. Phys. Conf. Ser.",
  volume={331},
  pages={032023},
  doi={10.1088/1742-6596/331/3/032023},
  year={2011},
}

@article{LHCb-PROC-2010-056,
      author         = "Belyaev, I. and others",
      title          = "{Handling of the generation of primary events
                         in Gauss, the LHCb simulation framework}",
      journal="J. Phys. Conf. Ser.",
      volume={331},
      pages={032047},
      doi={10.1088/1742-6596/331/3/032047},
      year={2011},
}

@article{HFLAV23,
      author         = "Banerjee, S. and others",
      collaboration  = "Heavy Flavor Averaging Group",
      title          = "{Averages of $b$-hadron, $c$-hadron, and $\tau$-lepton properties as of 2023}",
      eprint         = "2411.18639",
      archivePrefix  = "arXiv",
      primaryClass   = "hep-ex",
      year           = "2026",
      note           = "{updated results and plots available at \href{https://hflav.web.cern.ch}{{\texttt{https://hflav.web.cern.ch}}}}",
      journal        = "Phys. Rev.",
      volume         = "D113",
      pages          = "012008",
      doi            = "10.1103/x87q-tld5"
}

@article{Sjostrand:2006za,
      author         = {Sj\"{o}strand, Torbj\"{o}rn and Mrenna, Stephen and Skands, Peter"},
      title          = "{PYTHIA 6.4 physics and manual}",
      journal        = "JHEP",
      volume         = "05",
      pages          = "026",
      doi            = "10.1088/1126-6708/2006/05/026",
      year           = "2006",
      eprint         = "hep-ph/0603175",
      archivePrefix  = "arXiv",
      primaryClass   = "hep-ph",
}

@article{Sjostrand:2007gs,
      author         = {Sj\"{o}strand, Torbj\"{o}rn and Mrenna, Stephen and
                        Skands, Peter"},
      title          = "{A brief introduction to PYTHIA 8.1}",
      journal        = "Comput. Phys. Commun.",
      volume         = "178",
      pages          = "852-867",
      doi            = "10.1016/j.cpc.2008.01.036",
      year           = "2008",
      eprint         = "0710.3820",
      archivePrefix  = "arXiv",
      primaryClass   = "hep-ph",
      reportNumber   = "CERN-LCGAPP-2007-04, LU-TP-07-28,
                        FERMILAB-PUB-07-512-CD-T",
}

@Article{Agostinelli:2002hh,
     author    = "Agostinelli, S. and others",
 collaboration = "Geant4 collaboration",
     title     = "{Geant4: A simulation toolkit}",
     journal   = "Nucl. Instrum. Meth.",
     volume    = "A506",
     year      = "2003",
     pages     = "250",
     doi       = "10.1016/S0168-9002(03)01368-8",
}

@article{Allison:2006ve,
      author         = "Allison, John and Amako, K. and Apostolakis, J. and
                        Araujo, H. and Dubois, P.A. and others",
 collaboration = "Geant4 collaboration",
      title          = "{Geant4 developments and applications}",
      journal        = "IEEE Trans.Nucl.Sci.",
      volume         = "53",
      pages          = "270",
      doi            = "10.1109/TNS.2006.869826",
      year           = "2006",
      reportNumber   = "SLAC-PUB-11870",
}

@Article{Lange:2001uf,
     author    = "Lange, D. J.",
     title     = "{The EvtGen particle decay simulation package}",
     journal   = "Nucl. Instrum. Meth.",
     volume    = "A462",
     year      = "2001",
     pages     = "152-155",
     doi       = "10.1016/S0168-9002(01)00089-4",
}

@article{Golonka:2005pn,
      author         = "Golonka, Piotr and Was, Zbigniew",
      title          = "{PHOTOS Monte Carlo: A precision tool for QED
                  corrections in $Z$ and $W$ decays}",
      journal        = "Eur. Phys. J.",
      volume         = "C45",
      pages          = "97-107",
      doi            = "10.1140/epjc/s2005-02396-4",
      year           = "2006",
      eprint         = "hep-ph/0506026",
      archivePrefix  = "arXiv",
      primaryClass   = "hep-ph",
      reportNumber   = "IFJPAN-V-05-01, CERN-PH-TH-2005-091",
}

@Article{AdaBoost,
    author = "Freund, Yoav and Schapire, Robert E.",
    title = "A decision-theoretic generalization of on-line learning and an application to boosting",
  journal = 	 "J. Comput. Syst. Sci.",
  volume         = "55",
  pages          = "119",
  year = 	 {1997},
  doi            = "10.1006/jcss.1997.1504",
}

@article{efron:1979,
    author = "Efron, B.",
    doi = "10.1214/aos/1176344552",
    fjournal = "The Annals of Statistics",
    journal = "Ann. Statist.",
    month = "01",
    number = "1",
    pages = "1--26",
    publisher = "The Institute of Mathematical Statistics",
    title = "{Bootstrap methods: Another look at the Jackknife}",
    volume = "7",
    year = "1979"
}

@book{Breiman,
  author = 	 {Breiman, L. and Friedman, J. H. and Olshen,
                  R. A. and Stone, C. J.},
  title = 	 {Classification and regression trees},
  publisher = 	 {Wadsworth international group},
  year = 	 {1984},
  address = 	 {Belmont, California, USA},
}

@misc{hepdata,
    author = "{LHCb collaboration}",
    title = "{HEPData for this analysis}",
    year = "{2026}",
     note = {doi:\href{https://doi.org/10.17182/hepdata.183385.v1/t1}{10.17182/hepdata.183385.v1/t1}},
}

@article{HFLAV:2024ctg,
author = "Banerjee, Sw. and others",
collaboration = "Heavy Flavor Averaging Group (HFLAV)",
title = "{Averages of $b$-hadron, $c$-hadron, and $\tau$-lepton properties as of 2023}",
eprint = "2411.18639",
archivePrefix = "arXiv",
primaryClass = "hep-ex",
doi = "10.1103/x87q-tld5",
journal = "Phys. Rev.",
volume = "D113",
number = "1",
pages = "012008",
year = "2026",
note = "{with specific result from \href{https://doi.org/10.5281/zenodo.23924846}{{\texttt{doi:10.5281/zenodo.23924846}}}}"
}

@article{Feldman:1998vq,
      author         = "Feldman, Gary J. and Cousins, Robert D.",
      title          = "{A unified approach to the classical statistical analysis of small signals}",
      journal        = "Phys. Rev.",
      volume         = "D57",
      year           = "1998",
      pages          = "3873-3889",
      doi            = "10.1103/PhysRevD.57.3873",
      eprint         = "physics/9711021",
      archivePrefix  = "arXiv",
      primaryClass   = "physics.data-an"
}

@article{Korner1990,
  author  = {K{\"o}rner, J. G. and Schuler, G. A.},
  title   = {Exclusive semileptonic heavy meson decays including lepton mass effects},
  journal = {Z.~Phys},
  volume  = {C46},
  number  = {1},
  pages   = {93--109},
  year    = {1990},
  month   = {Mar},
  doi     = {10.1007/BF02440838}
}

@article{Sirlin:1981ie,
    author = "Sirlin, A.",
    title = "{Large m(W), m(Z) behavior of the O(alpha) corrections to semileptonic processes mediated by W}",
    reportNumber = "NYU/TR8/81",
    doi = "10.1016/0550-3213(82)90303-0",
    journal = "Nucl. Phys. B",
    volume = "196",
    pages = "83--92",
    year = "1982"
}

@article{James:1975dr,
  author = {James, F. and Roos, M.},
  title = {MINUIT: A System for Function Minimization and Analysis of the Parameter Errors and Correlations},
  journal = {Comput. Phys. Commun.},
  volume = {10},
  pages = {343--367},
  year = {1975},
  doi = {10.1016/0010-4655(75)90039-9}
}

@article{Jung:2018lfu,
    author = "Jung, Martin and Straub, David M.",
    title = "{Constraining new physics in $b\to c\ell\nu$ transitions}",
    eprint = "1801.01112",
    archivePrefix = "arXiv",
    primaryClass = "hep-ph",
    doi = "10.1007/JHEP01(2019)009",
    journal = "JHEP",
    volume = "01",
    pages = "009",
    year = "2019"
}

@article{Martinelli:2024vde,
    author = "Martinelli, G. and Simula, S. and Vittorio, L.",
    title = "{What we can learn from the angular differential rates from semileptonic $B \to D^* \ell \nu_\ell$ decays}",
    eprint = "2409.10492",
    archivePrefix = "arXiv",
    primaryClass = "hep-ph",
    doi = "10.1103/PhysRevD.111.013005",
    journal = "Phys. Rev.",
    volume = "D111",
    number = "1",
    pages = "013005",
    year = "2025"
}

@article{Belle:2010qug,
    author = "Dungel, W. and others",
    collaboration = "Belle",
    title = "{Measurement of the form factors of the decay {$B^0 \to D^{*-} \ell^{+} \nu$} and determination of the CKM matrix element {$|V_{cb}|$}}",
    eprint = "1010.5620",
    archivePrefix = "arXiv",
    primaryClass = "hep-ex",
    doi = "10.1103/PhysRevD.82.112007",
    journal = "Phys. Rev.",
    volume = "D82",
    number = "",
    pages = "112007",
    year = "2010"
}

@article{Belle:2023xgj,
    author = "Prim, M. T. and others",
    collaboration = "Belle",
    title = "{Measurement of angular coefficients of $\Bbar\to D^*\ell\neulb$: implications for $|\Vcb|$ and tests of lepton flavor universality}",
    eprint = "2310.20286",
    archivePrefix = "arXiv",
    primaryClass = "hep-ex",
    reportNumber = "Belle Preprint 2023-18; KEK Preprint 2023-32",
    doi = "10.1103/PhysRevLett.133.131801",
    journal = "Phys. Rev. Lett.",
    volume = "133",
    number = "13",
    pages = "131801",
    year = "2024"
}

@article{Bernlochner:2020tfi,
    author = "Bernlochner, F. U. and Duell, Stephan and Ligeti, Zoltan and Papucci, Michele and Robinson, Dean J.",
    title = "{Das ist der HAMMER: Consistent new physics interpretations of semileptonic decays}",
    eprint = "2002.00020",
    archivePrefix = "arXiv",
    primaryClass = "hep-ph",
    doi = "10.1140/epjc/s10052-020-8304-0",
    journal = "Eur. Phys. J.",
    volume = "C80",
    number = "9",
    pages = "883",
    year = "2020"
}

@article{GarciaPardinas:2020yrd,
    author = "Garc\'\i{}a Pardi\~nas, J. and Meloni, S. and Grillo, L. and Owen, P. and Calvi, M. and Serra, N.",
    title = "{RooHammerModel: Interfacing the HAMMER software tool with HistFactory and RooFit}",
    eprint = "2007.12605",
    archivePrefix = "arXiv",
    primaryClass = "hep-ph",
    doi = "10.1088/1748-0221/17/04/T04006",
    journal = "JINST",
    volume = "17",
    number = "04",
    pages = "T04006",
    year = "2022"
}

@article{Boyd:1997kz,
    archiveprefix = {arXiv},
    author = {Boyd, C. Glenn and Grinstein, Benjamin and Lebed, Richard F.},
    doi = {10.1103/PhysRevD.56.6895},
    eprint = {hep-ph/9705252},
    journal = {Phys. Rev.},
    volume = {D56},
    pages = {6895-6911},
    primaryclass = {hep-ph},
    reportnumber = {CMU-HEP-97-07A, UCSD-PTH-97-12},
    title = {{Precision corrections to dispersive bounds on form-factors}},
    year = {1997}
}

@article{Caprini_1998,
title = {Dispersive bounds on the shape of {$B \to D^{*} \ell \nu$} form factors},
journal = {Nucl. Phys.},
volume = {B530},
number = {1},
pages = {153-181},
year = {1998},
issn = {0550-3213},
eprint         = "hep-ph/9712417v1",
archivePrefix  = "arXiv",
doi = {https://doi.org/10.1016/S0550-3213(98)00350-2},
url = {https://www.sciencedirect.com/science/article/pii/S0550321398003502},
author = {Caprini, I. and Lellouch, L. and Neubert, M.}
}

@article{Belle:2022yzd,
    author = "Meier, F. and others",
    collaboration = "Belle",
    title = "{First observation of $B \to \Dbar_1(\to \Dbar\pi^+\pi^-)$ and measurement of the $B \to \Dbar^{(*)}\pi\ell^+\nu_{\ell}$ and $B \to \Dbar^{(*)}\pi^+\pi^-\ell^+\nu_{\ell}$ branching fractions with hadronic tagging at Belle}",
    eprint = "2211.09833",
    archivePrefix = "arXiv",
    primaryClass = "hep-ex",
    reportNumber = "Belle Preprint 2022-32, KEK Preprint 2022-44",
    doi = "10.1103/PhysRevD.107.092003",
    journal = "Phys. Rev.",
    volume = "D107",
    number = "9",
    pages = "092003",
    year = "2023"
}

@article{Bernlochner:2016bci,
    archiveprefix = {arXiv},
    author = {Bernlochner, Florian U. and Ligeti, Zoltan},
    doi = {10.1103/PhysRevD.95.014022},
    eprint = {1606.09300},
    journal = {Phys. Rev.},
    volume = {D95},
    number = {1},
    pages = {014022},
    primaryclass = {hep-ph},
    title = {{Semileptonic $B_{(s)}$ decays to excited charmed mesons with $e,\mu,\tau$ and searching for new physics with $R(D^{**})$}},
    year = {2017}
}

@article{Bernlochner:2017jka,
    author = "Bernlochner, Florian U. and Ligeti, Zoltan and Papucci, Michele and Robinson, Dean J.",
    title = "{Combined analysis of semileptonic $B$ decays to $D$ and $D^*$: $R(D^{(*)})$, $|V_{cb}|$, and new physics}",
    eprint = "1703.05330",
    archivePrefix = "arXiv",
    primaryClass = "hep-ph",
    doi = "10.1103/PhysRevD.95.115008",
    journal = "Phys. Rev.",
    volume = "D95",
    number = "11",
    pages = "115008",
    year = "2017",
    extraPrefix    = "Erratum",
    extraVolume    = "97",
    extraPages     = "059902",
    extraYear      = "2018",
    extraDoi       = "10.1103/PhysRevD.95.115008",
}

@article{Bobeth:2021lya,
    author = "Bobeth, Christoph and Bordone, Marzia and Gubernari, Nico and Jung, Martin and van Dyk, Danny",
    title = "{Lepton-flavour non-universality of \decay{\Bz}{\Dstar\ell\neulb} angular distributions in and beyond the Standard Model}",
    eprint = "2104.02094",
    archivePrefix = "arXiv",
    primaryClass = "hep-ph",
    reportNumber = "EOS-2021-03, TUM-HEP 1305/20, P3H-21-021, SI-HEP-2021-12",
    doi = "10.1140/epjc/s10052-021-09724-2",
    journal = "Eur. Phys. J.",
    volume = "C81",
    number = "11",
    pages = "984",
    year = "2021"
}

@article{Harrison:2023dzh,
    author = "Harrison, Judd and Davies, Christine T. H.",
    collaboration = "HPQCD",
    title = "{${B \to D^{*}}$ and ${B_s \to D_s^{*}}$ vector, axial-vector and tensor form factors for the full $q^2$ range from lattice QCD}",
    eprint = "2304.03137",
    archivePrefix = "arXiv",
    primaryClass = "hep-lat",
    doi = "10.1103/PhysRevD.109.094515",
    journal = "Phys. Rev.",
    volume = "D109",
    number = "9",
    pages = "094515",
    year = "2024"
}

@article{Belle:2023bwv,
    author = "Prim, M. T. and others",
    collaboration = "Belle",
    title = "{Measurement of differential distributions of ${B \to D^* \ell \nu_\ell}$ and implications on ${\lvert V_{cb} \rvert}$}",
    eprint = "2301.07529",
    archivePrefix = "arXiv",
    primaryClass = "hep-ex",
    reportNumber = "Belle Preprint 2022-34; KEK Preprint 2022-47",
    doi = "10.1103/PhysRevD.108.012002",
    journal = "Phys. Rev.",
    volume = "D108",
    number = "1",
    pages = "012002",
    year = "2023"
}

@article{Belle-II:2023okj,
    author = "Adachi, I. and others",
    collaboration = "Belle II",
    title = "{Determination of $\lvert \Vcb \lvert$ using \decay{\Bzb}{\Dstarm\ellp\neul} decays with Belle II}",
    eprint = "2310.01170",
    archivePrefix = "arXiv",
    primaryClass = "hep-ex",
    reportNumber = "Belle II Preprint 2023-014, KEK Preprint 2023-28",
    doi = "10.1103/PhysRevD.108.092013",
    journal = "Phys. Rev.",
    volume = "D108",
    number = "9",
    pages = "092013",
    year = "2023"
}

@article{Bernlochner:2019ldg,
    author = "Bernlochner, Florian U. and Ligeti, Zoltan and Robinson, Dean J.",
    title = "{N = 5, 6, 7, 8: Nested hypothesis tests and truncation dependence of $|V_{cb}|$}",
    eprint = "1902.09553",
    archivePrefix = "arXiv",
    primaryClass = "hep-ph",
    doi = "10.1103/PhysRevD.100.013005",
    journal = "Phys. Rev.",
    volume = "D100",
    number = "1",
    pages = "013005",
    year = "2019"
}

@article{NEUBERT1992149,
title = {Renormalization of heavy-quark currents},
journal = {Nucl. Phys.},
volume = {B371},
number = {1},
pages = {149-176},
year = {1992},
issn = {0550-3213},
doi = {https://doi.org/10.1016/0550-3213(92)90233-2},
url = {https://www.sciencedirect.com/science/article/pii/0550321392902332},
author = {Matthias Neubert}
}

@article{FermilabLattice:2021cdg,
    author         = "Bazavov, A. and others",
    collaboration  = "Fermilab Lattice, MILC collaborations",
    title          = "{Semileptonic form factors for ${B \to D^* \ell \nu}$ at nonzero recoil from $2+1$-flavor lattice QCD}",
    eprint         = "2105.14019",
    archivePrefix  = "arXiv",
    primaryClass   = "hep-lat",
    reportNumber   = "FERMILAB-PUB-21-261-T, FERMILAB-PUB-21/261-T",
    doi            = "10.1140/epjc/s10052-022-10984-9",
    journal        = "Eur. Phys. J.",
    volume         = "C82",
    number         = "12",
    pages          = "1141",
    year           = "2022",
    extraPrefix    = "Erratum",
    extraVolume    = "83",
    extraPages     = "21",
    extraYear      = "2023",
    extraDoi       = "10.1140/epjc/s10052-023-00210-2"
}

@article{Aoki:2023qpa,
    author = "Aoki, Y. and Colquhoun, B. and Fukaya, H. and Hashimoto, S. and Kaneko, T. and Kellermann, R. and Koponen, J. and Kou, E.",
    collaboration = "JLQCD",
    title = {{$B \to D^*\ell \nu_{\ell}$ semileptonic form factors from lattice QCD with M{\"o}bius domain-wall quarks}},
    eprint = "2306.05657",
    archivePrefix = "arXiv",
    primaryClass = "hep-lat",
    reportNumber = "KEK-CP-393, OU-HET-1186",
    doi = "10.1103/PhysRevD.109.074503",
    journal = "Phys. Rev.",
    volume = "D109",
    number = "7",
    pages = "074503",
    year = "2024"
}

@misc{vico_benet_2026_18601506,
  author       = {Vico Benet, David},
  title        = "{SLOP: A package for semi--leptonic observable
                   predictions}",
  month        = feb,
  year         = 2026,
  publisher    = {Zenodo},
  version      = {v1.4.0},
  doi          = {10.5281/zenodo.18601506},
  url          = {https://doi.org/10.5281/zenodo.18601506},
}

@article{FermilabLattice:2014ysv,
    author = "Bailey, Jon A. and others",
    collaboration = "Fermilab Lattice, MILC collaborations",
    title = "{Update of $|V_{cb}|$ from the $\bar{B}\to D^*\ell\bar{\nu}$ form factor at zero recoil with three--flavor lattice QCD}",
    eprint = "1403.0635",
    archivePrefix = "arXiv",
    primaryClass = "hep-lat",
    reportNumber = "FERMILAB-PUB-14-039-T",
    doi = "10.1103/PhysRevD.89.114504",
    journal = "Phys. Rev.",
    volume = "D89",
    number = "11",
    pages = "114504",
    year = "2014"
}

@article{deBoer:2018ipi,
    author = "de Boer, Stefan and Kitahara, Teppei and Ni\v{s}and\v{z}i\'c, Ivan",
    title = "{Soft-photon corrections to $\Bbar \to D \tau^{-} \neutb$ relative to $\Bbar \to D \mu^{-} \neumb$}",
    eprint = "1803.05881",
    archivePrefix = "arXiv",
    primaryClass = "hep-ph",
    reportNumber = "TTP18-013",
    doi = "10.1103/PhysRevLett.120.261804",
    journal = "Phys. Rev. Lett.",
    volume = "120",
    number = "26",
    pages = "261804",
    year = "2018"
}

@article{Neubert:1992wq,
    author = "Neubert, Matthias and Ligeti, Zoltan and Nir, Yosef",
    title = "{QCD sum rule analysis of the subleading Isgur-Wise form factor {$\chi_2(v \cdot v')$}}",
    eprint = "hep-ph/9209271",
    archivePrefix = "arXiv",
    reportNumber = "SLAC-PUB-5915, WIS-92-70-PH",
    doi = "10.1016/0370-2693(93)90728-Z",
    journal = "Phys. Lett.",
    volume = "B301",
    pages = "101--107",
    year = "1993"
}

@article{Neubert:1992pn,
    author = "Neubert, Matthias and Ligeti, Zoltan and Nir, Yosef",
    title = "{The subleading Isgur--Wise form-factor $\chi(3)$ ($\nu \cdot \nu'$) to order $\alpha_s$ in QCD sum rules}",
    eprint = "hep-ph/9212266",
    archivePrefix = "arXiv",
    reportNumber = "SLAC-PUB-6017, WIS-92-99-PH",
    doi = "10.1103/PhysRevD.47.5060",
    journal = "Phys. Rev.",
    volume = "D47",
    pages = "5060--5066",
    year = "1993"
}

@article{Ligeti:1993hw,
    author = "Ligeti, Zoltan and Nir, Yosef and Neubert, Matthias",
    title = "{The subleading Isgur--Wise form-factor  $\chi(3)$ ($\nu \cdot \nu'$) and its implications for the decays $\Bbar \to D^{*} \ell \bar{\nu}$}",
    eprint = "hep-ph/9305304",
    archivePrefix = "arXiv",
    reportNumber = "SLAC-PUB-6146, WIS-93-33-PH",
    doi = "10.1103/PhysRevD.49.1302",
    journal = "Phys. Rev.",
    volume = "D49",
    pages = "1302--1309",
    year = "1994"
}

@article{FermilabLattice:2015ilb,
    author = "Bailey, Jon A. and others",
    collaboration = "Fermilab Lattice, MILC collaborations",
    title = "{${B \to D \ell \nu}$ form factors at nonzero recoil and ${\lvert V_{cb} \rvert}$ from 2+1--flavor lattice QCD}",
    eprint = "1503.07237",
    archivePrefix = "arXiv",
    primaryClass = "hep-lat",
    reportNumber = "FERMILAB-PUB-15-107-T",
    doi = "10.1103/PhysRevD.92.034506",
    journal = "Phys. Rev.",
    volume = "D92",
    number = "3",
    pages = "034506",
    year = "2015"
}

@article{Bigi:2017jbd,
    author = "Bigi, Dante and Gambino, Paolo and Schacht, Stefan",
    title = "{$R(D^*)$, $|V_{cb}|$, and the Heavy Quark Symmetry relations between form factors}",
    eprint = "1707.09509",
    archivePrefix = "arXiv",
    primaryClass = "hep-ph",
    doi = "10.1007/JHEP11(2017)061",
    journal = "JHEP",
    volume = "11",
    pages = "061",
    year = "2017"
}

@article{Fajfer:2012vx,
    author = "Fajfer, Svjetlana and Kamenik, Jernej F. and Ni\v{s}and\v{z}i\'c, Ivan",
    title = "{On the $B \to D^* \tau \bar \nu_{\tau}$ sensitivity to new physics}",
    eprint = "1203.2654",
    archivePrefix = "arXiv",
    primaryClass = "hep-ph",
    doi = "10.1103/PhysRevD.85.094025",
    journal = "Phys. Rev.",
    volume = "D85",
    pages = "094025",
    year = "2012"
}

@article{BaBar:2007cke,
    author = "Aubert, Bernard and others",
    collaboration = "BaBar",
    title = "{Determination of the form-factors for the decay $B^0 \to D^{*-} \ell^{+} \nu_{l}$ and of the CKM matrix element $|V_{cb}|$}",
    eprint = "0705.4008",
    archivePrefix = "arXiv",
    primaryClass = "hep-ex",
    reportNumber = "SLAC-PUB-12511, BABAR-PUB-07-008",
    doi = "10.1103/PhysRevD.77.032002",
    journal = "Phys. Rev.",
    volume = "D77",
    pages = "032002",
    year = "2008"
}

@article{BaBar:2019vpl,
    author = "Lees, J. P. and others",
    collaboration = "BaBar",
    title = "{Extraction of form factors from a four-dimensional angular analysis of \decay{\Bb}{\Dstar \ellm\neulb}}",
    eprint = "1903.10002",
    archivePrefix = "arXiv",
    primaryClass = "hep-ex",
    reportNumber = "BABAR-PUB-19-001, SLAC-PUB-17420",
    doi = "10.1103/PhysRevLett.123.091801",
    journal = "Phys. Rev. Lett.",
    volume = "123",
    number = "9",
    pages = "091801",
    year = "2019"
}

@article{Belle:2018ezy,
    author         = "Waheed, E. and others",
    collaboration  = "Belle",
    title          = "{Measurement of the CKM matrix element ${\lvert V_{cb} \rvert}$ from ${B^0 \to D^{*-} \ell^+ \nu_\ell}$ at Belle}",
    eprint         = "1809.03290",
    archivePrefix  = "arXiv",
    primaryClass   = "hep-ex",
    doi            = "10.1103/PhysRevD.100.052007",
    journal        = "Phys. Rev.",
    volume         = "D100",
    number         = "5",
    pages          = "052007",
    year           = "2019",
    extraPrefix    = "Erratum",
    extraVolume    = "103",
    extraPages     = "079901",
    extraYear      = "2021",
    extraDoi       = "10.1103/PhysRevD.103.079901"
}

@article{10.1214/aos/1176344136,
author = {Gideon Schwarz},
title = "{Estimating the dimension of a model}",
volume = {6},
journal = {Ann. Statist.},
number = {2},
publisher = {Institute of Mathematical Statistics},
pages = {461--464},
year = {1978},
doi = {10.1214/aos/1176344136},
URL = {https://doi.org/10.1214/aos/1176344136}
}

@article{Becirevic:2016hea,
    author = "
     Be\v{c}irevi\'c, Damir and Fajfer, Svjetlana and 
 Ni\v{s}and\v{z}i\'c, Ivan and Tayduganov, Andrey",
    title = "{Angular distributions of $\bar B \to D^{(\ast)}\ell\bar \nu_\ell$ decays and search of new physics}",
    eprint = "1602.03030",
    archivePrefix = "arXiv",
    primaryClass = "hep-ph",
    reportNumber = "LPT-15-77, DO-TH-16-04",
    doi = "10.1016/j.nuclphysb.2019.114707",
    journal = "Nucl. Phys.",
    volume = "B946",
    pages = "114707",
    year = "2019"
}

@article{Kenway:1993yp,
    author = "Kenway, R. D.",
    title = "{The Isgur--Wise function}",
    eprint = "hep-lat/9312021",
    archivePrefix = "arXiv",
    reportNumber = "EDINBURGH-93-535",
    doi = "10.1016/0920-5632(94)90332-8",
    journal = "Nucl. Phys.",
    volume = " B34",
    pages = "153--158",
    year = "1994"
}

@article{Bordone:2026gqs,
    author = "Bordone, Marzia and Heald, Ollie and J{\"u}ttner, Andreas",
    title = "{Angular Analysis of \decay{\Bz}{\Dstar\ell\neulb} from Lattice and Experiment: $|V_{cb}|$ and New Physics Constraints}",
    eprint = "2606.23410",
    archivePrefix = "arXiv",
    primaryClass = "hep-ph",
    reportNumber = "CERN-TH-2026-126, MITP-26-026",
    month = "6",
    year = "2026"
}

%\input{supplemental}
% ===============================================================================
% Purpose: appendix to the standard template: standard symbol alises from Ulrik
% Author: Tomasz Skwarnicki
% Created on: 2009-09-24
% ===============================================================================

%{\noindent\normalfont\bfseries\Large Appendices}
%\section*{Appendices}

\clearpage

\section*{Appendix}
\label{sec:Supplemental-App}

\begin{figure}[h] 
  \begin{center}
    \includegraphics[width=0.48\textwidth]{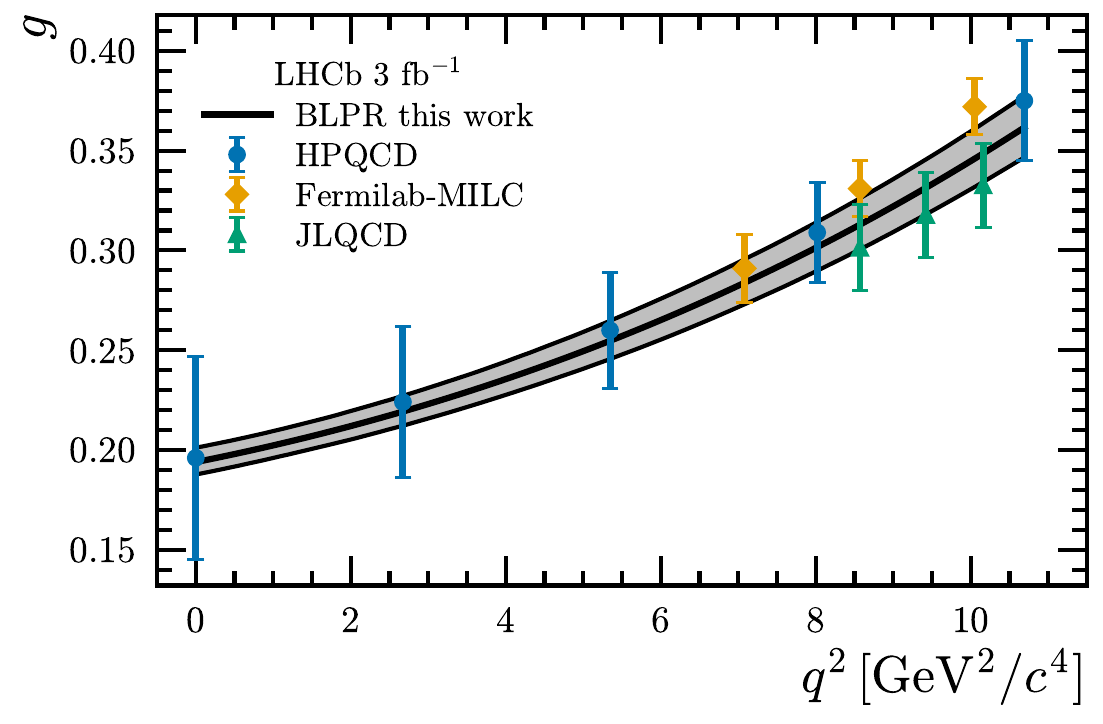}
    \includegraphics[width=0.48\textwidth]{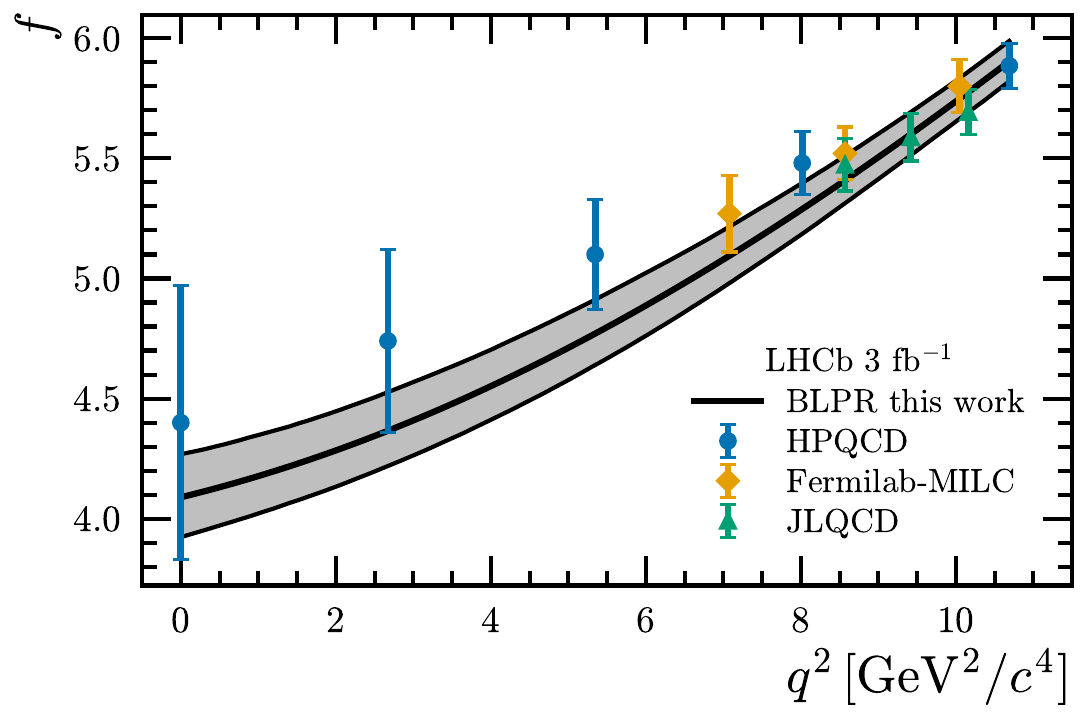}\\
    \includegraphics[width=0.48\textwidth]{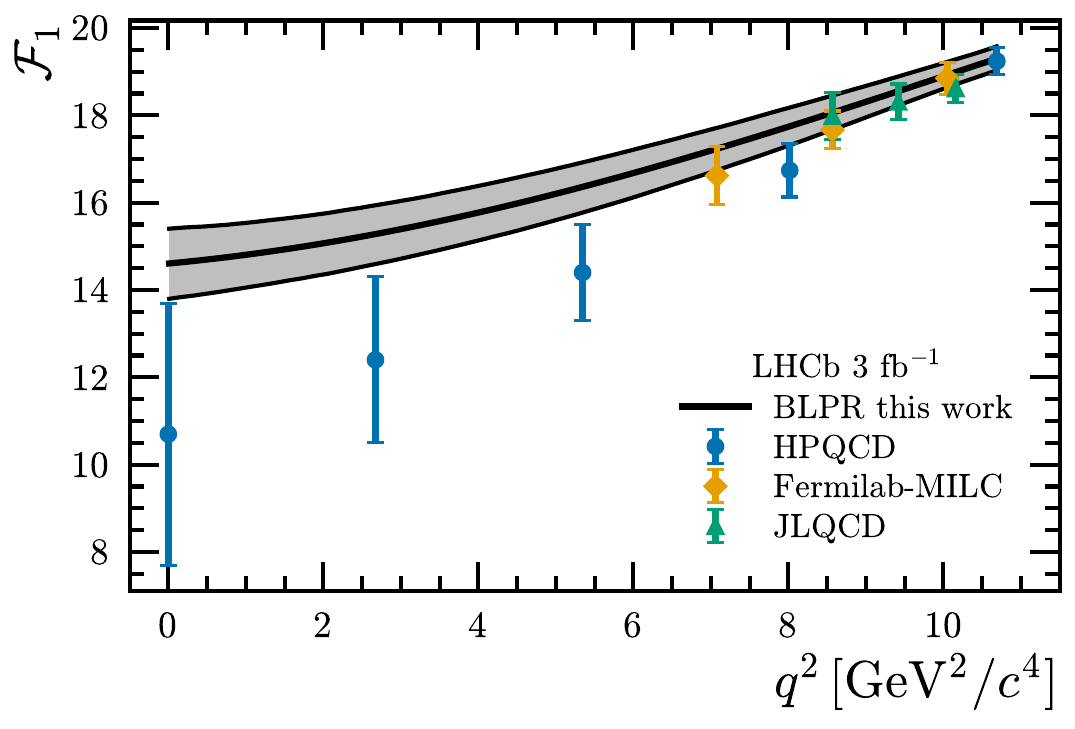} 
    \includegraphics[width=0.48\textwidth]{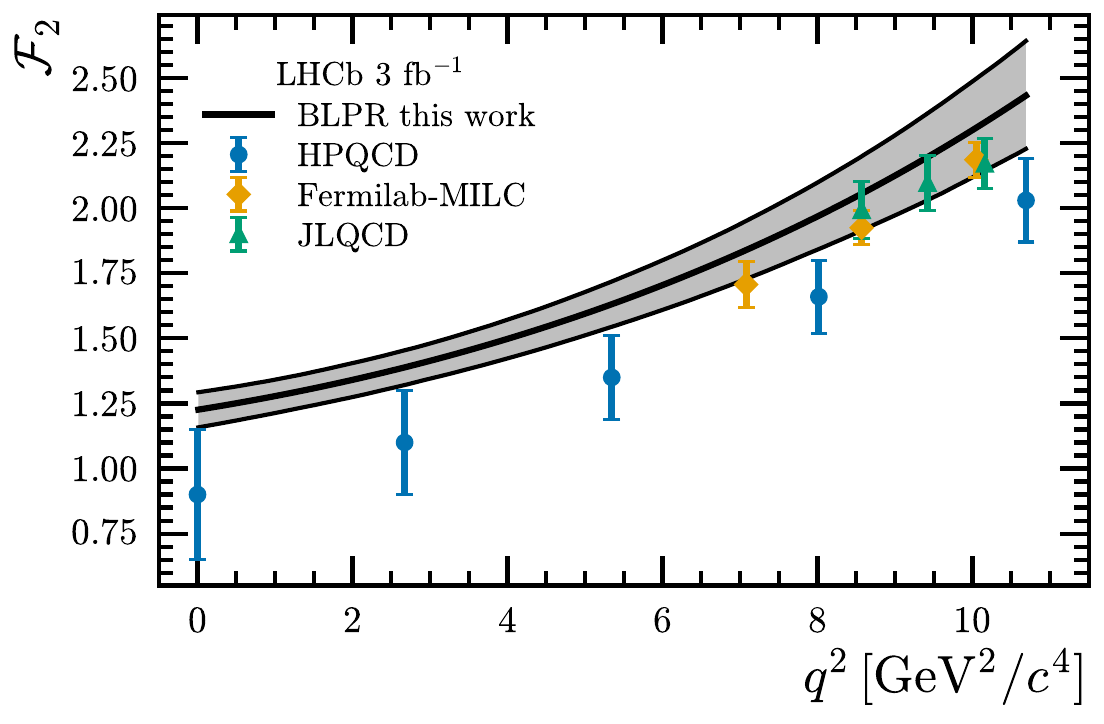}\\
  \end{center} 
  \caption{Comparison in the BGL form-factor basis of the results obtained in this form-factor measurement using the BLPR parameterisation (black) to lattice QCD calculations from HPQCD~\cite{Harrison:2023dzh} (blue), Fermilab-MILC~\cite{FermilabLattice:2021cdg} (yellow) and JLQCD~\cite{Aoki:2023qpa} (green). The uncertainty bands are derived using the uncertainties and total correlations from Table~\ref{tab:SMresults}.}
  \label{fig:formfactor_lattice_BLPR}
\end{figure}

\begin{figure}[h] 
  \begin{center}
    \includegraphics[width=0.48\textwidth]{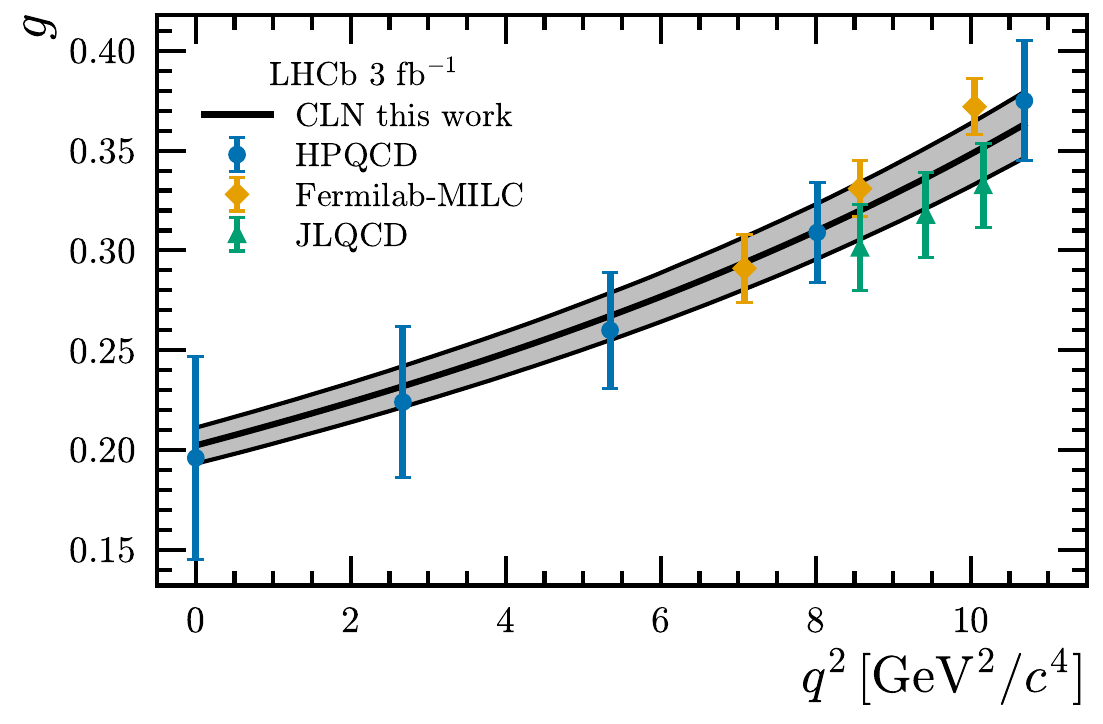}
    \includegraphics[width=0.48\textwidth]{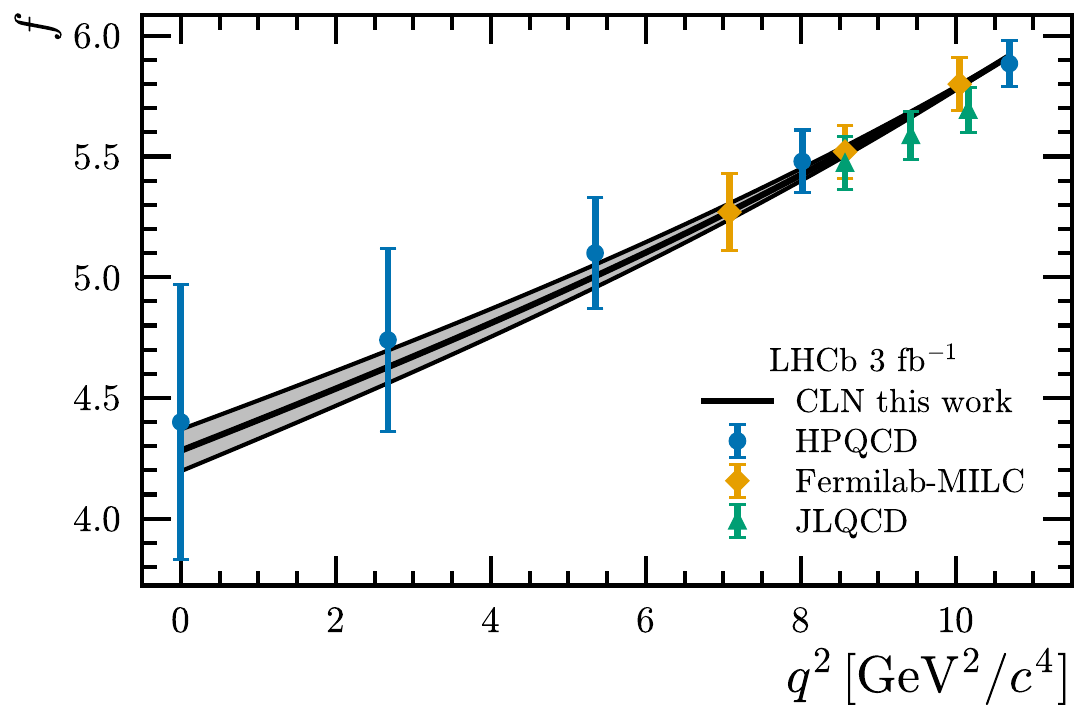}\\
    \includegraphics[width=0.48\textwidth]{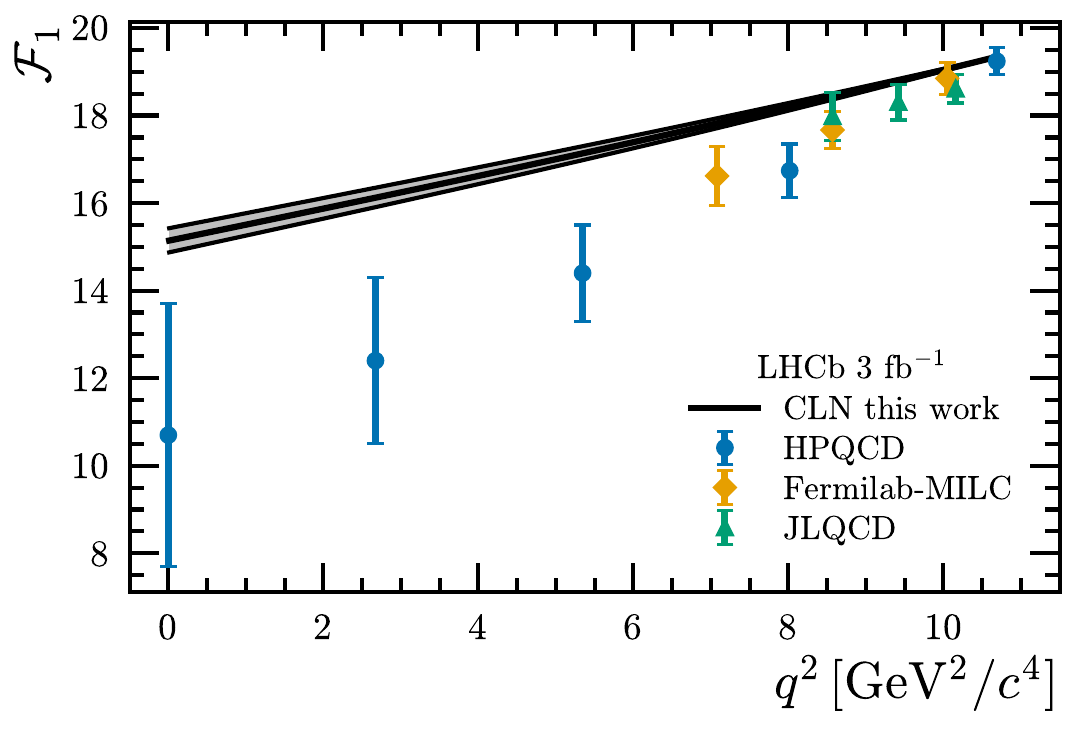} 
    \includegraphics[width=0.48\textwidth]{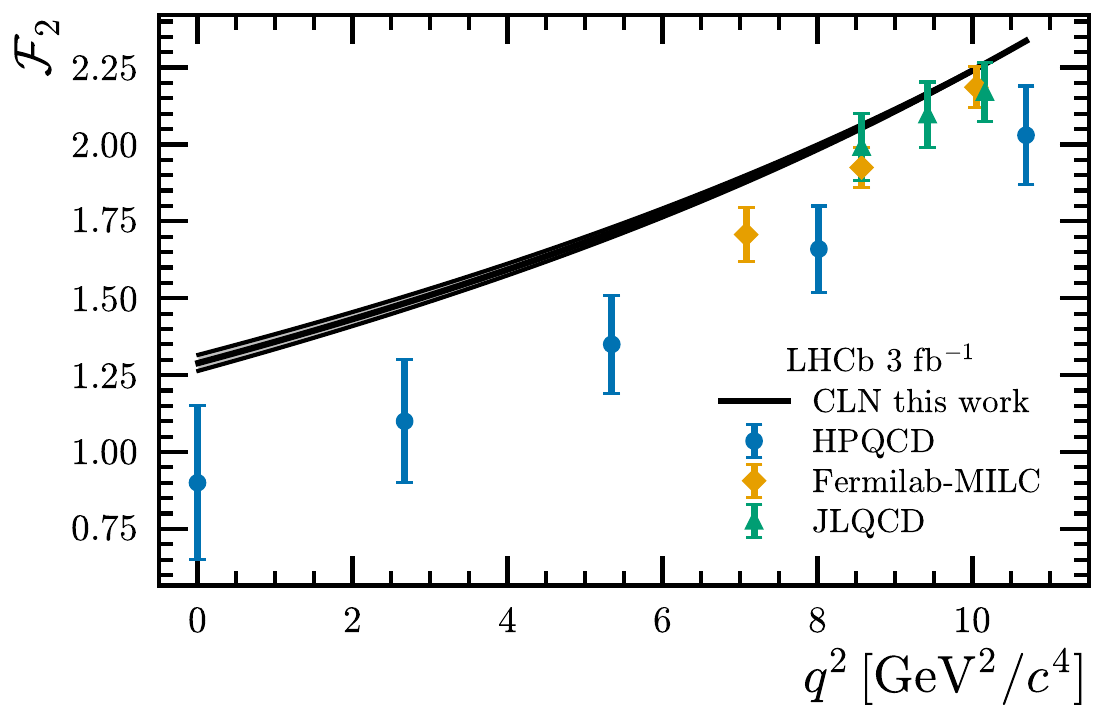}\\
  \end{center} 
  \caption{Comparison in the BGL form-factor basis of the results obtained in this form-factor measurement using the CLN parameterisation (black) to lattice QCD calculations from HPQCD~\cite{Harrison:2023dzh} (blue), Fermilab-MILC~\cite{FermilabLattice:2021cdg} (yellow) and JLQCD~\cite{Aoki:2023qpa} (green). The uncertainty bands are derived using the uncertainties and total correlations from Table~\ref{tab:SMresults}.}
  \label{fig:formfactor_lattice_CLN}
\end{figure}

Comparisons of the results obtained in this form-factor measurement using the BLPR and CLN parameterisations with lattice determinations are given in Figs.~\ref{fig:formfactor_lattice_BLPR} and \ref{fig:formfactor_lattice_CLN}.

Statistical correlations among the form-factor parameters determined using the SM fits are given in Table~\ref{tab:SMresults-correlations}.
Statistical correlations between the Wilson coefficients in the five different configurations are given in Table~\ref{tab:NPresults-correlations}.

\begin{table}[h]
\setlength{\tabcolsep}{3pt}

\centering
\caption{Statistical correlation among the form-factor parameters determined using the SM fits.}
\label{tab:SMresults-correlations}
\begin{tabular}{lccccc}	
\multicolumn{5}{l} {CLN parameterisation} \\
\hline
 \\  [-2.2ex]
    &  $ R_1(1)$ & $ R_2(1)$ & $ \rho^2$ & & \\  
    $  R_1(1)$ & 1.00  & 0.66 & $-0.61$ & & \\ 
     $ R_2(1)$ &  & 1.00 & $-0.77$& & \\ 
     $ \rho^2$ &  &  & \phantom{$-$}1.00 & & \\ [2.0ex] 
\multicolumn{5}{l} {BGL parameterisation}\\
\hline
    &  $ a_0$ & $  a_1$ & $ b_1$ & $ c_1$ &  $ c_2$\\ 
    $ a_0$ &  1.00 & $-0.91$ & \phantom{$-$}0.50 & \phantom{$-$}0.35 & $-0.27$\\ 
    $ a_1$ &  & \phantom{$-$}1.00 & $-0.56$ & $-0.23$ & \phantom{$-$}0.15 \\ 
     $ b_1$ &  &  & \phantom{$-$}1.00 & \phantom{$-$}0.58 & $-0.48$\\  
      $ c_1$ & &  & & \phantom{$-$}1.00& $-0.97$\\  
     $ c_2$ &  &  &  &  & \phantom{$-$}1.00\\ [2.0ex]
\multicolumn{5}{l} {BLPR parameterisation}\\
\hline \\ [-2.2ex]
    &  $ \bar{\rho}_*^2$ & $ \chi_2(1)$ & $ \chi_2'(1)$ & $ \eta(1)$ &  $\eta'(1)$\\ 
    $\bar{\rho}_*^2$ & 1.00 & $-0.28$ & $-0.68$ & $-0.27$ & \phantom{$-$}0.83 \\ 
      $\chi_2(1)$ & & \phantom{$-$}1.00 & \phantom{$-$}0.11 & $-0.68$ & $-0.33$\\ 
      $\chi_2'(1)$ & & & \phantom{$-$}1.00 & \phantom{$-$}0.32 & $-0.85$\\ 
      $\eta(1)$  &  &  & & \phantom{$-$}1.00 & $-0.38$ \\  
      $\eta'(1)$ &  &  &  & & \phantom{$-$}1.00 \\ 
\hline
\end{tabular}

\end{table}

\begin{table}[h]
\centering
\caption{Statistical correlations among the Wilson coefficients using the NP scenarios.}
\label{tab:NPresults-correlations}
\begin{tabular}{r c c c c c c}
 \multicolumn{2}{l}{Single Wilson coefficient fit} & & & &\\
\hline
    \\ [-2.5ex]
 &$\Real(S_{LL})$ &$\Imag(S_{LL})$ & & & &\\ 
$\Real(S_{LL})$ & 1.00 & 0.06 & & & &\\  
$\Imag(S_{LL})$ & & 1.00 & & & \\ [1.0ex] 

 & $\Real(V_{RL})$ & $\Imag(V_{RL})$ & & & &\\ 
$\Real(V_{RL})$ & 1.00 & 0.03 & & & &\\  
$\Imag(V_{RL})$ & & 1.00& & & &\\ [1.0ex] 

& $\Real(T_{LL})$ & $\Imag(T_{LL})$ & & & &\\ 
$\Real(T_{LL})$ & 1.00 & 0.06 & & & &\\  
$\Imag(T_{LL})$ & & 1.00 & & & &\\ [2.0ex]   
\multicolumn{2}{l}{Multiple Wilson coefficient fits} & & & &\\
\hline
    \\ [-2.5ex]
& $\Imag(C_P)$ & $\Real(C_P)$ & $\Real(T_{LL})$ & $\Imag(V_{RL})$ & $\Real(V_{RL})$\\
$\Imag(C_P)$ & 1.00 & $-0.20$ & \phm 0.01 & \phm 0.09 & $-0.06$ & \\  
$\Real(C_P)$ &  & \phm 1.00 & $-0.04$ & $-0.03$ & \phm 0.04 &  \\  
$\Real(T_{LL})$ &  &  & \phm 1.00 & $-0.02$ & \phm 0.04  \\  
$\Imag(V_{RL})$ &  &  &  & \phm 1.00 & \phm 0.02 \\  
$\Real(V_{RL})$ &  &  &  &  & \phm 1.00 \\ [2.0ex]
\multicolumn{2}{l}{Multiple \Real Wilson coefficient fits} & & & & \\
\hline
    \\ [-2.5ex]
& $\Real(S_{LL})$ & $\Real(V_{RL})$ & $\Real(T_{LL})$ & & & \\
$\Real(S_{LL})$ & 1.00 & $-0.07$ & $-0.03$ & & &\\  
$\Real(V_{RL})$ &  & \phm 1.00 & $-0.06$\\  
$\Real(T_{LL})$ &  & & \phm 1.00 & & &\\  
\hline
\end{tabular}
\end{table}

\clearpage
\newpage
% LHCb collaboration author list
% Data extracted on December 14th, 2026 at 5:06pm for paper reference LHCb-PAPER-2026-046
\centerline
{\large\bf LHCb collaboration}
\begin
{flushleft}
\small
R.~Aaij$^{41}$\lhcborcid{0000-0003-0533-1952},
M.~Abdelfatah$^{74}$,
A.S.W.~Abdelmotteleb$^{62}$\lhcborcid{0000-0001-7905-0542},
C.~Abellan~Beteta$^{56}$\lhcborcid{0009-0009-0869-6798},
F.~Abudin\'en$^{64}$\lhcborcid{0000-0002-6737-3528},
T.~Ackernley$^{66}$\lhcborcid{0000-0002-5951-3498},
A.A.~Adefisoye$^{74}$\lhcborcid{0000-0003-2448-1550},
B.~Adeva$^{52}$\lhcborcid{0000-0001-9756-3712},
M.~Adinolfi$^{60}$\lhcborcid{0000-0002-1326-1264},
P.~Adlarson$^{91,46}$\lhcborcid{0000-0001-6280-3851}
% ...

{\footnotesize \it

% ...
$^{41}$Nikhef National Institute for Subatomic Physics, Amsterdam, Netherlands\\
% ...
$^{46}$National Center for Nuclear Research (NCBJ), Warsaw, Poland\\
% ...
$^{52}$Instituto Galego de F{\'\i}sica de Altas Enerx{\'\i}as (IGFAE), Universidade de Santiago de Compostela, Santiago de Compostela, Spain\\
% ...
$^{56}$Physik-Institut, Universit{\"a}t Z{\"u}rich, Z{\"u}rich, Switzerland\\
% ...
$^{60}$H.H. Wills Physics Laboratory, University of Bristol, Bristol, United Kingdom\\
% ...
$^{62}$Department of Physics, University of Warwick, Coventry, United Kingdom\\
% ...
$^{64}$School of Physics and Astronomy, University of Edinburgh, Edinburgh, United Kingdom\\
$^{65}$School of Physics and Astronomy, University of Glasgow, Glasgow, United Kingdom\\
$^{66}$Oliver Lodge Laboratory, University of Liverpool, Liverpool, United Kingdom\\
% ...
$^{74}$Syracuse University, Syracuse, NY, United States\\
% ...
$^{91}$Department of Physics and Astronomy, Uppsala University, Uppsala, Sweden, associated to $^{65}$\\
% ...
}
\end{flushleft}
%\input{~/Downloads/Authorship_LHCb-SD-2024-001-grouped-internal-use-only-do-not-publish-2.tex}

% The author list for journal publications is generated from the
% Membership Database shortly after 'approval to go to paper' has been
% given.  It is available at \url{https://lbfence.cern.ch/membership/authorship}
% and will be sent to you by email shortly after a paper number
% has been assigned.  
% The author list should be included in the draft used for 
% first and second circulation, to allow new members of the collaboration to verify
% that they have been included correctly. Occasionally a misspelled
% name is corrected, or associated institutions become full members.
% Therefore an updated author list will be sent to you after the final
% EB review of the paper.  In case line numbering doesn't work well
% after including the authorlist, try moving the \verb!\bigskip! after
% the last author to a separate line.

% The authorship for Conference Reports should be ``The LHCb
% collaboration'', with a footnote giving the name(s) of the contact
% author(s), but without the full list of collaboration names.

% The authorship for Figure Reports should be ``The LHCb
% collaboration'', with no contact author and without the full list 
% of collaboration names.

\end{document}